\pdfoutput=1
\documentclass[acmsmall,screen,nonacm]{acmart}

\usepackage{amsthm}
\usepackage{enumitem}
\usepackage{listings}
\usepackage{xspace}
\usepackage{array}
\usepackage{mathtools}
\usepackage[export]{adjustbox}
\usepackage{flafter}
\usepackage{placeins}
\usepackage{needspace}

\ifdefined\directlua
  \setmathrm{Libertinus Serif}
  \setmathsf{Libertinus Sans}
  \setmathtt{JetBrains Mono}[Scale=0.95,RawFeature={-liga,-calt,-clig,-dlig}]
  
\fi
\renewcommand{\textfraction}{.1}
\renewcommand{\floatpagefraction}{.75}
\usepackage{tikz}
\usepackage{pgfplots}\pgfplotsset{compat=1.18}
\usetikzlibrary{positioning,calc,arrows.meta,fit,backgrounds,decorations.pathreplacing}
\usepackage{mathpartir}
\usepackage{cleveref}

\graphicspath{{./}}

\setlist{nosep, leftmargin=1.4em}

\newcommand{\C}{\mathbb C}
\newcommand{\N}{\mathbb N}

\ifdefined\directlua
  \newfontface\storyinlineface{JetBrains Mono}[Scale=MatchLowercase,RawFeature={-liga,-calt,-clig,-dlig}]
  \IfFontExistsTF{JetBrains Mono SemiBold}
    {\newfontface\storykwface{JetBrains Mono SemiBold}[Scale=0.95,RawFeature={-liga,-calt,-clig,-dlig}]
     \newfontface\storyinlinekwface{JetBrains Mono SemiBold}[Scale=MatchLowercase,RawFeature={-liga,-calt,-clig,-dlig}]}
    {\newcommand{\storykwface}{\ttfamily\bfseries}
     \newcommand{\storyinlinekwface}{\storyinlineface\bfseries}}
\else
  \newcommand{\storykwface}{\ttfamily\bfseries}
  \newcommand{\storyinlineface}{\small\ttfamily}
  \newcommand{\storyinlinekwface}{\small\ttfamily\bfseries}
\fi
\newcommand{\kw}[1]{\textnormal{\storyinlinekwface #1}}
\newcommand{\code}[1]{\textnormal{\storyinlineface #1}}

\newcommand{\tr}{\operatorname{tr}}
\DeclareMathOperator{\Tr}{Tr}

\providecommand{\llbracket}{[\![}
\providecommand{\rrbracket}{]\!]}
\newcommand{\sem}[1]{\llbracket #1 \rrbracket}
\newcommand{\ket}[1]{\lvert #1\rangle}
\newcommand{\bra}[1]{\langle #1\rvert}

\definecolor{flipout}{HTML}{007A59}
\definecolor{opticalfield}{HTML}{167BB4}
\definecolor{flipback}{HTML}{7A3E65}
\definecolor{equalcount}{HTML}{006A91}
\definecolor{othercount}{HTML}{777777}
\definecolor{ink}{HTML}{1F2328}
\definecolor{quiet}{gray}{0.45}
\definecolor{muted}{HTML}{5B6470}
\definecolor{accent}{HTML}{006A91}
\definecolor{accentsoft}{HTML}{E8EEF4}
\definecolor{accentwarm}{HTML}{9A5B00}
\definecolor{accentplum}{HTML}{70355C}
\definecolor{hairline}{HTML}{C9CFD6}
\definecolor{judgerule}{HTML}{231F20}
\definecolor{boxfill}{HTML}{FFFEF8}
\definecolor{hlblue}{HTML}{DAF3FD}

\tikzset{
  house/.style={>={Stealth[length=2.1mm, width=1.6mm]}, line width=0.5pt,
    node distance=9mm and 15mm, every node/.style={font=\small}},
  box/.style={draw=ink, line width=0.5pt, rounded corners=1.5pt, inner xsep=6pt, inner ysep=4pt, align=center},
  boxhi/.style={box, draw=accent, fill=accentsoft, text=ink},
  boxdim/.style={box, draw=hairline, text=muted},
  flow/.style={->, draw=ink},
  lbl/.style={font=\footnotesize\itshape, text=accent, inner sep=2pt},
  lbldim/.style={font=\footnotesize, text=muted, inner sep=2pt},
  group/.style={draw=hairline, dashed, rounded corners=2pt, inner sep=7pt},
  hid/.style={draw=muted, dashed, dash pattern=on 1.6pt off 1.3pt, line width=0.5pt},
  void/.style={circle, draw=muted, fill=white, line width=0.5pt, inner sep=1.1pt},
  med/.style={box, inner xsep=3pt, inner ysep=2pt, draw=accent, text=accent},
  wire/.style={draw=ink, line width=0.6pt},
  cwire/.style={double, draw=ink, line width=0.4pt},
  dot/.style={circle, fill=ink, inner sep=0pt, minimum size=1.5mm},
  dothi/.style={circle, fill=accent, inner sep=0pt, minimum size=1.7mm},
  wlab/.style={font=\footnotesize, text=ink, inner sep=1.5pt},
  hlab/.style={font=\footnotesize, text=muted, inner sep=1.5pt},
}

\tikzset{
  kme circuit/.style={x=1cm,y=1cm,every node/.style={font=\small,inner sep=2pt}},
  kme wire/.style={draw=ink,line width=.65pt},
  kme gate face/.style={shade,top color=white,bottom color=ink!5!white},
  kme gate/.style={draw=ink,line width=.6pt,rounded corners=1.3pt,kme gate face,minimum width=7mm,minimum height=5.5mm,inner sep=2pt},
  kme dot/.style={circle,fill=ink,minimum size=4pt,inner sep=0pt},
  kme open/.style={circle,draw=ink,fill=white,minimum size=5pt,inner sep=0pt}
}
\usetikzlibrary{decorations.markings}
\tikzset{wave head/.style={postaction={decorate},
  decoration={markings,mark=at position #1 with {
    \fill (-.78mm,.58mm)--(.78mm,0)--(-.78mm,-.58mm)--cycle;
  }}}}

\newcommand{\ringGuides}{%
  \foreach \reach/\tint in {.16/5,.10/9,.05/14}{
    \fill[flipout!\tint] (-1.95,{-.15-\reach}) rectangle (1.95,{.15+\reach});
  }
  \foreach \width/\height/\tint in {.76/.165/8,.58/.145/15,.40/.125/26}{
    \fill[flipout!50!flipback,opacity=\tint/100]
      (0,.25) ellipse[x radius=\width,y radius=\height];
  }
  \begin{scope}[shift={(0,.14)}]
    \foreach \reach/\tint in {.16/5,.10/9,.05/14}{
      \fill[flipback,opacity=\tint/100,even odd rule]
        (0,1.31) circle[radius={1.10+\reach}] (0,1.31) circle[radius={.80-\reach}];
    }
    \filldraw[draw=flipback,fill=flipback!12,line width=.55pt,even odd rule]
      (0,1.31) circle (1.10) (0,1.31) circle (.80);
  \end{scope}
  \fill[flipout!10] (-1.95,-.15) rectangle (1.95,.15);
  \draw[flipout,line width=.55pt] (-1.95,-.15)--(1.95,-.15)
                                 (-1.95,.15)--(1.95,.15);
}

\newcommand{\sideCoupledRing}{%
  \ringGuides
  \begin{scope}[shift={(0,.14)},declare function={ringrad(\a)=.95-.080*cos(8*\a);}]
    \draw[flipback,wave head=.28,line width=.65pt,samples=240,domain=0:360,variable=\a]
      plot ({ringrad(\a)*cos(\a)},{1.31+ringrad(\a)*sin(\a)});
  \end{scope}
  \begin{scope}[declare function={
      mixangle(\x)=acos(.6)*(.5+.5*sin(90*max(-1,min(1,\x/.62))));
      busfield(\x)=.115*(cos(mixangle(\x))-2*sin(mixangle(\x)))*sin(360*\x/1.30);}]
    \draw[flipout,wave head=.34,line width=.7pt,samples=95,domain=-1.95:0]
      plot (\x,{busfield(\x)});
    \draw[ink,wave head=.66,line width=.7pt,samples=95,domain=0:1.95]
      plot (\x,{busfield(\x)});
  \end{scope}
}

\definecolor{svpass}{HTML}{007A59}
\definecolor{svpasssoft}{HTML}{DAF1E9}
\definecolor{svback}{HTML}{7A3E65}
\definecolor{svbacksoft}{HTML}{F1E1EB}
\definecolor{svkeep}{HTML}{006A91}
\definecolor{svkeepsoft}{HTML}{DCE9F5}
\definecolor{svmeas}{HTML}{9A5B00}
\definecolor{svmeassoft}{HTML}{FBEFD5}
\tikzset{
 sv/base/.style={>={Stealth[length=1.25mm,width=.85mm]},line width=.55pt,every node/.style={font=\small,inner sep=2pt}},
 sv/state/.style={draw=ink,rounded corners=2pt,fill=white,align=center,inner xsep=4pt,inner ysep=3pt},
 sv/pass/.style={sv/state,draw=svpass,shade,left color=white,right color=svpasssoft},
 sv/back/.style={sv/state,draw=svback,shade,left color=white,right color=svbacksoft},
 sv/keep/.style={sv/state,draw=svkeep,shade,left color=white,right color=svkeepsoft},
 sv/meas/.style={sv/state,draw=svmeas,shade,left color=white,right color=svmeassoft},
 sv/flow/.style={->,draw=ink},
 sv/return/.style={->,draw=svback},
 sv/note/.style={font=\footnotesize,text=muted,align=center},
 sv/head/.style={font=\footnotesize\sffamily,text=muted,anchor=west},
 sv/gate/.style={sv/state,kme gate face,minimum size=6mm,inner sep=2pt}
}
\newlength{\storyrowwidth}

\newcommand{\isorule}[2]{\inferrule{#1}{#2}}
\numberwithin{equation}{section}
\setcopyright{none}

\newenvironment{programfigure}
 {\par\addvspace{\intextsep}\noindent\begin{minipage}{\linewidth}%
  \captionsetup{hypcap=false,type=figure}\centering}
 {\end{minipage}\par\addvspace{\intextsep}}
\newcommand{\picdir}{.}
\newcommand{\pic}[3]{\par\begin{figure}[!htbp]\centering
  \includegraphics[max width=\linewidth,alt={#3}]{\picdir/#1.pdf}
  \caption{#2}\label{fig:#1}\Description{#3}\end{figure}\par}

\newcommand{\chan}[1]{\mathcal E_{#1}}

\newcommand{\meas}{\mathcal M}
\newcommand{\Int}{\mathrm{Int}}
\lstdefinelanguage{iso}{morekeywords={let,in,round,exit,back,left,right,unit,loop,trace,while,count,alloc,discard},sensitive=true}
\setcitestyle{numbers,sort&compress}

\usepackage{wrapfig}
\begin{document}
\relpenalty=10000
\binoppenalty=10000
\title{Keep, Measure, Erase}
\subtitle{What a Quantum Loop Does with Its History}
\author{Sanad Kadu}
\affiliation{\institution{Indiana University}\city{Bloomington}\state{Indiana}\country{USA}}
\email{sdkadu@iu.edu}
\author{Amr Sabry}
\affiliation{\institution{Indiana University}\city{Bloomington}\state{Indiana}\country{USA}}
\begin{abstract}
Quantum loops have a reputation for paradox. We study the single fact that we find common among the
proposed formulations of quantum loops, namely that the history of a quantum loop, the record of how
many times its body ran, is itself quantum information. We survey what happens when we leave this
history implicit, keep it, or measure it. We develop our ideas in a small quantum language from the
$\Pi$ family and its extensions. We first leave the history implicit by adding the coherent unitary
loop to the base language, denoted by the direct-sum trace in the category of finite-dimensional
Hilbert spaces and the unitaries between them. From the physics side, we show that this trace can be
computed using a lossless optical network working with steady light of one frequency. To record the
history of a quantum loop, either by keeping a count or by measuring the guard at each turn, we use
two universal constructions on quantum processes to extend the base unitary language with the
ability to allocate a finite counter and to hide, so that we can mimic measurement by discarding a
fresh copy of the guard. Finally, we show when different ways of handling the history of a quantum
loop behave the same. We prove that measuring the guard on every round gives the same output as
keeping the exact count and then ignoring it. Leaving the count implicit and measuring the guard
give the same output exactly when the same count state factors out on every input. A finite test on
the loop body decides when this holds, so a compiler can safely replace a coherent loop by a
measured one in any channel context, even on entangled inputs. We implement the language with all
three loops and run the paper's examples in it, using a floating-point interpreter and exact checks
on real rational tables.
\end{abstract}
\maketitle
\hypersetup{citecolor=ink,linkcolor=ink,urlcolor=muted}

\section{Introduction}

How can we run a loop on a quantum computer? The question is of interest to many recent
papers~\cite{YuanVillanyiCarbin24QCM,ZhangYing25QRM,AssoliniDiPierro25Loops}, and each gives its own
answer, each uniquely handling the quirks associated with quantum data. A loop in a quantum machine
can have a guard in a superposition of pass and fail, so that one branch exits after three rounds
while another keeps going. If a clock records when each branch halts, then branches that leave
different records do not interfere~\cite{Myers97Halting,LindenPopescu98Halting}. A second approach
is to measure the guard at each turn, which is like a classical loop running over quantum
data~\cite{YingFeng10QuantumLoop}. By measuring we get a Boolean condition, as in Q\#'s \code{repeat
... until} or OpenQASM~3's
\code{while}~\cite{QSharpDocsLoops,OpenQASMClassicalInstructions,CrossEtAl22OpenQASM}, that
specifies whether to continue or not. A third approach keeps the guard coherent but bounds the
rounds and pads shorter branches until all branches reach the same control state at the same
step~\cite{YuanVillanyiCarbin24QCM,ZhangYing25QRM}. The final approach, which we find the most
interesting, defines the loop as an infinite sum over the paths of its control
flow~\cite{Bartha14QuantumTuringAutomata}. It is also the focus of Andr\'es-Mart\'inez's thesis,
where he compares the clock's record with this path sum~\cite[Introduction]{AndresMartinez22Thesis}.
In this paper, the differences arise from a single design choice, namely what to do with the
iteration count:
\begin{itemize}
\item \textbf{Keep it.} Return the count with the data, modulo $K$ for a register of size $K$.
\item \textbf{Measure it.} Measure the guard after each call to decide whether to continue.
\item \textbf{Erase it.} We leave the count implicit. It exists but we never record it, so that the
exit amplitudes can interfere at the output.
\end{itemize}
For classical programs the three coincide and give the same output when the count is ignored. For
quantum programs they give three different loop constructs, and a language that expresses only one
has in a way restricted its programmer. We make the choice explicit in our language, allowing the programmer to write the loop they want.

A quantum loop can exit on its third round and on its fifth together in superposition, and when both exits
can reach the same output their two contributions combine as complex amplitudes. These amplitudes behave like signed weights that can add up or cancel out, and the final answer
depends on such \emph{interference}, which, it seems, happens only when we do not observe. If we
keep a counter, then we essentially add a tag to each contribution corresponding to its iteration number. The
contributions with different tags do not interfere and stay apart. What we have here is the same as in Bohr's two-slit example,
where leaving out the device that records the path can change the
answer~\cite[Fig.~3]{Bohr49Einstein}. For a reversible programmer the count is essentially garbage
that still carries some information. Also, since each round leaves a different tag, discarding the
tags does not erase them. It just gives the same data as measuring the guard on every round. If we
do not tag, then the contributions of all iteration counts add into a single map, the infinite sum
of the fourth approach. Category theory calls this map the direct-sum trace of the loop
body~\cite{JSV96,Bartha14QuantumTuringAutomata}, and the geometry of interaction computes it with
its execution formula~\cite{AbramskyHaghverdiScott02GoI}.

\par\medskip\noindent\begin{minipage}[c]{.72\linewidth}
\setlength{\parindent}{1em}\indent
Leaving the count implicit may look exotic, yet optical devices do it routinely. A ring resonator is a closed loop of optical waveguide,
much like a ring of optical fiber, placed beside a straight waveguide
(Inset~\ref{inset:coupler}). Where the two pass close together, light arriving on the
straight guide either continues along it or crosses into the ring,
and light already in the ring either goes around again or crosses
back out. The waves overlap across the gap, so light can pass between the guides.
This junction, called a coupler, plays the role of a loop body with an exit
and a way back. Light that leaves after one trip, after two or after
a hundred all reaches the same output. Under a steady beam of a single
color, these contributions add as
amplitudes~\cite[Eq.~(6)]{Alsing17RingLoss}~\cite[\S~5.3]{AndresMartinez22Thesis},
just like the exits of a loop that leaves its count implicit. In our example the straight amplitude is $3/5$ and each crossing contributes $4i/5$. Crossing twice gives the returns their minus sign: together they contribute $-8/5$ to the direct wave's $3/5$, giving $-1$
(Section~\ref{sec:light}).
\end{minipage}\hfill
\begin{minipage}[c]{.26\linewidth}\centering
\begin{tikzpicture}[x=8.1mm,y=8.1mm,>={Stealth[length=1.2mm,width=.85mm]},
 every node/.style={font=\footnotesize,inner sep=1pt}]
 \sideCoupledRing
 \node[text=flipback] at (0,1.39) {ring};
 \node[anchor=west] at (-2.02,.44) {in};
 \node[anchor=west] at (1.54,.44) {out};
 \node[anchor=east,text=muted] (gap) at (-1.05,.88) {coupler};
 \draw[muted,line width=.38pt] (gap.east) -- (-.54,.32) -- (-.24,.25);
 \foreach \xx/\amp/\col/\lab/\val in {-1.47/.6/flipout/direct/{3/5},0/-1.6/flipback/returns/{-8/5},1.47/-1/ink/out/{-1}}{
   \begin{scope}[shift={(\xx,-.91)}]
     \draw[muted!65,densely dashed,line width=.35pt] (-.52,0)--(.52,0);
     \draw[\col,line width=.85pt,samples=65,domain=0:360,variable=\phase]
       plot ({-.52+1.04*\phase/360},{.30*\amp*sin(\phase)});
     \node[anchor=north,text=\col,align=center] at (0,-.68) {\lab\\$\val$};
   \end{scope}
 }
 \node at (-.735,-.91) {$+$};
 \node at (.735,-.91) {$=$};
\end{tikzpicture}\par\smallskip
\newcounter{ringinset}\refstepcounter{ringinset}\label{inset:coupler}
{\small Inset~\theringinset. The ring coupler.}
\end{minipage}\par\medskip

For branching in superposition, B\u{a}descu and Panangaden suggest looking at optical devices
such as the Mach--Zehnder interferometer~\cite[\S~5]{BadescuPanangaden15}, and we do:
Figure~\ref{fig:ring-model} puts our loop on one of its paths.

\section{Control and termination of quantum loops}\label{sec:control}

Most quantum programs follow Selinger's slogan of quantum data with classical
control~\cite[\S~1]{Selinger04QPL}: a loop measures its guard and terminates as a probabilistic
loop does~\cite[Def.~3.1]{YingFeng10QuantumLoop}. Quantum control instead lets the choice of
branch depend on data in superposition. B\u{a}descu and Panangaden show that such a choice has no
compositional meaning on channels, since branches that differ by a global phase are one channel yet
give different controlled gates, and they find it seemingly incompatible with
recursion~\cite[\S\S~2, 3, 5]{BadescuPanangaden15}.

For loops the proposals differ. Yuan et al.\ show that the classical conditional jump cannot be made to work on data in
superposition, with or without tracking jump history. They conclude that a machine with a program
counter can leave the number of iterations in superposition only below a classical bound that is the
same in every branch~\cite[\S\S~1.2, 1.3]{YuanVillanyiCarbin24QCM}. Their loop is bounded by the
value of a classical argument, and the count is always present as an input, which specifies for each
branch how often to repeat an operation. They pad
the shorter branches by executing no-ops until all branches reach the same control state at the same
step~\cite[\S~6.1, Fig.~7]{YuanVillanyiCarbin24QCM}. Reading the clock then reveals nothing about
the count, which is still in the input. Register-machine compilation likewise computes waits within
a time bound~\cite[\S~5]{ZhangYing25QRM}. Ying, Yu and Feng instead record the history as the loop
runs, such that every round uses a fresh coin~\cite[\S~6]{YingYuFeng12Control}
\cite{Ying14QuantumRecursion}, and Assolini and Di Pierro likewise copy each test into a fresh
qubit~\cite[\S~4]{AssoliniDiPierro25Loops}.

A sort of definiteness seems to be characteristic of treating termination classically. For example,
in all these loops every branch ends at a definite round that an outcome reveals, a bound fixes in
advance, or fresh qubits record. The alternative way to treat termination seems to us more quantum.
It is when we define the loop as an infinite sum over the paths of its control
flow~\cite{Bartha14QuantumTuringAutomata}, where no round is the last. Andr\'es-Mart\'inez in his
thesis gives a new proof that this sum is well defined and also gives a body on which it differs
from the measured loop~\cite[Thm.~3.3.15, \S~3.3.3]{AndresMartinez22Thesis}. Yet he notes that this
reading of a program is not physically sound, because different paths would interact as if their
outputs appeared at one instant. To avoid this he adds a delay, so that only exits at the same time
step interfere~\cite[Introduction, \S~5.1]{AndresMartinez22Thesis}, and when every return takes one
step the time of exit again marks the round. For plane waves in place of particles, he notes,
feedback needs no delay, since such a wave is in a sense everywhere at every
instant~\cite[\S~5.3]{AndresMartinez22Thesis}. We work with such waves, in steady light of one
frequency, where all trips taken around a ring reach the output together.

To ask when a loop terminates is to ask for a count, so the question in a way makes sense only for a
loop that records the count. We therefore sort loops by whether they keep it, measure it or leave it
implicit, which we call erasing the count.

We write the three loops in \textsc{iso}, a small quantum language based on reversible pattern
matching~\cite{CaretteEtAl24,SabryValironVizzotto18}. In this paper a loop body is given as an
explicit table that has one column for each basis input, which is $2^q$ columns for $q$ qubits. With
\code{trace} the state is fed straight back, with $\mathsf{count}_K$ we also count the returns
modulo~$K$, and with \code{while} we measure the guard after each call. To see how they differ, take
the exits on the third and the fifth call, which have made two and four returns. Suppose we start a
bit at zero and flip it on each return. Then both exits leave the bit at zero, so they can still
interfere. If we instead measure the guard on the third call we can tell them apart, because one of
them exits there and the other returns.

\begin{itemize}
\item \textbf{Coherent feedback compiles to a unitary gate.} We compile Bartha's finite unitary trace~\cite[Thm.~8]{Bartha14QuantumTuringAutomata} to a loop-free clause table by eliminating one return value at a time, following Andr\'es-Mart\'inez~\cite[proof of Thm.~3.3.15]{AndresMartinez22Thesis} (Section~\ref{sec:trace}).
\item \textbf{Optics already builds the coherent loop.} For a unitary whose matrix is known, a
lossless optical network in steady light realizes the same trace. We show that this fits the
physical interpretation that Fairbanks and Selinger leave open~\cite[\S~1,
App.~B]{FairbanksSelinger25Traces} (Section~\ref{sec:light}).
\item \textbf{We get the ability to keep and measure from two universal constructions.} We use information
effects, initially formulated by James and Sabry to recover irreversible classical programs from
reversible ones~\cite{JamesSabry12InformationEffects}. Later, Heunen and Kaarsgaard recovered
measurement from unitaries using the same two effects~\cite{HeunenKaarsgaard22Effects}. The first effect gives us the ability to allocate, which we use to implement the counter, and the
second gives the ability to hide, which we use to discard the counter~\cite{HeunenKaarsgaard22Effects,HuotStaton18}. We show that using the returning measurement outcome as classical feedback and discarding an exact
count give the same \code{while} loop. This loop terminates with probability one
(Section~\ref{sec:effects}).
\item \textbf{Forgetting can be certified.} With $m$ returning basis values and a nonempty input,
  we check whether the first $m+1$ exit maps are scalar multiples of one nonzero exit.
  The measured and coherent loops are then interchangeable in every channel context (Section~\ref{sec:agreement}).
\item \textbf{The coherent loop can be probed without a count register.} Only one probe qubit is enough for us to estimate how much weight circulates in the loop. We can do
this by comparing two nearby return phases and then dividing the difference of the probe's two
outcome frequencies by the gap between the phases. If we average that weight over all phases, we get
the measured loop's mean number of returns (Section~\ref{sec:phase}).
\end{itemize}

\section{Finite programs in \textsc{iso}}\label{sec:iso}
An iso $\omega:a\leftrightarrow b$ is a reversible program between finite types. The types are those
of $\Pi$, where $0$ has no values, $1$ has just the value $*$, a value of $a+b$ is a tagged value,
and a value of $a\otimes b$ is a pair~\cite[\S~3.1]{HeunenKaarsgaard22Effects}. For each basis value
$s\in\mathcal B(a)$ we get a vector $\ket s$. Note that in $1+1$ the two copies of $*$ are told
apart only by their tags.

\subsection{Syntax}

A clause $v\leftrightarrow e$ binds the variables of $v$ in $e$. For example, $\mathrm{left}\,x$
matches $\mathrm{left}\,s$ and binds $x$ to $s$.

A variable can occur only once in a pattern. On the right of a clause we use brackets to group a
finite superposition. Isos are built from clause tables and from earlier definitions. We have
$\oplus$, which chooses a program by the tag of its input, $\otimes$, which acts on both parts of a
pair, and the dagger, which reverses the iso. If we want to run two isos in sequence on a closed
term $t$ we write \code{f; g on t}, and this passes the output of \code{f} to \code{g}.

\par\smallskip\noindent\begin{minipage}[c]{.53\linewidth}\centering
$\displaystyle \begin{aligned}
v&::=*\mid x\mid\mathrm{left}\,v\mid\mathrm{right}\,v\mid\langle v_1,v_2\rangle,\\
p,q&::=*\mid x\mid\langle p,q\rangle,\\
e&::=v\mid\textstyle\sum_i\alpha_i e_i
       \mid\mathsf{let}\ p=\omega\,q\ \mathsf{in}\ e,\\
\mathcal T&::=\{v_i\leftrightarrow e_i\}_{i\in I},
       \qquad t::=e\mid\omega\,t,\\
\omega&::=f\mid\mathcal T\mid\omega;\omega
       \mid\omega\oplus\omega\mid\omega\otimes\omega
       \mid\omega^\dagger.
\end{aligned}$
\end{minipage}\hfill\begin{minipage}[c]{.45\linewidth}
A clause pattern $v$ can test a tag. In a local call $q$ assembles the argument and $p$ binds the result for $e$. Since one continuation accepts every basis output, its pattern uses only unit, pairs and variables.
\end{minipage}\par\smallskip

An ordinary reversible function in \textsc{iso} has a signature \code{f :: a <-> b} and a body \code{f = omega}. For loop
bodies we also have the declaration $\kw{round}\ f:a+c=\mathcal T$, which gives $f$ the type
$(a+c)\leftrightarrow(a+c)$, so the external type $a$ is the same on both sides. The outer tag acts
as the guard and it selects the port. The tag \kw{exit} ($\mathrm{left}$) carries an external value
of $a$, and \kw{back} ($\mathrm{right}$) carries a return of $c$. We write \kw{Unit} for $1$ and
\code{unit} for $*$. At \kw{Qubit}, which is $1+1$, we write \code{0} and \code{1} for
$\mathrm{left}\,*$ and $\mathrm{right}\,*$. So \code{exit 0} expands to
$\mathrm{left}\,(\mathrm{left}\,*)$, where one tag is for the port and the other is for its payload.

In our first round both ports carry \kw{Unit}. One call rotates the guard by $\theta=\arccos(3/5)$
in the ordered basis \code{exit unit}, \code{back unit}.
\par\smallskip\noindent\begin{minipage}{.67\linewidth}
\begin{lstlisting}[xleftmargin=0pt]
round guardRound : Unit + Unit = {
  exit unit <-> [ 3/5 . exit unit + 4/5 . back unit];
  back unit <-> [-4/5 . exit unit + 3/5 . back unit]
}
\end{lstlisting}
\end{minipage}\hfill
\begin{minipage}{.32\linewidth}\raggedleft
\begin{tikzpicture}[kme circuit,>={Stealth[length=1.1mm,width=.8mm]}]
 \node[kme gate,inner xsep=4pt,inner ysep=5pt] (r) {
   \setlength{\arraycolsep}{2.5pt}$R_\theta=\begin{pmatrix}
      \cos\theta & -\sin\theta\\
      \sin\theta &  \cos\theta
   \end{pmatrix}$
 };
 \foreach \h/\c/\tagname/\side in {2.6/flipout/exit/above,-2.6/flipback/back/below}{
   \coordinate (in) at ([yshift=\h mm]r.west);
   \coordinate (out) at ([yshift=\h mm]r.east);
   \node[\side=1.5pt,inner sep=1pt,text=\c] at ([xshift=-3.8mm]in) {\kw{\tagname}};
   \draw[\c,->] ([xshift=-7.5mm]in) -- (in);
   \draw[\c,->] (out) -- ([xshift=7.5mm]out);
   \node[\side=1.5pt,inner sep=1pt,text=\c] at ([xshift=4mm]out) {\kw{\tagname}};
 }
 \foreach \side/\offset in {west/-4,east/4}
   \node[inner sep=0pt,text=muted] at ([xshift=\offset mm]r.\side) {$\oplus$};
 \node[below=2pt of r,inner sep=0pt]
   {$\cos\theta=\tfrac35,\qquad \sin\theta=\tfrac45$};
\end{tikzpicture}
\end{minipage}\par\smallskip

On \code{exit unit} the dots scale the two outputs and we get
$(3/5)\ket{\mathsf{exit}\,*}+(4/5)\ket{\mathsf{back}\,*}$, which is the first column of $R_\theta$.
The second column comes from \code{back unit}. Later the loop will connect the return ports.

If we unfold the names in an iso and replace each checked table by its matrix atom, we get what we
call a \emph{matrix combinator}. For \code{guardRound} the atom is $[R_\theta]$.
\[
  \kappa ::= [M] \mid \kappa;\kappa \mid \kappa\oplus\kappa
              \mid \kappa\otimes\kappa \mid \kappa^\dagger .
\]

\subsection{Statics}
\newsavebox{\entryview}
\sbox{\entryview}{\begin{tikzpicture}[kme circuit,every node/.style={font=\small,inner sep=1pt}]
 \fill[flipback!10] (.77,-.62) rectangle (1.60,.56);
 \draw[ink] (.10,.56)--(0,.56)--(0,-.62)--(.10,-.62)
             (1.50,.56)--(1.60,.56)--(1.60,-.62)--(1.50,-.62);
 \node[text=flipout] at (.36,.80) {\kw{exit}};
 \node[text=flipback] at (1.31,.80) {\kw{back}};
 \node[anchor=east,text=flipout] at (-.09,.27) {\kw{exit}};
 \node[anchor=east,text=flipback] at (-.09,-.33) {\kw{back}};
 \node at (.36,.27) {$3/5$};
 \node[draw=flipback,rounded corners=1pt,inner sep=1.5pt] at (1.19,.27) {$-4/5$};
 \node at (.36,-.33) {$4/5$};
 \node at (1.19,-.33) {$3/5$};

\end{tikzpicture}}
\noindent\begin{minipage}[c]{\dimexpr\linewidth-\wd\entryview-1.2em\relax}
To check a table $\omega:a\leftrightarrow b$, we first check that
each basis input of $a$ matches exactly one clause and that each
output expression has type $b$ under the variables its pattern binds.
On basis input $s$, the clause gives column $s$ of the table's matrix $M$.
Its row $t$ is the amplitude for output $t$. The marked entry takes \kw{back} to \kw{exit}.
\end{minipage}\hspace{1.2em}\begin{minipage}[c]{\wd\entryview}\usebox{\entryview}\end{minipage}\par\smallskip

For \code{guardRound} both columns have squared norm one. In their inner product the exit row gives
$-12/25$ and the back row gives $12/25$, so the two cancel (Appendix Figure~\ref{fig:column-test}).
In general we check that $M$ is square and $M^\dagger M=I$, where the dagger is the conjugate
transpose. The diagonal of this product tests every squared norm, and the off-diagonal entries test
every pair of different columns.

The judgment $\Sigma;\Delta\vdash e:b$ says that $e$ has output type $b$, given the earlier iso
definitions $\Sigma$ and the context $\Delta$ of value variables. Variables are used linearly, so in
a pair pattern $\langle v_1,v_2\rangle$ the context $\Delta$ is split between the two components, whereas a superposition offers alternatives, and each
alternative uses the same variables only once. A local call splits the variables between its argument and its continuation, and the result
pattern of the call binds fresh variables for the continuation.

The judgment $\Sigma\vdash\omega:a\leftrightarrow b$ checks tables and matrix atoms by the
same column test, which is decidable over fields such as $\mathbb Q(i,\sqrt2)$. For a
composite we check that the interfaces match. Checking a table evaluates its clauses, but
a named call uses a shorter declaration prefix and an inline call a smaller subprogram.
Induction on lexicographic order ensures that checking and evaluation terminate
(Appendix~\ref{app:rules})~\cite[\S\S~2,
5]{SabryValironVizzotto18}~\cite[Ch.~3]{Lemonnier24}.

\subsection{Dynamics}
To compute a column of $M$, we match a basis input
against its clause. With the resulting bindings $\gamma$, a value $v$
gives $\ket{v[\gamma]}$ and a sum gives the weighted sum of its vectors.
A local \kw{let} uses each basis output of the called iso to bind the continuation's
variables, then adds the resulting vectors with their amplitudes.
We write $\Sigma;\gamma\vdash e\Downarrow\psi$ for its output vector under the declarations $\Sigma$.

For \code{guardRound}, elaboration gives the atom $[R_\theta]$ and evaluation returns its
matrix $R_\theta$. In general, if elaboration gives
$\mathcal E_\Sigma(\omega)=\kappa$ and $\kappa\Downarrow M$, we write
$\Sigma\vdash\omega\Downarrow M$. Applying the program to a closed input
$\Sigma\vdash t\Downarrow\psi$ then gives $\Sigma\vdash\omega\,t\Downarrow M\psi$.

\par\smallskip\noindent\begin{minipage}[c]{0.49\linewidth}
On \code{exit unit} the first call to \code{guardRound} gives both tags. A second call
weights its two columns by the first call's amplitudes.
\end{minipage}\hfill\begin{minipage}[c]{0.49\linewidth}\centering
$\displaystyle \frac35\binom{3/5}{4/5}+\frac45\binom{-4/5}{3/5}
  =\binom{-7/25}{24/25}.$
\end{minipage}\par\smallskip
The second call receives the whole output of the first, so $\kappa\Downarrow M$ and $\lambda\Downarrow N$ give $\kappa;\lambda\Downarrow NM$. Sum, tensor and dagger take the direct sum, tensor product and conjugate transpose of these matrices.

\subsection{Denotation}
\par\smallskip\noindent\begin{minipage}[c]{0.46\linewidth}
A type $a$ denotes $\sem a=\C^{\mathcal B(a)}$. Thus $0$ denotes the zero space and $1$
denotes $\C$, with direct sum and tensor for sums and products. The clauses give the columns of
$\sem\omega:\sem a\to\sem b$. For \code{guardRound} linearity therefore gives the rotation shown here.
\end{minipage}\hfill\begin{minipage}[c]{0.52\linewidth}\centering
$\displaystyle \begin{aligned} R_\theta\binom uv
  &=u\binom{3/5}{4/5}+v\binom{-4/5}{3/5}\\
  &=\binom{(3u-4v)/5}{(4u+3v)/5}.\end{aligned}$
\end{minipage}\par\smallskip
The column check makes this map unitary (Appendix~\ref{app:rules}).

\section{The coherent loop as a sum of exits}\label{sec:trace}
If we put two calls in sequence, both outputs of \code{guardRound} enter the next call. If, however, we close the return wire instead, only the lower output goes
around. Then the upper output sends $3/5$ to
the caller, and the later exits are added to it there.

\subsection{From a round to its exits}

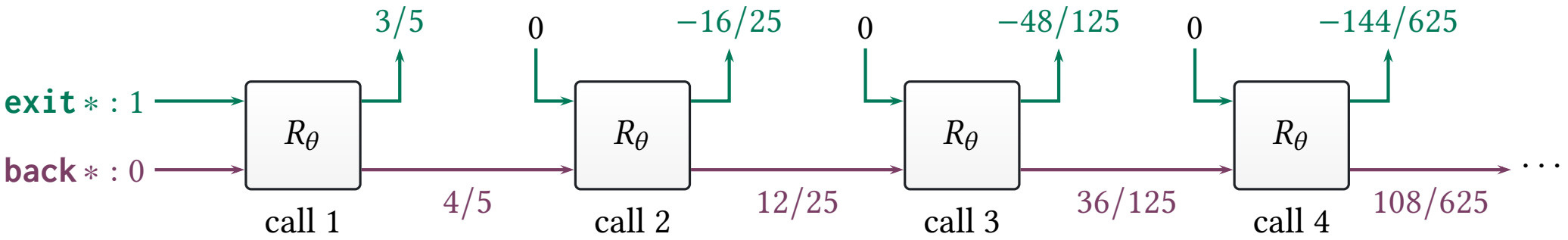
\begin{figure}[!htbp]\centering
\begin{tikzpicture}[kme circuit,x=.96cm,>={Stealth[length=1.2mm,width=.8mm]},
 ext/.style={draw=flipout,line width=.8pt},
 ret/.style={draw=flipback,line width=.8pt}]
 \foreach \x/\n/\out in {0/1/{3/5},3/2/{-16/25},6/3/{-48/125},9/4/{-144/625}}{
   \node[kme gate,minimum width=1cm,minimum height=.94cm]
     (g\n) at (\x,0) {$R_\theta$};
   \node[below=2pt] at (g\n.south) {call \n};
   \draw[ext,->] (g\n.east |- 0,.30) -- (\x+.88,.30) -- (\x+.88,.76)
     node[above,text=flipout] {$\out$};
 }
 \draw[ext,->] (-1.35,.30) node[left,text=flipout] {$\kw{exit}\,*:1$} -- (g1.west |- 0,.30);
 \draw[ret,->] (-1.35,-.30) node[left,text=flipback] {$\kw{back}\,*:0$} -- (g1.west |- 0,-.30);
 \foreach \x/\n/\prev/\amp in {3/2/1/{4/5},6/3/2/{12/25},9/4/3/{36/125}}{
   \draw[ext,->] (\x-.88,.76) node[above] {$0$} -- (\x-.88,.30)
     -- (g\n.west |- 0,.30);
   \draw[ret,->] (g\prev.east |- 0,-.30)
     -- node[below=2pt,text=flipback] {$\amp$} (g\n.west |- 0,-.30);
 }
 \draw[ret,->] (g4.east |- 0,-.30)
   -- node[below=2pt,text=flipback] {$108/625$} (11,-.30) node[right] {$\cdots$};
\end{tikzpicture}
\caption{Four calls to \code{guardRound}. The upper outputs go to the caller: the first two add to $-1/25$ and all of them to
$3/5-16/25-48/125-144/625-\cdots=-1$. The lower wire returns amplitude to the next call,
whose external input is zero.}\label{fig:scalar-loop}
\Description{The external contributions are three fifths, minus sixteen
twenty-fifths, minus forty-eight over 125, and minus 144 over 625.
The successive returns are four fifths, twelve twenty-fifths,
36 over 125, and 108 over 625, which enters the fifth call.}
\end{figure}

If we follow the $4/5$ on the lower wire in Figure~\ref{fig:scalar-loop}, the second call sends
$(4/5)(-4/5)=-16/25$ to the upper port and sends $(4/5)(3/5)=12/25$ back for a third call. A
classical reversible body would follow just one path on each basis input, but here several exits
reach the same port. We number the trips only to work out what each of them contributes, and the
program itself puts no trip number on the output. So there is nothing at the output that
distinguishes the exits, and what reaches the caller is only their sum.
\paragraph{Syntax and statics.}
Elaboration turns \code{trace guardRound} into $\mathsf{trace}_1[R_\theta]$. Both rules
close the same wire, one on source clauses and one on their matrix:
\[
 \underbrace{\frac{\Sigma\vdash\omega:a+c\leftrightarrow b+c}
      {\Sigma\vdash\mathsf{trace}_c\,\omega:a\leftrightarrow b}}_
      {\text{source iso}}
 \qquad
 \underbrace{\frac{\kappa:a+c\leftrightarrow b+c}
      {\mathsf{trace}_c\,\kappa:a\leftrightarrow b}}_
      {\text{matrix combinator}} .
\]
Elaboration preserves this connection: $\mathcal E_\Sigma(\mathsf{trace}_c\,\omega)=\mathsf{trace}_c\,\mathcal E_\Sigma(\omega)$. In \code{trace f; g} we close \code{f} first. The body is unitary and has the same return type $c$ on both sides, so its external dimensions agree. A \kw{round} also uses the same external type. This is the do-while interface of
\textsf{qWhile}~\cite[\S~5.1]{AndresMartinez22Thesis}, using Bartha's trace on finite
types as proposed by Lemonnier~\cite[\S~5.2.3]{Lemonnier24}.

\begin{figure}[!htbp]\centering
\noindent\begin{minipage}[c]{.48\linewidth}\centering
{\small (a) Circuit}\quad$\Tr^P(F_g;\widehat U_g;F_g^{-1})$\par
\includegraphics[width=.98\linewidth,alt={Circuit view of the coherent loop. The middle gate acts on guard and payload. Its exit reaches the caller and its return feeds the next call.}]{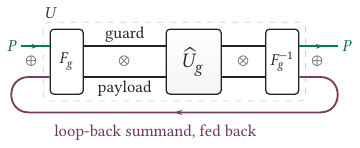}
\end{minipage}\hfill
\begin{minipage}[c]{.48\linewidth}\centering
{\small (b) Sheets}\par
\includegraphics[height=29mm,alt={Sheet view of the same coherent loop.}]{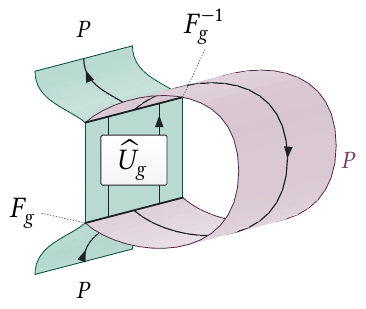}
\end{minipage}\par
\caption{For a common payload $P$, read the circuit rightward and the sheets upward. Separate sheets carry alternatives
($\oplus$), and wires on one sheet carry pairs ($\otimes$)~\cite[Defs.~16, 18--20, 22]{ComfortDelpeuchHedges20Sheets}.
The middle box acts by $\widehat U_g=F_g U F_g^{-1}$. After $F_g^{-1}$ separates the ports, closing the return gives the direct-sum trace $P\to P$~\cite{JSV96,Bartha14QuantumTuringAutomata}.}
\label{view:coherent-term}
\Description{Circuit and sheet views of the same coherent loop. The middle gate acts on guard
and payload. Its exit reaches the caller and its return feeds the next call.}
\end{figure}

In Figure~\ref{view:coherent-term} the gates are maps in $\mathsf{Unitary}$, the category of finite-dimensional Hilbert spaces and unitary maps. The guard factorization $F_g:P\oplus P\to\C^2\otimes P$ puts both alternatives on one sheet.

\paragraph{The exit maps.}
For a body $\beta:a+c\leftrightarrow b+c$, write $X=\sem a$,
$X'=\sem b$ and $Y=\sem c$. Group the columns of its matrix $U$ by
input tag and the rows by output tag. On external input $u$ and return $y$,
\begin{equation}\label{eq:body-blocks}
 U\binom{u}{y}=
 \begin{pmatrix}
 \textcolor{flipout}{A}&\textcolor{flipback}{B}\\
 \textcolor{flipout}{C}&\textcolor{flipback}{D}
 \end{pmatrix}\binom{u}{y}
 =\binom{Au+By}{Cu+Dy}.
\end{equation}
For \code{guardRound} these columns are $(3/5,4/5)$ and $(-4/5,3/5)$. In $\mathbf{FdHilb}$, which has the same spaces and all linear maps, the four blocks have types $A:X\to X'$, $B:Y\to X'$, $C:X\to Y$ and $D:Y\to Y$. Both sides have $m=\dim Y$ return values, leaving $n=\dim X=\dim X'$ external ones.

The first call sends $Au$ outside and sends $Cu$ back. The next call then takes $(0,Cu)$ to
$(BCu,DCu)$. In general the amplitude that leaves after $k+1$ returns has entered through $C$,
passed through $D$ another $k$ times and then left through $B$. If we write $x_k:X\to X'$ for the
exit after $k$ returns, we get
\begin{equation}\label{eq:exits}
 x_0=A,\qquad x_{k+1}=BD^kC.
\end{equation}
So after $k+1$ calls the exits $x_0u,\ldots,x_ku$ have reached the external output, and $D^kCu$ is
what remains on the wire. If we add all the exits we get the execution formula
$\sem{\mathsf{trace}_c\,\beta}=L=\sum_{k\ge0}x_k$~\cite{Girard95GoI,AbramskyHaghverdiScott02GoI}.
In the ring, $x_0$ is the direct path and $x_k$ is the light that made $k$ trips.

Is it possible for some amplitude to circulate forever? The only returns that can do this are the
ones in $Y_0=\bigcap_{j\ge0}\ker BD^j$. Since every state there returns with its full norm, a
unitary body carries $0\oplus Y_0$ onto itself. An external input $(u,0)$, on the other hand, lies
in the orthogonal complement, and so its returns stay in $Y_1=Y_0^\perp$, where the powers of $D$
decay geometrically (Appendix~\ref{app:total}). This is the reason why all the incoming probability
eventually exits.

\subsection{Computing the sum without a last round}

\begin{figure}[!htbp]\centering
\begin{minipage}[c]{.59\linewidth}\centering
\includegraphics[width=\linewidth,alt={The open body has separate external and return sheets. With external input amplitude one, the return amplitude solves y = 4/5 + (3/5)y, so both ends of the return sheet carry two. The external output is 3/5 minus (4/5) times two, or minus one.}]{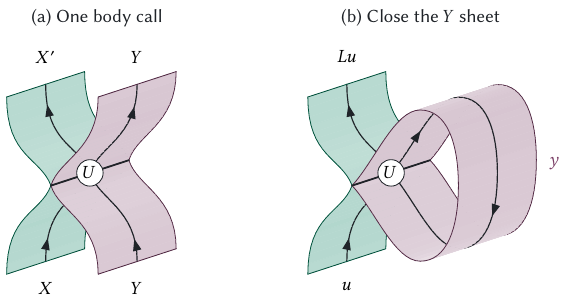}
\end{minipage}\hfill
\begin{minipage}[c]{.38\linewidth}\raggedright
Both ends of the return sheet carry the same amplitude $y$.
For $u=1$ the wire equation gives
\[
 \tfrac25y=\tfrac45,\qquad \textcolor{flipback}{y=2}.
\]
The external output receives $3/5$ directly and $-4/5$ of each return,
giving $3/5-(4/5)y=\textcolor{flipout}{-1}$. Thus
\[
 R_\theta\underbrace{\binom{1}{\textcolor{flipback}{2}}}_{(u,y)}
   =\underbrace{\binom{\textcolor{flipout}{-1}}{\textcolor{flipback}{2}}}_{(Lu,y)}.
\]
\end{minipage}
\caption{In $\mathsf{Unitary}$, the open body at left is
$U:X\oplus Y\to X'\oplus Y$. Joining the two ends of the purple
$Y$ sheet at right gives its direct-sum trace
$L=\Tr^Y(U):X\to X'$.}\label{fig:28-sheets}
\Description{The open body has separate external and return sheets.
With external input amplitude one, the return amplitude solves y = 4/5 + (3/5)y,
so both ends of the return sheet carry two. The external output is 3/5 minus
(4/5) times two, or minus one.}
\end{figure}

On input \code{unit}, \code{guardRound} sends $4/5$ back on its first call, and on each later call
it sends back $3/5$ of what it receives (Figure~\ref{fig:scalar-loop}). If $y$ is the sum of the
returns, then the later terms add up to $(3/5)y$.
\[
 y=\frac45+
   \underbrace{\frac{12}{25}+\frac{36}{125}+\frac{108}{625}+
               \frac{324}{3125}+\cdots}_{(3/5)y}
   =\frac45+\frac35y.
\]
We call this the \emph{wire equation} for \code{guardRound}. In general, $Cu$ enters the return wire
first and each later call applies $D$ to what is on the wire, so the sum satisfies
$y=Cu+DCu+D^2Cu+\cdots=Cu+Dy$. What the caller receives is the immediate exit $Au$ together with
$By$, as shown in Figure~\ref{fig:28-sheets}.

\begin{theorem}[Finite feedback]\label{thm:total}
For a finite unitary body, $Y_0$ and $Y_1=Y_0^\perp$ reduce $D$, $C$ maps into $Y_1$, and
the powers of $D|_{Y_1}$ decay geometrically. The exits sum absolutely to a unitary $L$ and
satisfy $\sum_k x_k^\dagger x_k=I_X$. Every input $u$ admits a solution of $y=Cu+Dy$, and
each solution gives $Lu=Au+By$.
\end{theorem}
To see why, note that the first call splits $\|u\|^2$ into $\|Au\|^2+\|Cu\|^2$, and the next call
splits $\|Cu\|^2$ into $\|BCu\|^2+\|DCu\|^2$. Since the weight that remains on the wire tends to
zero, the squared exit norms add up to $\|u\|^2$. When we close the wire we have $U(u,y)=(Lu,y)$,
and canceling $\|y\|^2$ on both sides shows that $\|Lu\|=\|u\|$. The external dimensions are equal,
so $L$ is unitary, as in Bartha's finite trace theorem~\cite[Thms.~4,
7--8]{Bartha14QuantumTuringAutomata}. The decay bound is proved in Appendix~\ref{app:total}.

\par\noindent\begin{minipage}[c]{.46\linewidth}
Let column $s$ of $F$ sum the returns of input $\ket s$. The wire equations read $(I_Y-D)F=C$, and column $s$ of $A+BF$ is the output.
\end{minipage}\hfill\begin{minipage}[c]{.52\linewidth}\centering
$\displaystyle\frac{\kappa\Downarrow U\quad U=\left(\begin{smallmatrix}A&B\\C&D\end{smallmatrix}\right)
 \quad F:X\to Y\quad (I_Y-D)F=C}
 {\mathsf{trace}_c\,\kappa\Downarrow A+BF}.$
\end{minipage}\par

\paragraph{An undetermined return.}
For \code{guardRound} we divided by $1-3/5$. To see why $I_Y-D$
can have no inverse, keep the original return on \code{back 1} and
let a second value, \code{back 0}, return to itself.

\par\smallskip\noindent\begin{minipage}[c]{.645\linewidth}
\begin{lstlisting}[xleftmargin=0pt]
round extraPort : Unit + Qubit = {
  exit unit <-> [ 3/5 . exit unit + 4/5 . back 1];
  back 1    <-> [-4/5 . exit unit + 3/5 . back 1];
  back 0    <-> back 0
}
\end{lstlisting}
\end{minipage}\hfill
\begin{minipage}[c]{.345\linewidth}\centering
\begin{tikzpicture}[kme circuit,x=.78cm,>={Stealth[length=1.3mm,width=.9mm]}]
  \node[kme gate,minimum height=7mm] (live) at (0,0) {$R_\theta$};
  \node[kme gate,minimum height=7mm] (trapped) at (3.05,0) {$I_1$};
  \draw[flipout,->] (-1.26,.18) node[above] {$u$} -- (live.west |- 0,.18);
  \draw[flipout,->] (live.east |- 0,.18) -- (1.19,.18) node[above] {$Lu$};
  \foreach \gate/\x/\wireColour/\returnSpace in {live/0/flipback/Y_1{=}Y_0^\perp,trapped/3.05/quiet/Y_0} {
    \begin{scope}[shift={(\x,0)}]
      \draw[\wireColour] (\gate.east |- 0,-.17) -- (.93,-.17)
        arc[start angle=90,end angle=-90,radius=2.5mm] -- (-.93,-.67)
        arc[start angle=-90,end angle=-270,radius=2.5mm] -- (\gate.west |- 0,-.17);
      \draw[\wireColour,->] (.19,-.67) -- (-.12,-.67);
      \node[below,text=\wireColour] at (0,-.70) {$\returnSpace$};
    \end{scope}
  }
  \node[text=flipback,below] at (0,-1.09) {\code{back 1}};
  \node[text=quiet,below] at (3.05,-1.09) {\code{back 0}};
  \node at (1.54,-.16) {$\oplus$};
\end{tikzpicture}
\end{minipage}\par\smallskip
Here \code{back 0} spans the trapped space $Y_0$ of
Theorem~\ref{thm:total}, and \code{back 1} spans its orthogonal
complement $Y_1=Y_0^\perp$. The rotation gives
$y_1=\tfrac45u+\tfrac35y_1$, so $y_1=2u$. The identity gives
$y_0=y_0$ for every $y_0$, so $I_Y-D=\operatorname{diag}(2/5,0)$ in the order (\code{back 1}, \code{back 0})
has no inverse. Starting from $u$ gives $y_0=0$ because no call reaches
\code{back 0}. Only \code{back 1} feeds the exit, so every choice of
$y_0$ gives $(3/5)u-(4/5)y_1=-u$.

\begin{wrapfigure}{r}{.28\linewidth}\centering
\begin{tikzpicture}[kme circuit,>={Stealth[length=1.25mm,width=.85mm]}]
 \node[kme gate,minimum height=9mm] (u) at (0,0) {$U$};
 \draw[flipout,->] (-1.02,.25) node[left] {$0$} -- (u.west |- 0,.25);
 \draw[flipout,->] (u.east |- 0,.25) -- (1.02,.25) node[right] {$Bw$};
 \draw[flipback,->] (-1.02,-.25) node[left] {$w$} -- (u.west |- 0,-.25);
 \draw[flipback,->] (u.east |- 0,-.25) -- (1.02,-.25) node[right] {$Dw=w$};
 \node[below=4pt] at (0,-.49)
   {$\|w\|^2=\textcolor{flipout}{\|Bw\|^2}+\textcolor{flipback}{\|w\|^2}$};
\end{tikzpicture}
\end{wrapfigure}
For input $u$, the sum of the returns gives one solution $y$. Suppose $y+w$ is another solution, so
that the outputs differ by $Bw$. If we subtract the two wire equations, the common first return $Cu$
cancels and we are left with $Dw=w$. This means that one call returns the whole difference
unchanged, as the lower inset shows. But $U$ preserves the norm, so nothing can remain at the exit
($Bw=0$), and both solutions give the caller the same $Au+By$.

So far we used the wire to feed amplitude from one call to the next. Czachor uses the same
connection as a model of a wormhole, where the later output of one port is fed back to its earlier
input~\cite[Eqs.~(6)--(7)]{Czachor19Ring}. Recall the grandfather paradox, in which a traveler goes
back and prevents their own departure. In Czachor's model this encounter happens at the entrance,
where the incoming wave meets the wave that has already gone around the loop. For a lossless loop
with $I_Y-D$ invertible, if we add the amplitudes of all trips we get a unitary map on the outside
port. So for a traveler who tries to enter, it is as if the universe had placed a mirror across the
doorway, and all the probability eventually comes back to the outside. Now if there is a perfect absorber, by which we mean one that takes in everything that reaches it,
inside the wormhole, it cuts off the wave that made the entrance act like a mirror.
Then, if the entrance sends some of the incoming wave into the loop, the traveler has a chance to
step through. But it is a one-way ticket, because the absorber stops them before they can complete
the trip~\cite[Thm.~1 and \S~IV]{Czachor19Ring}.

Czachor calls this reflection \emph{chronology protection} for a wormhole that already exists~\cite[\S~I]{Czachor19Ring}. Hawking and Visser ask the earlier question of what prevents one from forming~\cite{Hawking92Chronology,Visser93Chronology}.

When a single complex amplitude returns unchanged, Czachor observes
that its port is isolated, just like \code{back 0}. He asks what happens
with more return ports~\cite[arXiv v8, after Eq.~(45)]{Czachor19Ring}.
Bartha's work on quantum Turing automata gives the finite answer:
he proved that the paths to the exit sum to an isometry for any finite
isometric body, even if $I_Y-D$ is singular~\cite[Eq.~(1), Thm.~8]{Bartha14QuantumTuringAutomata}.
Here $Bw=0$ shows why the caller gets the same output from any solution.

\subsection{Compiling away the loop}\label{sec:eliminate}
Building on Bartha's proof, Andr\'es-Mart\'inez eliminates one return
value at a time for finite contractions~\cite[Thm.~3.3.15, Cor.~3.3.16,
comparison on pp.~165--166]{AndresMartinez22Thesis}. We use that construction to write
the clauses of $L=A+BF$. In \code{guardRound} the first clause sends
$3/5$ to \code{exit unit} and $4/5$ to \code{back unit}. To replace
\code{back unit} in that clause, we sum the exits from that port.

\par\smallskip\noindent
\begin{minipage}[c]{.49\linewidth}\centering
\begin{tikzpicture}[kme circuit,>={Stealth[length=1.25mm,width=.9mm]},
 tag/.style={draw,rounded corners=1.2pt,inner xsep=3pt,inner ysep=2.5pt},
 ex/.style={tag,draw=flipout,fill=flipout!7},
 rt/.style={tag,draw=flipback,fill=flipback!7},
 fromex/.style={draw=flipout,->,line width=.65pt},
 fromrt/.style={draw=flipback,->,line width=.65pt}]
 \node[ex,label={above:input}] (i) at (0,0) {\code{exit unit}};
 \node[ex,label={above:output}] (o) at (4.15,0) {\code{exit unit}};
 \node[rt] (r) at (2.075,-1.12) {\code{back unit}};
 \draw[fromex] (i) -- node[above] {$A=3/5$} (o);
 \draw[fromex] (i.south) to[out=-90,in=180] node[pos=.48,below left] {$C=4/5$} (r.west);
 \draw[fromrt] (r.east) to[out=0,in=-90] node[pos=.52,below right] {$B=-4/5$} (o.south);
 \draw[fromrt] ([xshift=2.4mm]r.south)
   arc[start angle=38,end angle=-218,radius=3.05mm]
   node[pos=.5,below=1.3pt] {$D=3/5$};
\end{tikzpicture}
\end{minipage}\hfill
\begin{minipage}[c]{.48\linewidth}
On input \code{back unit}, each further return contributes a factor $D$. The exits sum to
\[
 B+BD+BD^2+\cdots
   =\frac{\textcolor{flipback}{B}}{1-\textcolor{flipback}{D}}=-2.
\]
The first clause sends $C=4/5$ there, giving $(4/5)(-2)$.
The wire equation groups the same factors as
$BF=(-4/5)\cdot2$, with $F=C/(1-D)$.
\end{minipage}\par\smallskip

In the first clause we replace \code{back unit} by $-2\,(\code{exit unit})$.
Now both terms leave by the same port, and so we can add their coefficients and drop the external
tag.
\[
 \code{exit unit}\;\leftrightarrow\;
 \tfrac35\,(\code{exit unit})+\tfrac45\bigl(-2\,(\code{exit unit})\bigr)
 =-\code{exit unit}
 \qquad\leadsto\qquad \{*\leftrightarrow-1\cdot *\}.
\]

In \code{flipRound}, each call rotates the guard and flips a data bit. Both clauses call
\code{X}, which swaps \code{0} and \code{1}, before forming their outputs (Appendix~\ref{app:flip}).
\par\smallskip\noindent\begin{minipage}[c]{.76\linewidth}
\begin{lstlisting}[xleftmargin=0pt]
round flipRound : Qubit + Qubit = {
  exit x <-> let y = X x in [ 3/5 . exit y + 4/5 . back y];
  back x <-> let y = X x in [-4/5 . exit y + 3/5 . back y]
}
\end{lstlisting}
\end{minipage}\hfill
\begin{minipage}[c]{.22\linewidth}\centering
$U_{\rm flip}=R_\theta\otimes\mathsf X$
\end{minipage}\par\smallskip
Neither \code{back 0} nor \code{back 1} therefore returns to itself in one call.
Follow \code{back 1} in Figure~\ref{fig:42-elim-flip}. It can return to
\code{back 0} and then to \code{back 1}, with amplitude $3/5$ each way.
Removing \code{back 0} turns those two steps into a single return with
amplitude $9/25$. We therefore divide the remaining exits of \code{back 1}
by $1-9/25$ before substituting them in the external clauses.

\begin{figure}[!htbp]\centering
\begingroup
\newcommand{\ex}[1]{\kw{exit}\,#1}
\newcommand{\bk}[1]{\kw{back}\,#1}
\newcommand{\subst}[1]{\underline{\textcolor{flipback}{#1}}}
\begin{tabular*}{\linewidth}{@{}l@{\extracolsep{\fill}}l@{}}
\textbf{One call} &
$\begin{array}{@{}r@{\,\mapsto\,}l@{\qquad}r@{\,\mapsto\,}l@{}}
 \ex0 & \tfrac35\ex1+\tfrac45\bk1 & \ex1 & \tfrac35\ex0+\tfrac45\subst{\bk0} \\[3pt]
 \bk0 & -\tfrac45\ex1+\tfrac35\bk1 & \bk1 & -\tfrac45\ex0+\tfrac35\subst{\bk0}
\end{array}$ \\ \addlinespace[4pt]
\shortstack[l]{\textbf{Remove}\\\code{back 0}} &
$\begin{aligned}
 \ex1 &\mapsto \tfrac35\ex0+\tfrac45\subst{\bigl(-\tfrac45\ex1+\tfrac35\bk1\bigr)}
       =\tfrac35\ex0-\tfrac{16}{25}\ex1+\tfrac{12}{25}\bk1,\\[2pt]
 \bk1 &\mapsto -\tfrac45\ex0+\tfrac35\subst{\bigl(-\tfrac45\ex1+\tfrac35\bk1\bigr)}
       =-\tfrac45\ex0-\tfrac{12}{25}\ex1+\subst{\tfrac9{25}\bk1}.
\end{aligned}$ \\ \addlinespace[4pt]
\shortstack[l]{\textbf{Close}\\\code{back 1}} &
$\begin{aligned}
 \bk1 &\mapsto
 \tfrac{25}{16}\bigl(-\tfrac45\ex0-\tfrac{12}{25}\ex1\bigr)
 =\subst{-\tfrac54\ex0-\tfrac34\ex1}.
\end{aligned}$ \\ \addlinespace[4pt]
\textbf{Both exits} &
$\begin{aligned}
 \ex0 &\mapsto \tfrac35\ex1+\tfrac45\subst{\bigl(-\tfrac54\ex0-\tfrac34\ex1\bigr)}=-\ex0,\\[2pt]
 \ex1 &\mapsto \tfrac35\ex0-\tfrac{16}{25}\ex1+\tfrac{12}{25}
           \subst{\bigl(-\tfrac54\ex0-\tfrac34\ex1\bigr)}=-\ex1.
\end{aligned}$
\end{tabular*}
\endgroup
\caption{Compiling \code{trace flipRound}. The top row gives the four clauses of
$R_\theta\otimes\mathsf X$, read from input to output. Underlining marks each substitution. The self-entry of \code{back 0} is zero. Closing \code{back 1} multiplies its other outputs by $(1-9/25)^{-1}=25/16$. After these substitutions, both inputs leave unchanged with amplitude~$-1$.}
\label{fig:42-elim-flip}
\Description{Both substitutions show the original return pattern, its replacement
expression, and the collected coefficients. Closing back one then replaces it by
its two summed exits, leaving amplitude minus one on each original input.}
\end{figure}

For a general body the procedure is the same. We evaluate each basis input as in
Section~\ref{sec:iso} and choose a return \kw{back} $q$. We write its evaluated clause as
$\kw{back}\,q\mapsto d\,(\kw{back}\,q)+e$, where $d$ is the self-entry of $q$ in the current table
and $e$ collects the other outputs. If $d\ne1$, then in the other clauses we replace each occurrence
of $\alpha\,(\kw{back}\,q)$ by $\alpha e/(1-d)$, collect equal patterns, and delete the clause for
$q$. If $|d|=1$, then the row and the column of $q$ already have full norm, which means that $e=0$
and that no other clause feeds $q$. So in particular when $d=1$ we can delete the clause without
dividing, as in \code{extraPort}.

\begin{proposition}[Compiling away the loop]\label{prop:elim}
Let the evaluated clause table of a finite unitary body have coefficients in a subfield
$\mathbb F\subseteq\C$ with decidable equality. Eliminating the $|\mathcal B(c)|$ return
values in any order, one per step, gives a loop-free table over $\mathbb F$ denoting $L$.
\end{proposition}
If we want to recover the original wire equations we put back the value that we substituted, and
when $d=1$ we can choose any value. Each step traces out just $\C q$ while the other ports are still
open, so by Theorem~\ref{thm:total} we again get a unitary table (Appendix~\ref{app:elim}). At the
end we drop the outer \kw{exit} tags and get a loop-free table. For example, in \code{kickbackExact}
eliminating the returns gives $I\otimes\mathsf X$, which means that the data bit flips even on
inputs that are entangled with the ancilla (Appendix~\ref{app:kickback}).

When $d\ne1$, solving the scalar wire equation is Mason's signal-flow
reduction~\cite[\S\S~3.1--3.2]{Mason53Flow}. The same reduction is used for zero-delay feedback when
$I-D$ is invertible~\cite[Thm.~12, Eq.~(12)]{GoughJames09Feedback} and for optical
networks~\cite[App.~A, Eq.~(A1)]{Tezak12QHDL}. Each of the $m$ steps updates at most $(n+m)^2$
entries, so in total we need $O(m(n+m)^2)$ field operations. Note that the test $d=1$ uses exact
equality. Also, a hardware gate set may still need an approximation, because dividing by $1-d$ can
take us out of its coefficient ring.

\textit{Bends and crossings.} With the direct sum, $\mathsf{Unitary}$ is a traced monoidal
category~\cite[Cor.~3.3.16]{AndresMartinez22Thesis}, and its trace $L=\Tr^Y(U)$ closes the return
wire in one step. If we want to draw that same connection as two bends, we need a type for the wire
that runs back, and this is what $\Int(\mathsf{Unitary})$ gives us~\cite[\S~4]{JSV96}. If we follow
the bent wire we get $y=Cu+Dy$, and if we read the boxes of Appendix
Figure~\ref{fig:43-backward-wire}(b) from left to right we get the same gate that we just compiled
(Appendix~\ref{app:diagrams}).

\subsection{Making the sign observable}

\begin{figure}[!htbp]\centering
\begin{tikzpicture}[kme circuit,y=.80cm,>={Stealth[length=1.3mm,width=.9mm]},
pass/.style={draw=flipout,line width=.8pt},
ret/.style={draw=flipback,line width=.8pt}]
 \node[anchor=west] at (-.55,1.90) {one qubit in $\ket0$};
 \node[kme gate,minimum height=1.20cm] (h1) at (1.40,.90) {$H$};
 \draw[pass,->] (.15,1.20) node[left] {$\ket0$ rail: $1$} -- (h1.west |-
 0,1.20);
 \draw[pass,->] (.15,.60) node[left] {$\ket1$ rail: $0$} -- (h1.west |-
 0,.60);
 \node[kme gate,minimum width=1.10cm,minimum height=1.10cm] (u) at
 (4.25,.30) {$R_\theta$};
 \node[text=muted] at (.36,.90) {$\oplus$};
 \node[kme gate,minimum height=1.20cm] (h2) at (7.10,.90) {$H$};
 \draw[pass,->] (h1.east |- 0,1.20) -- (h2.west |- 0,1.20);
 \node[above,text=flipout] at (3.45,1.27) {basis $0$ bypass};
 \draw[pass,->] (h1.east |- 0,.60) -- (u.west |- 0,.60)
   node[midway,below=2pt,text=flipout] {basis $1$};
 \draw[pass,->] (u.east |- 0,.60) -- (h2.west |- 0,.60);
 \node[above,text=flipout] at (5.98,1.24) {$1/\sqrt2$};
 \node[below,text=flipout] at (5.98,.54) {$-1/\sqrt2$};
 \node[below,text=flipback] at (4.25,-.74) {\code{back unit}};
 \draw[ret] (u.east |- 0,0) -- (5.15,0)
.. controls (5.80,0) and (5.80,-.68) .. (5.15,-.68) -- (3.25,-.68) ..
controls (2.60,-.68) and (2.60,0) .. (3.25,0) -- (u.west |- 0,0);
 \draw[ret,->] (3.25,0) -- (u.west |- 0,0);
 \draw[ret,->] (4.65,-.68) -- (4.15,-.68);
 \node[kme gate,draw=accentwarm,text=accentwarm,minimum
 height=1.20cm] (m) at (8.55,.90) {$M_Z$};
 \draw[pass] (h2.east |- 0,1.20) -- node[midway,above] {$0$} (m.west |- 0,1.20);
 \draw[pass] (h2.east |- 0,.60) -- node[midway,below] {$1$} (m.west |- 0,.60);
 \draw[accentwarm,double,double distance=.65pt,->] (m.east) --
 (9.65,.90) node[right] {$b$};
\end{tikzpicture}
\caption{The rails carry the basis alternatives of one qubit $G=\C^2$.
The bypass beside the closed loop gives $\operatorname{diag}(1,-1):G\to G$. Each Hadamard
acts on both rails. Measurement gives one bit, here $1$ with
certainty.}\label{fig:bypass-intro}
\Description{Two-port Hadamard couplers place the scalar rotation
feedback loop beside a bypass and recombine their amplitudes before a
computational-basis measurement. The initial amplitudes are one and
zero.}
\end{figure}
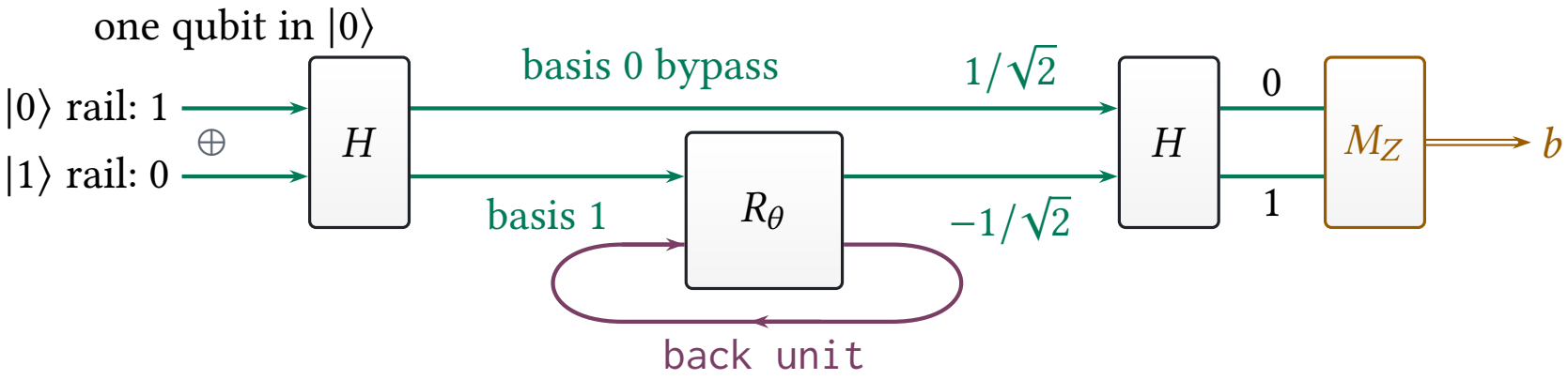

Both the identity and \code{trace guardRound} return \code{unit} with certainty. Having a second amplitude allows us to compare and see the sign. This is what \code{bypassRound} in
Figure~\ref{fig:bypass-intro} gives us. It sends $\ket0$ straight through and it sends $\ket1$
through the rotation, whose return still carries \kw{Unit}.

\par\smallskip\noindent\begin{minipage}[c]{.66\linewidth}
\begin{lstlisting}
round bypassRound : Qubit + Unit = {
  exit 0 <-> exit 0;
  exit 1 <-> [ 3/5 . exit 1 + 4/5 . back unit];
  back unit <-> [-4/5 . exit 1 + 3/5 . back unit]
}
\end{lstlisting}
\end{minipage}\hfill
\begin{minipage}[c]{.32\linewidth}\centering
\(
U_{\rm bypass}=
 \left(\begin{array}{cc|c}
   1 & 0 & 0\\
   0 & t & -s\\ \hline
   0 & s & t
 \end{array}\right)
\)
\end{minipage}\par
Let $t=3/5$ and $s=4/5$. Both paths contribute to the immediate exit, which is
$x_0=\operatorname{diag}(1,t)$. Only the rotation returns, and so for $k\ge0$ we have
$x_{k+1}=\operatorname{diag}(0,-s^2t^k)$. When we close the wire, $\ket0$ is fixed and $\ket1$ is
sent to $-\ket1$.

We compare the two paths with the Hadamard test~\cite[p.~1, Eqs.~(1)--(3)]{Childs13Hadamard}. In
\code{H; trace bypassRound; H on 0}, the first $H$ prepares $(\ket0+\ket1)/\sqrt2$ and then the loop
changes the plus to a minus. If we measured at this point, both states would give equally likely
bits, so we apply the second $H$ to recombine them:
\[
 H\frac{\ket0-\ket1}{\sqrt2}
 =\tfrac12(\ket0+\ket1)-\tfrac12(\ket0-\ket1)
 =(\tfrac12-\tfrac12)\ket0+(\tfrac12+\tfrac12)\ket1=\ket1.
\]
Now a measurement reads $1$ with certainty. If there were no sign change, the two Hadamards would
give $0$.

\section{The coherent loop in optics}\label{sec:light}

Fairbanks and Selinger ask whether there can be a device that takes the trace of a unitary when the
unitary is supplied as a black box~\cite[App.~B]{FairbanksSelinger25Traces}. Our setting is easier,
because we know the matrix, and so we can build the network ourselves and choose which ports to
connect.

\begin{proposition}[Optical feedback]\label{prop:optical}
Suppose we realize a finite unitary body $U:X\oplus Y\to X'\oplus Y$ at the working frequency as a
lossless optical network with one mode per basis value~\cite{ReckEtAl94Multiport}, and we connect
each returning output to its matching input by a lossless delay of a whole number of wave periods.
Then on a steady input $u$ at that frequency the output is $Lu$.
\end{proposition}

\begin{proof}
At the working frequency each delay line returns its field unchanged. So if $y$ are the steady
amplitudes on the returning inputs and $v$ are those on the external outputs, we have $y=Cu+Dy$ and
$v=Au+By$, which are the wire equations of Section~\ref{sec:trace}. By Theorem~\ref{thm:total},
every solution of them gives $v=Lu$.
\end{proof}

For $q$ qubits this construction needs $2^q$ optical modes, because a single excitation has one path
for each basis state. If the return ports are already accessible, we only need to add the delays.

\begin{figure}[!htbp]\centering
\begin{tikzpicture}[x=1cm,y=1cm,
 every node/.style={font=\footnotesize,inner sep=1.5pt},
 >={Stealth[length=1.3mm,width=.9mm]},
 pathfield/.style={line width=.85pt,line cap=round},
 pics/balanced splitter/.style={code={
   \path[draw=ink,line width=.6pt,kme gate face,rounded corners=.5pt]
     (-.80,.265) -- (-.53,.32) -- (-.53,.38) -- (.53,.38)
     -- (.53,.32) -- (.80,.265) -- (.80,.195) -- (.53,.14)
     -- (.53,-.14) -- (.80,-.195) -- (.80,-.265) -- (.53,-.32)
     -- (.53,-.38) -- (-.53,-.38) -- (-.53,-.32) -- (-.80,-.265)
     -- (-.80,-.195) -- (-.53,-.14) -- (-.53,.14) -- (-.80,.195) -- cycle;
   \node at (0,0) {$50{:}50$};
 }},
 field/.style={wave head=.5,line width=.88pt,line cap=round,samples=90},
 declare function={   joinwave(\t)=sin(720*\t)*(.5-.5*cos(180*min(1,min(8*\t,8*(1-\t)))));}]
 \node at (2.29,.91) {split};
 \node at (5.05,1.67) {bypass};
 \node at (8.95,.96) {recombine};
 \draw[pathfield,flipout] (.15,.40)--(.22,.40);
 \draw[flipout,field,domain=0:1]
   plot ({.22+1.25*\x},{.40+.22*joinwave(\x)});
 \draw[pathfield,flipout] (1.47,.40)--(1.49,.40);
 \draw[muted,line width=.65pt] (.88,-.06) node[left] {$0$} -- (1.49,-.06);
 \pic at (2.29,.17) {balanced splitter};
 \draw[pathfield,flipout] (3.09,.40)
   to[out=0,in=180] (3.94,1.11)--(6.20,1.11);
 \draw[pathfield,flipout] (3.09,-.06)
   to[out=0,in=180] (3.88,-.67)--(3.9775,-.67);
 \draw[pathfield,flipback] (6.1225,-.67)--(6.20,-.67);
 \draw[muted!42,rounded corners=2pt,line width=.45pt]
   (3.98,-1.13) rectangle (6.12,.88);
 \begin{scope}[shift={(5.05,-.67)},scale=.55]
   \sideCoupledRing
   \node[text=flipback] at (0,1.36) {ring};
 \end{scope}
 \node[text=flipout] at (4.11,-.94) {$u$};
 \node[text=flipout] at (5.99,-.94) {$v$};
 \node[text=flipback] at (4.13,-.10) {$y$};
 \node[text=flipback] at (5.97,-.10) {$d$};
 \node[anchor=east] at (.15,.40) {in};
 \foreach \yy/\amp/\col in {1.11/.157/flipout,-.67/-.157/flipback}{
   \draw[\col,field,domain=0:1] plot ({6.20+1.25*\x},{\yy+\amp*joinwave(\x)});
 }
 \node[above,text=flipout] at (4.12,1.11) {$1/\sqrt2$};
 \node[below,text=flipout] at (3.47,-.69) {$1/\sqrt2$};
 \node[below,text=flipback] at (6.84,-.87) {$-1/\sqrt2$};
 \draw[pathfield,flipout] (7.45,1.11) to[out=0,in=180] (8.15,.40);
 \draw[pathfield,flipback] (7.45,-.67) to[out=0,in=180] (8.15,-.06);
 \pic at (8.95,.17) {balanced splitter};
 \draw[pathfield,ink] (9.75,.40) to[out=0,in=180] (10.46,1.11)--(12.27,1.11);
 \draw[pathfield,ink] (9.75,-.06) to[out=0,in=180] (10.46,-.67)--(10.48,-.67);
 \draw[ink,field,domain=0:1] plot ({10.48+1.25*\x},{-.67+.22*joinwave(\x)});
 \draw[ink,pathfield] (11.73,-.67)--(12.27,-.67);
 \node[above] at (11.18,1.12)
   {$\color{flipout}\tfrac12\color{ink}+\bigl(\color{flipback}-\tfrac12\color{ink}\bigr)=0$};
 \node[below] at (11.18,-.93)
   {$\color{flipout}\tfrac12\color{ink}-\bigl(\color{flipback}-\tfrac12\color{ink}\bigr)=1$};
\end{tikzpicture}\par\smallskip
$\binom{v}{d}=\left(\begin{smallmatrix}t&is\\is&t\end{smallmatrix}\right)\binom{u}{y},\quad y=zd
 \qquad \kw{exit}\,*\mapsto t\,\kw{exit}\,*+i\,s\,\kw{back}\,*\qquad
 \kw{back}\,*\mapsto i\,s\,\kw{exit}\,*+t\,\kw{back}\,*$
\par\smallskip\noindent\begin{minipage}[c]{.67\linewidth}
\caption{The second splitter takes the normalized sum of the two paths at the upper port and their normalized difference at the lower.
At the gap, light stays in its guide with amplitude $t=3/5$ or crosses with $is=4i/5$~\cite{Alsing17RingLoss,RaymerMcKinstrie13Cavity}
(Appendix~\ref{sec:ring}). The guide carries $u$ to $v$ and the ring feeds $d$ back as $y=zd$.
At $z=1$ the two crossings give $(is)^2=-s^2$ and each further trip contributes $t$.
The delayed exits of \code{guardRound} therefore sum to $-s^2/(1-t)=-8/5$.
The plot varies $t=\cos\theta$. The steady output jumps at zero. The dot on the two-trip
curve marks our $t=3/5$.}\label{fig:ring-model}
\end{minipage}\hfill\begin{minipage}[c]{.31\linewidth}\centering
\begin{tikzpicture}[x=3.15cm,y=.57cm,every node/.style={font=\footnotesize,inner sep=1pt}]
  \node[anchor=south west] at (0,1.10) {ring output $v/u$};
  \draw[muted] (0,-1.12)--(0,1.05);
  \draw[hairline] (0,0)--(1.01,0);
  \foreach \y/\lab in {1/{+1},0/0,-1/{-1}} \node[left=2pt] at (0,\y) {$\lab$};
  \draw[flipback,line width=.8pt] plot[domain=0:1,samples=60]
    (\x,{-1+(1+cos(60*\x))*cos(60*\x)^2});
  \draw[flipback,dashed,line width=.8pt] plot[domain=0:1,samples=80]
    (\x,{-1+(1+cos(60*\x))*cos(60*\x)^32});
  \draw[ink,line width=.95pt] (0,-1)--(1,-1);
  \node[above=1pt,text=ink,fill=white,inner sep=.5pt] at (.66,-1) {steady};
  \fill[flipback] ({acos(.6)/60},-.424) circle (1.45pt);
  \fill[ink] (0,1) circle (1.6pt);
  \draw[ink,fill=white] (0,-1) circle (1.6pt);
  \node[above,text=flipback] at (.72,.38) {2 trips};
  \node[right,text=flipback] at (.31,-.29) {32 trips};
  \node[below] at (0,-1.12) {$0$};
  \node[below] at (1,-1.12) {$\pi/3$};
  \node[below] at (.52,-1.12) {angle $\theta$};
\end{tikzpicture}
\end{minipage}
\Description{Two four-port balanced couplers enclose a bypass and a ring. Only the
upper input of the first is illuminated. The ring in the lower path
reverses the sign of its field. Each path contributes to both outputs of
the second splitter. Their normalized sum is zero and their normalized
difference is one. In the plot the curves for two and thirty-two trips both
start at plus one. The steady field equals minus one at positive angles in the plotted interval.}
\end{figure}
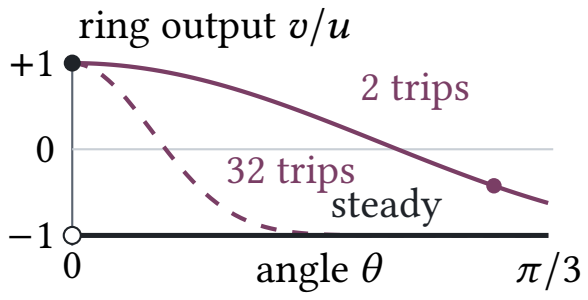

The splitters in Figure~\ref{fig:ring-model} form a Mach--Zehnder interferometer, and together with
their path phases they act like the Hadamards in Figure~\ref{fig:bypass-intro}. When the ring
reverses the sign, the two paths cancel at the sum port, so all the light leaves by the difference
port. If we instead use a frequency at which a trip takes a whole number of cycles plus half a cycle
(round-trip phase $z=-1$), then the ring preserves the sign and the light leaves by the sum port.
Wang et al. used a ring on the shorter path to send alternate frequencies in a regularly spaced sequence
mostly to opposite outputs~\cite[Figs.~1 and~6]{Wang25Interleaver}.

Fairbanks and Selinger point out a difficulty for a device that takes the trace of a unitary.
The rotation varies continuously with its angle, yet its trace is $+1$ at $\theta=0$
and $-1$ for $0<\theta<2\pi$~\cite[App.~B, Remark~B.1]{FairbanksSelinger25Traces}.
If we have a fixed number of black-box calls, the response is continuous, and it cannot reproduce
this jump (Appendix~\ref{app:total}). In the ring, the trace is the amplitude that we approach as the light
from more and more trips reaches the output. To follow how it builds up, suppose we send a steady
unit input into an empty ring, and we choose the frequency so that one trip takes a whole number of
wave cycles. Then at the coupler a copy that is delayed by two trips lines up crest for crest with a
copy delayed by a single trip, which is called resonance. The direct field $t=\cos\theta$
arrives first. After $n\ge1$ trips the returning light brings the output to
$t-(1-t^2)(1+t+\cdots+t^{n-1})=-1+(1+t)t^n$.

At $\theta=0$ no light crosses the gap. If we fix the number of trips and let the angle go to zero,
the output approaches $+1$ (Figure~\ref{fig:ring-model}). If we instead fix a small positive angle
and wait, then $t^n$ decays to zero and the output approaches $-1$.

At resonance the returning amplitude has magnitude $|s|/(1-t)$ for $s\ne0$, so the
circulating weight $\cot^2(\theta/2)$ grows without bound near $\theta=0$. With a
frequency-independent coupler and a fixed round-trip time, the output phase changes with
angular frequency at a rate equal to this weight times one round-trip time
(Section~\ref{sec:phase}). This is the Wigner--Smith
delay~\cite{Wigner55Phase,Smith60LifetimeMatrix,HeebnerBoyd99Ring}.

A flash that is shorter than one trip behaves differently, because then the arrival time of each
pulse records the count~\cite[Eqs.~(30)--(33)]{RaymerMcKinstrie13Cavity}. In a program we choose how
much of that record to keep.

\section{Counting and measured loops from allocation and hiding}\label{sec:effects}
\newsavebox{\parityview}
\sbox{\parityview}{\begin{tikzpicture}[kme circuit,>={Stealth[length=1.35mm,width=1mm]}]
  \node[anchor=east] at (-.18,1.04) {returns};
  \foreach \k in {0,...,4} \node at (.60*\k,1.04) {$\k$};
  \node[anchor=east,text=flipout] (bypass) at (-.52,.53) {bypass};
  \draw[flipout,->] (bypass.east) -- (0,.53) node[right,text=equalcount] {$\ket0$};
  \node[anchor=east,text=flipback] (looparm) at (-.52,-.26) {loop path};
  \draw[flipback,->] (looparm.east) -- (-.08,-.26);
  \foreach \k in {0,...,4}{
    \pgfmathsetmacro{\yy}{-.26-.56*mod(\k,2)}
    \pgfmathtruncatemacro{\bit}{mod(\k,2)}
    \ifodd\k \def\where{below}\else\def\where{above}\fi
    \node[circle,inner sep=0pt,minimum size=3pt,fill=equalcount,
          label={[text=equalcount,font=\footnotesize]\where:$\ket\bit$}]
      (p\k) at (.60*\k,\yy) {};
  }
  \foreach \k/\next in {0/1,1/2,2/3,3/4} \draw[flipback,->] (p\k) -- (p\next);
\end{tikzpicture}}
\noindent\begin{minipage}[c]{\dimexpr\linewidth-\wd\parityview-1.3em\relax}
In \code{bypassRound}, start a bit at $0$ and flip it on each return.
Exits on calls three and five have made two and four returns, so both
carry the same $0$ as the bypass. They can still interfere with it.
An exit after an odd number of returns carries $1$ and is distinguishable
from all three.
\end{minipage}\hspace{1.3em}\begin{minipage}[c]{\wd\parityview}\usebox{\parityview}\end{minipage}\par

\smallskip\indent The caller did not supply a count register. We need the ability to
allocate that register.

\paragraph{Adding allocation to \textsc{iso}.}
Our caller supplies a qubit with two basis values, but returning it alongside
a counter bit gives four output pairs. Tagging the inputs gives a square table in \textsc{iso}.

\par\smallskip\noindent\begin{minipage}[c]{.63\linewidth}
\begin{lstlisting}
tagBit :: (Qubit + Qubit) <-> (Qubit x Qubit)
tagBit = {left x  <-> <0, x>;
          right x <-> <1, x>}
lift tagBit on 1
\end{lstlisting}
\end{minipage}\hfill
\begin{minipage}[c]{.345\linewidth}\centering
\begin{tikzpicture}[kme circuit,>={Stealth[length=1.25mm,width=.9mm]}]
  \node[kme gate,minimum height=.99cm] (u) at (0,0) {\code{tagBit}};
  \draw[kme wire,->] (-1.12,.31) node[left] {$u$} -- (u.west |- 0,.31);
  \draw[hid,->] (-1.12,-.31) node[left] {$0$ (unused)} -- (u.west |- 0,-.31);
  \node[text=muted] at (-.87,0) {$\oplus$};
  \draw[equalcount,->] (u.east |- 0,.31) -- (1.13,.31) node[right,text=equalcount] {$\ket0$};
  \draw[kme wire,->] (u.east |- 0,-.31) -- (1.13,-.31) node[right] {$u$};
  \node[text=muted] at (.89,0) {$\otimes$};
\end{tikzpicture}
\end{minipage}\par\smallskip
The bit records which input tag to restore on reversal. With \code{lift}, $u$ enters on
the left, so the output is $\ket0\otimes u$, whether $u=\ket1$ as in the listing or
$u=\ket+$ as in the caller.

\par\smallskip\noindent\begin{minipage}[c]{.48\linewidth}
Heunen and Kaarsgaard call their allocation language $\mathrm{U}\Pi_a$
(“yuppie-a”)~\cite[\S~3.3]{HeunenKaarsgaard22Effects}. Our executable language $\text{\textsc{iso}}_a$ uses the same subscript. We write $\mathsf{arr}$ to embed an iso and $\mathsf{lift}$ to allocate.
\end{minipage}\hfill\begin{minipage}[c]{.50\linewidth}\centering
$\displaystyle \frac{\omega:a\leftrightarrow b}{\mathsf{arr}\,\omega:a\rightarrowtail b}
 \qquad
 \frac{\omega:a+d\leftrightarrow b}{\mathsf{lift}\,\omega:a\rightarrowtail b}.$
\end{minipage}\par\smallskip
For a body with matrix $U$, $\mathsf{arr}$ keeps the whole matrix and $\mathsf{lift}$ acts
by $u\mapsto U(u,0)$. The selected columns remain orthonormal, so this is an
\emph{isometry} ($\rightarrowtail$). Identifying extensions that agree on those columns
gives $\mathcal R[\mathsf{Unitary}]\simeq\mathsf{Isometry}$ under sum and
tensor~\cite[Prop.~III.2,
Thm.~III.3]{HuotStaton19Channels}~\cite[Thm.~22]{HeunenKaarsgaard22Effects}.
In \code{count K f on t}, \code{f} is the round, \code{t} its input and $[K]$ the $K\ge1$
counter values. We use $\mathsf{alloc}_0$ to prepare zero and advance on every return. For
$\beta:a+c\leftrightarrow b+c$ this gives
$\mathsf{count}_K\,\beta:a\rightarrowtail[K]\otimes b$, with the counter first in formulas
and the data first in code.

\paragraph{Adding hiding to $\text{\textsc{iso}}_a$.}
For the second Hadamard the caller must be able to hide the counter. In \code{bypassRound}, let $u_0$ sum the even exits, with the bypass, and $u_1$ the odd ones. The joint output $w=\ket0\otimes u_0+\ket1\otimes u_1$ has density matrix $ww^\dagger$. Its partial trace groups rows and columns by the bit:
\[
 \begin{pmatrix}
   \textcolor{equalcount}{u_0u_0^\dagger} & u_0u_1^\dagger\\
   u_1u_0^\dagger & \textcolor{equalcount}{u_1u_1^\dagger}
 \end{pmatrix}
 \quad\xrightarrow{\ \text{hide the bit}\ }\quad
 \textcolor{equalcount}{u_0u_0^\dagger}+\textcolor{equalcount}{u_1u_1^\dagger}.
\]
Only the diagonal blocks survive because $\langle0\mid1\rangle=0$.
Within each block the exits carrying that bit have already added their amplitudes.

Heunen and Kaarsgaard add hiding in $\mathrm{U}\Pi_a^\chi$
(“yuppie-chi-a”)~\cite[\S~3.4]{HeunenKaarsgaard22Effects}.
\par\smallskip\noindent\begin{minipage}[c]{.42\linewidth}
Our $\text{\textsc{iso}}_a^\chi$ embeds each isometry with $\mathsf{arr}$.
We write \textsf{hide} for their second \textsf{lift} to name the output we discard.
\end{minipage}\hfill\begin{minipage}[c]{.56\linewidth}\centering
$\displaystyle \frac{v:a\rightarrowtail b}{\mathsf{arr}\,v:a\rightsquigarrow b}
 \qquad
 \frac{v:a\rightarrowtail b\otimes g\qquad\mathcal B(g)\ne\varnothing}
      {\mathsf{hide}\,v:a\rightsquigarrow b}.$
\end{minipage}\par\smallskip
The rule hides the right factor, so we swap first in
$\mathsf{hide}(\mathsf{count}_K\,\beta;\mathsf{arr}\,\sigma_{[K],b})$. In code we can apply \code{discard} directly.
On a density matrix $\rho$ (a positive operator of trace one), $\mathsf{arr}\,v$ gives
$V\rho V^\dagger$ and $\mathsf{hide}\,v$ gives $\tr_g(V\rho V^\dagger)$. Isometries on the
hidden factor generate the equivalence in
$\mathcal L[\mathcal R[\mathsf{Unitary}]]$~\cite[Eq.~(3),
Thm.~22]{HeunenKaarsgaard22Effects}. On isometries it agrees with Huot and Staton's affine
reflection, giving $\mathsf{CPTP}$, the completely positive trace-preserving maps, under
composition and tensor~\cite[Cor.~7]{HuotStaton18}. Hiding $b$ in
$b\leftrightarrow1\otimes b$ discards an inhabited $b$ and gives $\tr\rho$ (Appendix
Figure~\ref{fig:54-completions}).

\par\medskip\noindent\begin{minipage}[c]{.60\linewidth}
\setlength{\parindent}{1em}\indent\textit{From a fresh bit to a measurement.}
Start a fresh bit at $0$ and flip it when the data bit is $1$.
On basis input $s$ this writes a copy of $s$. On a superposition
$\alpha\ket0+\beta\ket1$, the two wires carry
$\alpha\ket{00}+\beta\ket{11}$. Discarding the copy destroys the
coherence between $0$ and $1$. Reading the data now gives $0$ with
probability $|\alpha|^2$ and $1$ with probability $|\beta|^2$.
\end{minipage}\hfill
\begin{minipage}[c]{.38\linewidth}\centering
\begin{tikzpicture}[kme circuit,>={Stealth[length=1.35mm,width=1mm]}]
  \draw[kme wire,->] (0,.33) node[left] {data} -- (3.23,.33);
  \node[text=accentwarm,anchor=west] at (2.59,-.34) {discard};
  \foreach \x/\h in {2.38/.17,2.46/.12,2.54/.065}
    \draw[accentwarm,line width=.7pt] (\x,{-0.34-\h}) -- (\x,{-0.34+\h});
  \node[text=equalcount,anchor=east] (fresh) at (.39,-.34) {$\ket0$};
  \draw[equalcount] (fresh.east) -- (2.38,-.34);
  \draw[kme wire] (1.18,.33) -- (1.18,-.34);
  \node[kme dot] at (1.18,.33) {};
  \node[kme gate,minimum size=4mm,inner sep=1pt] at (1.18,-.34) {$\mathsf X$};
  \node[above,text=muted] at (1.18,.40) {basis copy};
\end{tikzpicture}
\end{minipage}\par

For inhabited $b$, lifting a permutation gives the basis copier $\mathsf{clone}_b:s\mapsto\langle s,s\rangle$. Hiding the copy measures $b$ in that basis~\cite[\S~3.4.1]{HeunenKaarsgaard22Effects}.
\[
 \mathsf{measure}_b=\mathsf{hide}\,\mathsf{clone}_b,
 \qquad
 \sem{\mathsf{measure}_b}(\rho)=\sum_{s\in\mathcal B(b)}P_s\rho P_s,
 \qquad P_s=\ket s\bra s .
\]
In $\mathsf{while}_c\,\beta:a\rightsquigarrow b$ we copy just the tag, so hiding the copy preserves coherence within each payload (empty types are treated in Appendix~\ref{app:effect-rules}).

\subsection{Keep a count}
In \code{count 2 guardRound on unit}, the $2$ tells us to keep the count
modulo two. The first call sends $3/5$ to the exit while the bit is still at $0$, and the other $4/5$ goes
around with the bit flipped to $1$. After two returns the bit is back at $0$, which means that the
first and the third exits carry the same bit and the same payload.
\par\smallskip\noindent\makebox[\linewidth][c]{\begin{tikzpicture}[kme circuit,x=1mm,y=1mm,>={Stealth[length=1.35mm,width=.95mm]}]
  \node[anchor=east,text=equalcount] (input) at (-8,2) {$\ket0$, \kw{exit}$\,*$};
  \foreach \x/\gate/\amp/\bit in {7/a/{3/5}/0,45/b/{-16/25}/1,83/c/{-48/125}/0}{
    \node[kme gate,minimum width=11mm,minimum height=9mm] (\gate) at (\x,0) {$R_\theta$};
    \draw[flipout,->] (\gate.north) -- (\x,7.6);
    \node[anchor=south] at (\x,7.6) {$\amp\,\textcolor{equalcount}{\ket\bit}$};
  }
  \draw[kme wire,->] (input.east) -- (a.west |- 0,2);
  \foreach \gate in {b,c}
    \draw[flipout,->] ([xshift=-4mm]\gate.west |- 0,2)
      node[left] {$0$} -- (\gate.west |- 0,2);
  \foreach \x/\before/\after/\amp/\bit in {26/a/b/{4/5}/1,64/b/c/{12/25}/0}{
    \node[draw=equalcount,fill=equalcount!7,rounded corners=1.5pt,
          inner sep=2pt,text=equalcount] (flip) at (\x,-2) {flip bit};
    \draw[flipback,->] (\before.east |- 0,-2) -- (flip.west);
    \draw[flipback,->] (flip.east) -- (\after.west |- 0,-2);
    \node[anchor=north,inner sep=0pt] at ($(flip.east)!.5!(\after.west)+(0,-4.1)$)
      {$\amp\,\textcolor{equalcount}{\ket\bit}$};
  }
  \draw[flipback,->] (c.east |- 0,-2) -- (96,-2) node[right,text=flipback] {$\cdots$};
\end{tikzpicture}}\par\smallskip
\noindent\begin{minipage}[c]{.46\linewidth}
Every two returns multiply a delayed exit by $(3/5)^2$.
The even tail sums to $-3/5$, canceling the immediate $3/5$.
Only the odd exits survive.

\end{minipage}\hfill
\begin{minipage}[c]{.51\linewidth}\centering
$\displaystyle
 \underbrace{\frac35-\frac{48/125}{1-(3/5)^2}}_{\text{even returns}}=0,
 \quad
 \underbrace{\frac{-16/25}{1-(3/5)^2}}_{\text{odd returns}}=-1.$
\end{minipage}\par\smallskip

So in \code{bypassRound} the loop path leaves with $-\ket1$ in the counter and the bypass leaves
with $\ket0$. On input $\ket+$ the joint output is
$(\ket0_c\otimes\ket0-\ket1_c\otimes\ket1)/\sqrt2$, where we write the counter first. If we hide the
counter, the data is left in $I/2$. The second Hadamard preserves this state, and so the caller
reads $1$ half the time.

\par\smallskip\noindent\begin{minipage}[c]{.445\linewidth}
\setlength{\parindent}{1em}\indent With $K$ values, the bit flip becomes
$S_K:j\mapsto j+1\bmod K$. For a common payload $P$, $F_{K,g}$ distributes the counter over both ports and factors out the guard (Appendix~\ref{app:readings}).
The counter passes beside the body. After $F_{K,g}^{-1}$ restores the ports,
the return carries both counter and payload. Only the counter passes through $S_K$.
\end{minipage}\hfill
\begin{minipage}[c]{.535\linewidth}\centering
\includegraphics[width=\linewidth,alt={Circuit of the counting loop. The counter passes beside the body, and only the counter passes through the successor on each return.}]{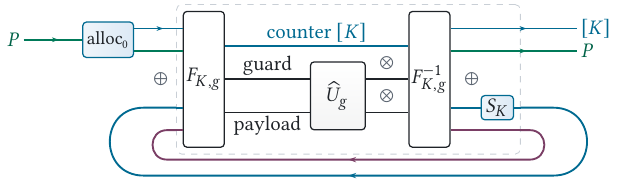}
\end{minipage}\par\smallskip

\begin{figure}[!htbp]\centering
\begin{tabular}{@{}c@{\hspace{.025\linewidth}}c@{}}
\emph{The counting loop} &
\makebox[.72\linewidth]{\makebox[.39\linewidth]{\emph{Three calls, $K>3$}}\hfill
                         \makebox[.29\linewidth]{\emph{Coherent feedback}}}\\[2pt]
\includegraphics[width=.245\linewidth,alt={The counting loop drawn closed. The successor acts only on the return.}]{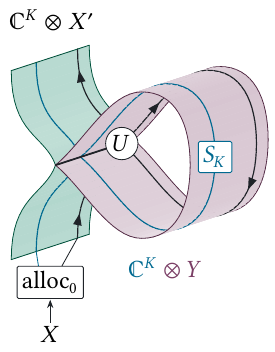} &
\includegraphics[width=.72\linewidth,alt={The same counting loop unrolled over three calls, beside the coherent loop. The three exits carry zero, one and two.}]{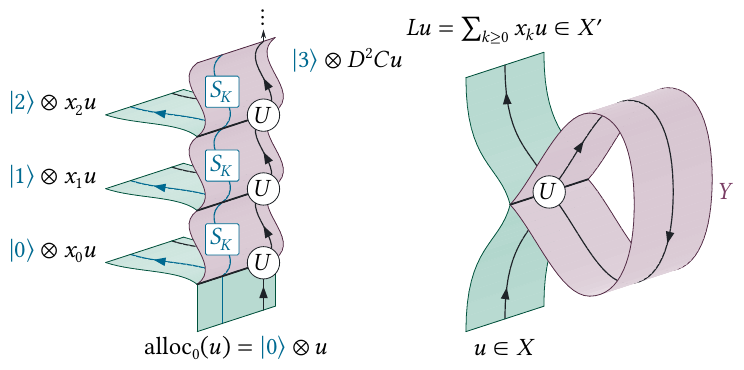}
\end{tabular}
\caption{Read upwards. Each trip around the folded sheet passes through $S_K$, advancing the counter.
After three calls, $\ket3\otimes D^2Cu$ continues around the loop.
Without the counter, all exit amplitudes add at one output.}
\label{fig:76-finite-counter-sheet}\label{fig:28b-sheets-unrolled}
\Description{The same counting loop drawn closed and unrolled, beside the coherent loop.
The successor acts only on the return. The three exits carry zero, one and two.}
\end{figure}

When we allocate zero and close the enlarged body $\beta_K$, the exit $x_ku$ gets the label $k\bmod
K$ (Figure~\ref{fig:76-finite-counter-sheet}):
\begin{equation}\label{eq:count}
 \mathsf{count}_K\,\beta=\mathsf{alloc}_0\,;\,
 \mathsf{arr}(\mathsf{trace}_{[K]\otimes c}\,\beta_K),
 \qquad R_Ku=\sum_{k\ge0}\ket{k\bmod K}\otimes x_ku .
\end{equation}

Note that discarding a count that was written does not erase it. To erase it we can apply the
adjoint of the enlarged unitary in~\eqref{eq:count}, which restores $\ket0\otimes u$, and after that
a caller who knows the body can apply $L$. Another way is a Fourier measurement, which uses only the
counter. Its uniform outcome overlaps every label by $1/\sqrt K$, so it leaves $Lu/\sqrt K$ with
probability $1/K$. If we hide the counter instead, we preserve the interference within each residue.
For \code{bypassRound} its probability tends to $1/5$, but it differs from \code{while} at every
finite $K$ (Appendix~\ref{app:readings}).

Since $R_K$ allocates zero and then applies a unitary, it is an isometry. The exact record, which is
$Ru=\sum_k\ket k\otimes x_ku$ in $\ell^2(\N)\otimes X'$, preserves the norm too, because
$\sum_k\|x_ku\|^2=\|u\|^2$. This exact record is outside our finite language, but its labels agree
with those of $R_K$ until the counter wraps. The exits that remain decay geometrically, so if we
embed the first $K$ labels we get convergence $R_K\to R$ in the operator norm
(Appendix~\ref{app:readings}). Compare this with a count that is supplied as an input
(Section~\ref{sec:control}). Our counter records when the amplitude leaves, and it does so even when
a single input gives exits at infinitely many counts.

\subsection{Measure the returning tag}
Now the caller runs \code{H; while bypassRound; H; measure on 0}. Recall that the parity bit gave
the first and the third exits the same label. If we measure the tag on every call, we can distinguish them, since one of them has already left
when the other returns.
Each path starts with amplitude $1/\sqrt2$, and we follow each tag of the first
call to the caller's bit.
\par\smallskip\noindent\makebox[\linewidth][c]{\begin{tikzpicture}[kme circuit,>={Stealth[length=1.35mm,width=.95mm]}]
  \node[kme gate] (call) at (0,0) {\code{bypassRound}};
  \draw[flipout,->] ([xshift=-2mm]call.west) node[left,align=center] {\kw{exit}\\$\ket+$} -- (call.west);
  \node[anchor=west] (exit) at (1.86,.49)
    {$\dfrac{\ket0+(3/5)\ket1}{\sqrt2}$};
  \node[anchor=west] (back) at (1.86,-.49)
    {$\dfrac{4/5}{\sqrt2}\ket*$};
  \draw[flipout,->] (call.east) to[out=0,in=180] (1.17,.49)
    -- node[above,text=flipout] {\kw{exit}} (exit.west);
  \draw[flipback,->] (call.east) to[out=0,in=180] (1.17,-.49)
    -- node[below,text=flipback] {\kw{back}} (back.west);
  \node[anchor=west] (later) at (5.42,-.49) {$\ket1$ with probability $\tfrac8{25}$};
  \draw[flipback,->] (back.east) -- node[below,text=flipback] {later calls} (later.west);
  \foreach \row/\from in {.49/exit,-.49/later}{
    \node[kme gate,minimum width=5mm,minimum height=5mm] (h\from) at (9.02,\row) {$H$};
    \draw[kme wire,->] (h\from.east) -- (9.92,\row);
  }
  \draw[flipout,->] (exit.east) -- node[above,text=flipout] {bypass and lower path} (hexit.west);
  \draw[kme wire,->] (later.east) -- (hlater.west);
  \node[anchor=west] (pexit) at (9.92,.49)
    {$\bigl|\tfrac12\bigl(1-\tfrac35\bigr)\bigr|^2=\tfrac1{25}$};
  \node[anchor=west] (pback) at (9.92,-.49) {$\tfrac8{25}\cdot\tfrac12=\tfrac4{25}$};
  \node[anchor=east] (total) at (pexit.east |- 0,-1.28)
    {reads $1$ with probability $\tfrac1{25}+\tfrac4{25}=\tfrac15$};
  \draw[muted,line width=.4pt] ([yshift=1.2pt]total.north west) -- ([yshift=1.2pt]total.north east);
\end{tikzpicture}}\par\smallskip

On \kw{exit}, all of the bypass meets $3/5$ of the lower path. The second Hadamard subtracts
the two amplitudes and divides by $\sqrt2$, giving amplitude $(1-3/5)/2=1/5$ at output $1$. The bypass
never returns, so \kw{back} tells us that the qubit took the lower path. It returns again with
probability $9/25$ at each later call, so it eventually exits as $\ket1$, and the second
Hadamard sends half of its $8/25$ to output $1$. In all, the caller reads $1$ with probability
$1/25+4/25=1/5$.

\begin{figure}[!htbp]\centering
\includegraphics[width=.95\linewidth,alt={A pulse splits at the gap. The direct pulse reaches the marked port first, followed at equal intervals by the returns. With steady light the direct crest and the returning troughs add to a trough of unit depth.}]{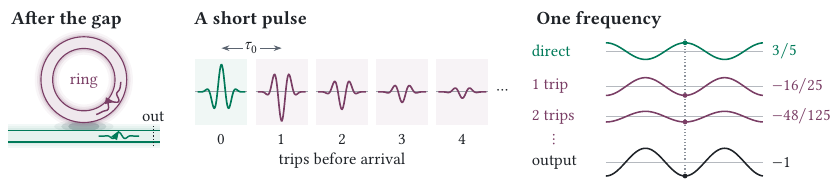}
\caption{Successive exits of a short pulse arrive one trip apart. For steady light at $z=1$, the dots mark the amplitude of each wave at the same instant. They add to give the sign change in Figure~\ref{fig:ring-model}.}\label{fig:22-pulses}

\Description{A pulse splits at the gap. The direct pulse reaches the marked port
first, followed at equal intervals by the returns. With steady light the
direct crest and the returning troughs add to a trough of unit depth.}
\end{figure}

In the ring, a pulse shorter than one trip leaves as a train of pulses, one for each exit~\cite[Eqs.~(30)--(33)]{RaymerMcKinstrie13Cavity}.
We time the bypass to meet the direct pulse
(Figure~\ref{fig:22-pulses}). Each later pulse reaches the splitter alone, so it splits equally, and overall we get $1/5$. This
reminds us of Bergson's first book, where he observes that we can hear the rhythm of a bell, but if
we want to count its strokes we have to keep them
distinct~\cite[pp.~86--87]{Bergson10TimeAndFreeWill}. The separate pulses do just that. Their time
bins are orthogonal, and so a detector that ignores the arrival time adds their probabilities.

\begin{figure}[!htbp]\centering
\begin{minipage}[c]{.40\linewidth}\centering
\includegraphics[width=\linewidth,alt={The guard copy ends at a discard.}]{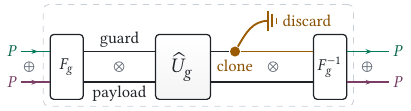}
\par\smallskip
$T:b+c\rightarrowtail(b+c)\otimes\kw{Qubit}$\\[2pt]
$\begin{aligned}
 \mathsf{exit}\,x&\mapsto\langle\mathsf{exit}\,x,0\rangle\\
 \mathsf{back}\,y&\mapsto\langle\mathsf{back}\,y,1\rangle
\end{aligned}$
\end{minipage}\hfill
\begin{minipage}[c]{.60\linewidth}\centering
\includegraphics[width=\linewidth,alt={A pair of sheets shows the measured call and feedback of its return block.}]{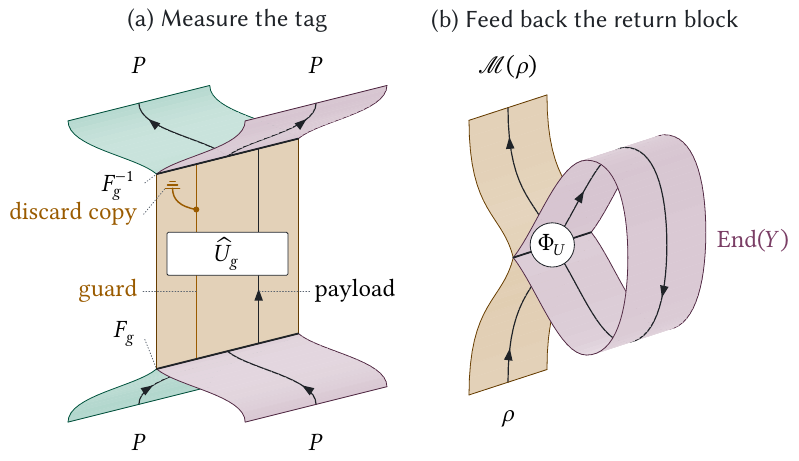}
\end{minipage}
\caption{One call is $\mathsf{hide}(\mathsf{arr}\,\beta;T)$. With a common payload, $F_g$
exposes the guard. Copying that qubit implements $T$ in these coordinates, and discarding the copy dephases the two tags before $F_g^{-1}$ restores the ports.
Circuit and sheet (a) show one call with both ports open. In (b) the return block in $\operatorname{End}(Y)$ goes around again.}\label{fig:77-measured-sheet}
\Description{The guard copy ends at a discard. A pair of sheets shows the
measured call and feedback of its return block.}
\end{figure}

\paragraph{What one call measures.}
After each call we copy the output tag of the iso and hide the copy
(Figure~\ref{fig:77-measured-sheet}). On the first exit both paths of \code{bypassRound}
carry \kw{exit}, so the copy leaves them free to interfere. A compiled \code{trace} can serve as this iso because it is unitary. A \code{while} returns a channel, so it cannot supply the body.

\par\smallskip\noindent\begin{minipage}[c]{.31\linewidth}
For input $\rho$ and return $\sigma$, we keep the exit and return blocks.
\end{minipage}\hfill\begin{minipage}[c]{.67\linewidth}\centering
$\displaystyle \Phi_U(\rho,\sigma)=\bigl(
 \underbrace{A\rho A^\dagger+B\sigma B^\dagger}_{\text{exit}},
 \ \underbrace{C\rho C^\dagger+D\sigma D^\dagger}_{\text{return}}\bigr).$
\end{minipage}\par\smallskip
For a normalized input the block traces give the two probabilities.
On $(\rho,0)$ the first exit is $A\rho A^\dagger$ and the next is
$(BC)\rho(BC)^\dagger$. Ying and Feng test the guard first~\cite{YingFeng10QuantumLoop},
so when the external types agree we run $U$ once before their loop.
Each unfolding then adds one more of our exits, so Ying's least fixed
point~\cite{Ying11Hoare} gives their sum, also the trace over a classical
sum~\cite[\S~6.4]{Selinger04QPL} (Appendix~\ref{app:readings}).

\paragraph{Adding the measured exits.}
On call $k+1$ an exit with $k$ returns gives \kw{exit} and every later exit gives
\kw{back}. For \code{guardRound}, the first two exits therefore contribute probability
$(3/5)^2+(-16/25)^2$, whereas coherent feedback adds their amplitudes to $-1/25$ (Appendix
Table~\ref{tab:rounds}). Keeping all the tag outcomes and hiding them at the end gives the
same sum of probabilities:
\begin{equation}\label{eq:meas}
 \meas(\rho)=\sum_{k\ge0}x_k\rho x_k^\dagger
 =\tr_{\ell^2(\N)}(R\rho R^\dagger),
 \qquad \meas=\sem{\mathsf{while}_c\,\beta}.
\end{equation}
Since $\sum_k x_k^\dagger x_k=I$ (Theorem~\ref{thm:total}), the probabilities sum to
one even without a last call. A smaller register can realize the same channel
without storing the count, as Appendix~\ref{app:readings} shows for \mbox{\code{bypassRound}}.

\begin{table}[!htbp]\centering
\caption{Erase, keep and measure, in row order, for \code{bypassRound} on $\ket+$ ($t=3/5$).
The first two rows give state vectors and the last a density matrix. Only the data reach the final $H$.}\label{tab:three-loops}
{\small\setlength{\tabcolsep}{4pt}\renewcommand{\arraystretch}{1.05}
\begin{tabular}{@{}lllc@{}}
\emph{Loop} & \emph{General output} & \emph{Bypass output} & $\Pr(1)$ after $H$\\[3pt]
\textcolor{flipback}{$\mathsf{trace}_c\,\beta:a\leftrightarrow b$}
 & $\textcolor{flipback}{L}u=\sum_{k\ge0}x_ku$ & $\ket-$ & $1$\\[5pt]
\textcolor{equalcount}{$\mathsf{count}_K\,\beta:a\rightarrowtail
[K]\otimes
b$}
 & $\textcolor{equalcount}{R_K}u=\sum_{k\ge0}\ket{k\bmod K}\otimes
 x_ku$
 &
 $\dfrac{\textcolor{equalcount}{\ket0_c}\otimes\ket0-\textcolor
{equalcount}{\ket1_c}\otimes\ket1}{\sqrt2}$ & $1/2\ (K=2)$\\[8pt]
\textcolor{accentwarm}{$\mathsf{while}_c\,\beta:a\rightsquigarrow b$}
 & $\textcolor{accentwarm}{\meas}(\rho)=\sum_{k\ge0}x_k\rho
 x_k^\dagger$
 & $\dfrac12\begin{pmatrix}1&t\\t&1\end{pmatrix}$ & $1/5$
\end{tabular}}
\end{table}

In Table~\ref{tab:three-loops} the same caller reads $1$
with certainty for coherent feedback, with probability $1/2$ when we keep parity,
and with probability $1/5$ when we measure on every round.
\par

\section{Agreement of the measured and coherent loops}\label{sec:agreement}
With the bypass, learning that the qubit returned even once tells us
which path it took. In \code{guardRound}, on the other hand, whatever the count may be, every exit still carries
\code{unit}. A
compiler can choose either loop if both of them give the caller the same data on every input. To see
when this is the case, let us keep the exact count for a moment.

\par\smallskip\noindent\begin{minipage}[c]{.44\linewidth}
\setlength{\parindent}{1em}\indent Suppose each exit $x_k$ applies the same gate $L$ up to a scalar $b_k$.
Keeping the count gives the joint~output
\end{minipage}\hfill\begin{minipage}[c]{.54\linewidth}\centering
$\displaystyle Ru=\sum_k\ket k\otimes x_k u
=\Bigl(\sum_k b_k\ket k\Bigr)\otimes Lu.$
\end{minipage}\par\smallskip
For \code{guardRound} we have $L=-1$, so factoring out $Lu$ leaves
$-\tfrac35\ket0+\tfrac{16}{25}\ket1+\tfrac{48}{125}\ket2+\cdots$ in the counter. This shows that
knowing how many returns occurred does not have to reveal anything about the data. In this example
the whole count state, including its relative phases, is the same for every input, and this is why
the caller receives $Lu$ even after discarding the count.
\begin{theorem}[Agreement on the returned data]\label{thm:axis}
Let $\beta:a+c\leftrightarrow b+c$ be a finite iso with nonempty
external input type $a$. Let $m=|\mathcal B(c)|$ be the number of
basis values on the return wire. The following are equivalent.
\begin{enumerate}
\item The loops agree on the returned data, $\meas(\rho)=L\rho L^\dagger$
      for every input state $\rho$.
\item One unit count vector $\xi\in\ell^2(\N)$ satisfies
      $Ru=\xi\otimes Lu$ for every input $u$.
\item The first $m+1$ exits span a line. One is nonzero and all the others in the list are its scalar multiples.
\end{enumerate}
In this case $x_k=b_kL$ for every $k$, where
$\xi=\sum_k b_k\ket k$, $\sum_k b_k=1$ and $\sum_k|b_k|^2=1$.
\end{theorem}

If the loops agree, any direction orthogonal to $Lu$ has probability zero on
unit input $u$. Each exit contributes a nonnegative probability there, and so $x_k u$ has to lie along $Lu$. Now
take two distinct basis inputs $e_i,e_j$. If we apply this fact to $e_i+e_j$ and compare the
orthogonal coefficients along $Le_i$ and $Le_j$, we see that their multipliers must agree. So the
same $b_k$ works for every basis input, and by linearity we get $x_k=b_kL$. If there are finitely many exits, this also follows from the freedom in a Kraus representation~\cite[Cor.~2.23]{Watrous18TQI}.
Conversely, tracing out a fixed unit count vector leaves $L\rho L^\dagger$.

For $m>0$, Cayley--Hamilton writes every $D^j$ with $j\ge m$ in terms of $I,D,\ldots,D^{m-1}$. Multiplying by $B$ and $C$ puts every delayed exit in the span of $x_1,\ldots,x_m$. Including the immediate exit $A$ gives a closed span containing the sum $L\ne0$, even without a last call. When $m=0$, only $A$ remains. Since $C$ lands in $Y_1$, we could use $d=\dim Y_1$ in place of $m$ throughout. Using $m$ spares us computing $Y_1$.

For the delayed exits $x_{k+1}=BD^kC$ we keep $W=D^kC$, starting at $W=C$: $BW$ is the next exit and $DW$ the next $W$. On dense tables a step costs $O(mn^2+m^2n)$ field operations, so $m$ steps cost $O(m^2n^2+m^3n)$. We use a nonzero entry of the first nonzero exit $P$ to test all the scalar ratios in $O((m+1)n^2)$ comparisons. On success, any column of $P$ has squared norm $q>0$ and the channel is $\rho\mapsto P\rho P^\dagger/q$. Elimination recovers the gate with its phase. The ratios must be exact: near $t=1$, rounding a small bypass exit to zero can accept a replacement that changes the caller's probability from $(1-t)/2$ to one. A direct channel test instead solves for up to $m^2$ return entries (Appendix~\ref{app:axis}).

The bound is sharp: the first $m$ exits are not enough. Suppose $\ket0$ exits at once and $\ket1$ after $m>0$ returns, both unchanged. Every exit between $x_0=\ket0\bra0$ and $x_m=\ket1\bra1$ is zero, so only $x_m$ reveals the second direction. A counter modulo $m$ labels both exits zero and preserves $\ket+$, while measurement leaves $I/2$. This also attains the bound in Corollary~\ref{cor:replace} (Appendix~\ref{app:axis}).

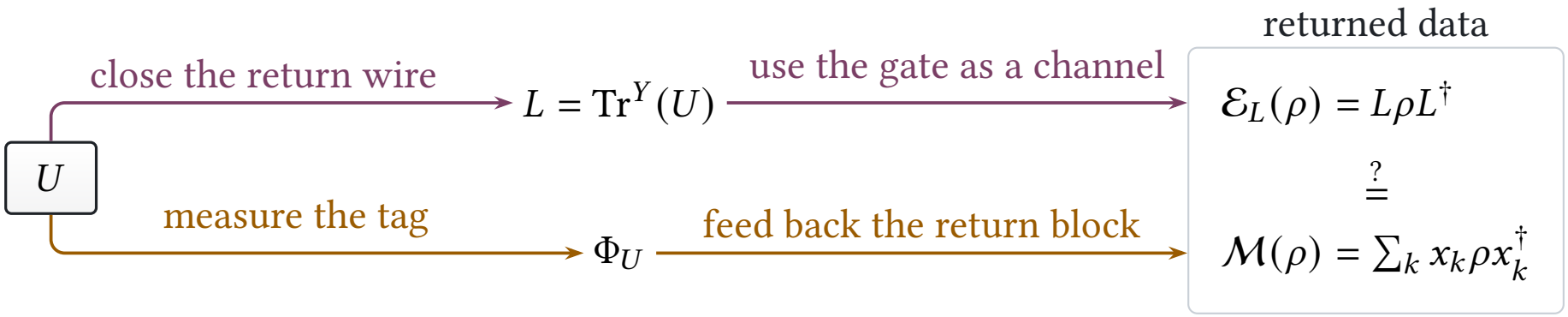
\begin{figure}[!htbp]\centering
\begin{tikzpicture}[kme circuit,>={Stealth[length=1.45mm,width=1mm]},
 route/.style={->,line width=.7pt,rounded corners=3pt},
 action/.style={above=2pt,inner sep=1pt},
 result/.style={anchor=west,inner xsep=4pt}]
 \node[kme gate] (body) at (0,0) {$U$};
 \node (gate) at (4.40,.58) {$L=\Tr^Y(U)$};
 \node (call) at (4.40,-.58) {$\Phi_U$};
 \node[result] (coherent) at (8.9,.58)
   {$\chan L(\rho)=L\rho L^\dagger$};
 \node[result] (measured) at (8.9,-.58)
   {$\meas(\rho)=\sum_k x_k\rho x_k^\dagger$};

 \node[draw=hairline,rounded corners=2pt,inner xsep=3pt,inner ysep=5pt,
       fit=(coherent)(measured)] (outputs) {};
 \node at ($(outputs.west)!.5!(outputs.east)$) {$\stackrel{?}{=}$};
 \node[anchor=south,text=ink] at (outputs.north) {returned data};
 \draw[route,flipback] (body.north) |- node[pos=.73,action]
   {close the return wire} (gate.west);
 \draw[route,accentwarm] (body.south) |- node[pos=.73,action]
   {measure the tag} (call.west);
 \draw[route,flipback] (gate.east) -- node[action]
   {use the gate as a channel} (outputs.west |- coherent.west);
 \draw[route,accentwarm] (call.east) -- node[action]
   {feed back the return block} (outputs.west |- measured.west);
\end{tikzpicture}
\caption{Closing $U:X\oplus Y\to X'\oplus Y$ in $\mathsf{Unitary}$
gives $L:X\to X'$. Measuring the tag gives
$\Phi_U:\operatorname{End}(X)\oplus\operatorname{End}(Y)\to
\operatorname{End}(X')\oplus\operatorname{End}(Y)$, whose return
we close by the classical-sum trace on completely positive trace-nonincreasing maps
(Appendix~\ref{app:readings}). Theorem~\ref{thm:axis} decides when the two channels
agree.}\label{fig:trace-comparison}
\Description{Two routes leave the same unitary body. The upper route
closes the return wire before forming a channel. The lower route
measures the tag on each call and feeds back its return block. The
right column gives the output of each channel on the same input.}
\end{figure}

\paragraph{Replacing the loop in a program.}
For
\code{flipRound}, the exits $(3/5)\mathsf X$ and $-(16/25)I$ already distinguish the
channels of Figure~\ref{fig:trace-comparison}. In \code{flipOnExit} we flip the data only
as it leaves. Its blocks are $(A,B,C,D)=(t\mathsf X,-s\mathsf X,sI,tI)$,
so the immediate exit is $t\mathsf X$ and the exit after $k+1$ returns is
$-s^2t^k\mathsf X$. One $\mathsf X$ can therefore replace the measurements. In the other direction, repeating an available body may cost less than synthesizing the gate. Paetznick and Svore's retry resets the failed guard to zero and reuses the external input port. Feeding it into the return port instead changes the next exit (Appendix~\ref{app:retry})~\cite[Fig.~9]{PaetznickSvore14RUS}. Our exact checker accepts six of the nine rational bodies in Appendix Table~\ref{tab:compiled-cases}.

Leaving a hole in the caller where it uses the loop's data channel gives a \emph{channel context}. The hole can follow, precede or run beside another channel, or occupy one branch of a finite measurement. Equality survives each operation, including a retained reference. For finitely many uses we replace one at a time, holding the others fixed (Appendix~\ref{app:axis}). Unequal channels can be distinguished by an input and a measurement.

\begin{corollary}[Replacement in a caller]\label{cor:replace}
Hiding the exact count gives the measured loop. For a finite iso with nonempty external input, the measured and coherent loops agree in every channel context exactly when $x_0,\ldots,x_m$ span a line. Then hiding the count modulo any $K\ge1$ gives this channel too. Conversely, agreement of the hidden and coherent channels for one $K>\dim Y_1$ suffices. On empty input all these channels agree.
\end{corollary}
Tensoring the closed channel with a reference is allowed in a context. In
\code{bypassRound} we instead add an identity summand \emph{before} closing the body. Only
the immediate exit acts on this summand. Any delayed exit proportional to it must therefore vanish. This implies that replacement with a
bypass is safe exactly when every input exits at once.
\newcommand{\phaseReadout}[1]{
\begin{tikzpicture}[kme circuit,x=#1,y=#1,>={Stealth[length=1.3mm,width=.9mm]},
port/.style={draw=flipout,line width=.8pt},
ret/.style={draw=flipback,line width=.8pt}]
 \node[kme gate,minimum width=.85cm,minimum height=.83cm] (u) at
 (3.30,2.30) {$U$};
 \draw[port,->] (.30,2.55) node[left] {$X$} -- (u.west |- 0,2.55);
 \draw[port,->] (u.east |- 0,2.55) -- (6.85,2.55) node[right] {$X'$};
 \draw[ret] (u.east |- 0,2.05) -- (5.25,2.05)
.. controls (5.90,2.05) and (5.90,0.95) .. (5.25,0.95) -- (1.10,0.95)
.. controls (.45,0.95) and (.45,2.05) .. (1.10,2.05) -- (u.west |-
0,2.05);
 \draw[ret,->] (1.45,2.05) -- (1.90,2.05);
 \draw[ret,->] (4.80,0.95) -- (4.40,0.95);
 \node[kme gate,draw=flipback,text=flipback] at (1.90,0.95) {$zI_Y$};
 \node[kme gate,draw=flipback,text=flipback,inner xsep=3pt] (p) at (3.40,0.95)
 {$e^{i\delta}I_Y$};
 \node[text=flipback] at (6.05,1.45) {$Y$};
 \draw[kme wire] (.30,0) node[left,align=center] {probe\\$\ket0_r$} -- (6.35,0);
 \node[kme gate] at (.95,0) {$H$};
 \node[kme dot] (r) at (3.40,0) {};
 \draw[kme wire] (r) -- (p.south);
 \node[kme gate,minimum width=4.8mm] at (4.50,0) {$S^\dagger$};
 \node[kme gate,minimum width=4.8mm] at (5.64,0) {$H$};
 \node[kme gate,minimum width=5.2mm,draw=accentwarm,text=accentwarm] (m) at (6.80,0)
 {$M_Z$};
 \draw[accentwarm,double,double distance=.65pt,->] (m.east) --
 (7.75,0) node[right] {$b$};
\end{tikzpicture}}
\section{Applications of the coherent loop known from physics}\label{sec:phase}\label{sec:family}
We find the loop that keeps no count in different guises in physics. It seems physicists have
studied it for a long time, in rings, cavities and scattering regions and such. There one learns what circulates in the loop from its response to a phase on the
return path. In this section we do the same for a clause table. The identities that we use are
known, and what we add is a one-qubit program that reads the circulating weight.

\paragraph{A phase on the return wire.}
Once \code{guardRound} is closed, the caller can see the sign change by using a bypass. But the sign
alone does not tell us how it emerged, because a clause that exits at once with amplitude $-1$ gives
exactly the same gate as the rotation with feedback. If we want to learn which body we have, we can
put a phase on the return wire before we close it, since only the rotation sends amplitude through
that wire. We can either compute the response from the table, or probe it if we have access to the
wire, and in both cases the exits still interfere.
In \code{trace (guardRound; phaseBack)} the second iso passes \code{exit unit} straight
through and multiplies \code{back unit} by $z=e^{i\varphi}$. For $z=-1$ its return clause
reads \mbox{\code{back unit} $\leftrightarrow$ \code{-1 . back unit}}.

\par\smallskip\noindent\begin{minipage}[c]{.41\linewidth}
\setlength{\parindent}{1em}\indent The direct
$3/5$ misses the gate, the first return picks up $z$ and gives
$-(16/25)z$, and the next gives $-(48/125)z^2$. With $t=3/5$ and
$s=4/5$, each further trip contributes another factor $tz$, giving
\[
 \begin{aligned}
 \Theta_{\rm rot}(z)&=t-s^2z(1+tz+t^2z^2+\cdots)\\
 &=\frac{t-z}{1-tz}.
 \end{aligned}
\]
\end{minipage}\hfill
\begin{minipage}[c]{.26\linewidth}\centering
\begin{tikzpicture}[x=2.55cm,y=2.55cm,font=\small,
 exit/.style={draw=flipout,line width=.9pt}]
 \draw[hairline,line width=.6pt] (-98:1) arc (-98:10:1);
 \draw[hairline,line width=.6pt] (-.08,0) -- (1.06,0);
 \node[anchor=north east,text=muted,inner sep=2pt] at (0,0) {$0$};
 \node[anchor=north west,text=muted,inner sep=2pt] at (1,0) {$1$};
 \draw[exit,-{Stealth[length=1.8mm,width=1.4mm]}] (0,0) -- ++(0:.6) coordinate (p0);
 \draw[exit,-{Stealth[length=1.8mm,width=1.4mm]}] (p0) -- ++(240:.64) coordinate (p1);
 \draw[muted,dashed,line width=.5pt] (p1) -- ++(240:.2);
 \draw[flipback,line width=.6pt] ($(p1)+(240:.13)$) arc (240:300:.13);
 \node[text=flipback,inner sep=1pt] at ($(p1)+(270:.21)$) {$\varphi$};
 \draw[exit,-{Stealth[length=1.8mm,width=1.4mm]}] (p1) -- ++(300:.384) coordinate (p2);
 \draw[exit,line width=.7pt] (p2) -- ++(0:.2304) -- ++(60:.13824) -- ++(120:.082944)
   -- ++(180:.0497664) -- ++(240:.0298598) -- ++(300:.0179159) -- ++(0:.0107495);
 \node[above,text=flipout,inner sep=2pt] at (.3,0) {$x_0$};
 \node[left,text=flipout,inner sep=3pt] at ($(p0)!.45!(p1)$) {$zx_1$};
 \node[right,text=flipout,inner sep=3pt] at ($(p1)!.3!(p2)$) {$z^2x_2$};
 \node[circle,draw=ink,fill=white,line width=.6pt,minimum size=1.6mm,inner sep=0pt]
   at (-46.83:1) {};
 \node[anchor=west,inner sep=0pt] at (.83,-.71) {$\Theta_{\rm rot}(z)$};
\end{tikzpicture}
\end{minipage}\hfill
\begin{minipage}[c]{.30\linewidth}\centering
\includegraphics[width=\linewidth,alt={The phase-marked return loop. Each return adds a factor z.}]{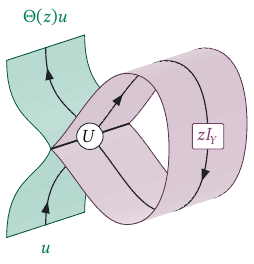}
\end{minipage}\par

Drawn tip to tail, here for $\varphi=60^\circ$, each arrow after the first return is the one
before it shrunk by $t$ and turned by $\varphi$, so the arrows wind into one point of the unit
circle, since $|t-z|=|1-tz|$.

On \code{exit unit} the first call sends amplitude $s=4/5$ back, so if we measure the guard we get
\kw{back} with probability $|s|^2=16/25$. The next call then starts on \code{back unit}. There the
return amplitude is $t=3/5$, so the probability of another return is $|t|^2=9/25$. This means that
the probabilities of making at least one, two and three returns are $s^2,s^2t^2,s^2t^4$. If we sum
these tails, a run with $k$ returns is counted $k$ times, and so the mean is $s^2/(1-t^2)=1$
whenever $s\ne0$. A smaller chance $s^2$ of entering is exactly offset by a longer stay, which is
$1/s^2$ returns on average once we are inside.

When we close the wire coherently, the same returns contribute amplitudes
$s,stz,s(tz)^2,\ldots$ just before the phase gate. At $z=1$ they add to
$s/(1-t)=2$ on unit input. The squared magnitude is the
\emph{circulating weight}, here $|2|^2=4$, four times the measured mean. At $z=-1$ the signs alternate,
giving amplitude $s/(1+t)=1/2$ and weight $1/4$.

To see this weight at the output, compare nearby phases. From the closed form $(t-z)/(1-tz)$,
\[
 \Theta_{\rm rot}(1)=\frac{t-1}{1-t}=-1,
 \qquad
 \frac{d\Theta_{\rm rot}}{dz}=\frac{t^2-1}{(1-tz)^2},
 \qquad
 \Theta_{\rm rot}'(1)=-\frac{1+t}{1-t}=-\frac{8/5}{2/5}=-4 .
\]
Since $e^{i\delta}=1+i\delta+O(\delta^2)$, this gives
$\Theta_{\rm rot}(e^{i\delta})=-1-4i\delta+O(\delta^2)$, so its phase
changes by $4\delta$, the weight times $\delta$, to first order. Heebner and Boyd obtain the same factor for a
lossless ring at resonance ($z=1$): it is the intensity inside the ring divided by
the incident intensity~\cite[p.~848, Eq.~(7)]{HeebnerBoyd99Ring}. If a trip adds phase $\omega\tau_0$ at angular frequency $\omega$ and the coupler is independent of frequency, the delay relative to the direct path is $4\tau_0$~\cite{Wigner55Phase,Smith60LifetimeMatrix}.
\paragraph{From one return wire to a finite body.}
Write $F_zu$ for the return leaving the body just before the phase gate. The first call puts $Cu$ there. The gate feeds $zF_z u$ back in, so $D$ contributes $zDF_z u$ to the next return and $B$ contributes $zBF_z u$ to the external output. On the emitting space $Y_1$ the powers of $D_1=D|_{Y_1}$ decay (Theorem~\ref{thm:total}), so $F_z=(I_{Y_1}-zD_1)^{-1}C$.
Andr\'es-Mart\'inez evaluates feedback frequency by
frequency~\cite[Thm.~3.4.23]{AndresMartinez22Thesis}. The colligation identity gives the
phase derivative~\cite[Eq.~(4.10)]{BehrndtHassiSnoo09Colligations}, and monitored
recurrence gives its average and dimension formula with the first call
included~\cite[Eq.~(8), Thm.~3.2]{Bourgain14Subspace}.
\begin{theorem}[The measured mean and the phase derivative]\label{thm:deriv}
For a finite unitary body, let $x_k$ be the exit map after $k$ returns.
At $z=e^{i\varphi}$ the coherent output map is
$\Theta(z)=A+zBF_z=\sum_{k\ge0}z^k x_k$. Measuring the guard gives exit $k$
with probability $\|x_k u\|^2$ on unit input $u$, so the mean number
of returns is $\langle u,Nu\rangle$ for $N=\sum_{k\ge0}k\,x_k^\dagger x_k$. Then
\[
 Q(z)=-i\Theta(z)^\dagger\frac{d}{d\varphi}\Theta(e^{i\varphi})
     =F_z^\dagger F_z,\qquad
 \frac1{2\pi}\int_0^{2\pi}Q(e^{i\varphi})\,d\varphi=N,\qquad
 \tr N=\dim Y_1 .
\]
\end{theorem}
At phases $z$ and $w=ze^{i\delta}$ the body takes $(u,zF_z u)$ to $(\Theta(z)u,F_z u)$ and likewise at $w$. Preserving the inner product for this pair on unit input $u$ gives
\[
 \langle\Theta(z)u,\Theta(w)u\rangle
 =1+(e^{i\delta}-1)\langle F_z u,F_w u\rangle .
\]
As $w$ approaches $z$, the return vectors agree in the limit, so the imaginary
part of the overlap is $\delta\|F_z u\|^2$ to first order. Its slope
$\langle u,Q(z)u\rangle$ measures the circulating weight. For a fixed return
count $k$, the output simply acquires $z^k$, so $\Theta(z)=z^kL$ and $Q(z)=kI$.

Averaging $\|F_z u\|^2$ over a full turn cancels the cross terms, leaving
$\|Cu\|^2+\|D_1Cu\|^2+\|D_1^2Cu\|^2+\cdots$. These terms are the probabilities of at least one
return, at least two returns, and so on, so their sum counts a run with $k$ returns $k$ times. This
is useful when the agreement test allows us to replace the loop by a measured one, because then it
gives the expected cost of the replacement in calls to the body, which is $1+\langle u,Nu\rangle$ if
we include the first call.

If we sum these means over an orthonormal input basis we get $\tr N$. To see why this is a
dimension, we substitute $CC^\dagger=I_{Y_1}-D_1D_1^\dagger$ into each tail. With
$a_j=\tr(D_1^jD_1^{\dagger j})$, the $j$th tail then contributes $a_j-a_{j+1}$. These differences sum to $a_0=\dim Y_1$ since $D_1^j\to0$ (Appendix~\ref{app:deriv}). For $X'=X$, counting the initial call gives the monitored sum $\dim X+\dim Y_1$~\cite[Thm.~3.2, Eq.~(9)]{Bourgain14Subspace}.

\paragraph{Reading the weight with one qubit.}
We let a qubit turn a little every time the amplitude crosses the return wire. This idea comes from Larmor clocks, which are formulated to probe how much time a particle spends in
a region. It is done by having a weak magnetic field turn its spin in that restricted
region~\cite{Buttiker83Larmor,Steinberg95Dwell}.

\begin{figure}[!htbp]\centering
\begin{minipage}[c]{.54\linewidth}\centering
\phaseReadout{.78cm}
\end{minipage}\hfill\begin{minipage}[c]{.44\linewidth}\centering
\begin{tikzpicture}[kme circuit,x=.82cm,y=.41cm,
 every node/.style={font=\small,inner sep=1.5pt}]
 \node[anchor=south west] at (-3.18,4.45) {circulating weight};
 \draw[muted] (-3.14,4.24) -- (-3.14,0) -- (3.14,0);
 \draw[hairline] (-3.14,4) -- (0,4);
 \draw[accentwarm,dashed] (-3.14,1) -- (3.14,1);
 \node[above right,text=accentwarm] at (-2.40,1) {mean};
 \foreach \v in {1,4}
   \node[left] at (-3.14,\v) {$\v$};
 \draw[flipback,line width=1pt] plot[domain=-pi:pi,samples=101]
   (\x,{16/(34-30*cos(deg(\x)))});
 \fill[flipback] (0,4) circle (1.45pt);
 \fill[flipback] (pi,.25) circle (1.45pt);
 \node[right,text=flipback] at (pi,.25) {$1/4$};
 \foreach \x/\lab in {-3.1416/-\pi,0/0,3.1416/\pi}
   \node[below] at (\x,0) {$\lab$};
 \node[below] at (0,-.87) {return phase $\varphi$};
\end{tikzpicture}
\end{minipage}
\caption{Distributivity carries the probe through the external and returning ports. Before the final gates the state is
$(\ket0\otimes\Theta(z)u+\ket1\otimes\Theta(ze^{i\delta})u)/\sqrt2$.
The curve is the weight for \code{guardRound}, the dashed line its mean.}
\label{fig:phase-probe}
\Description{A probe qubit controls the extra return phase. At zero phase the weight is four, and its average over the full circle is one.}
\end{figure}
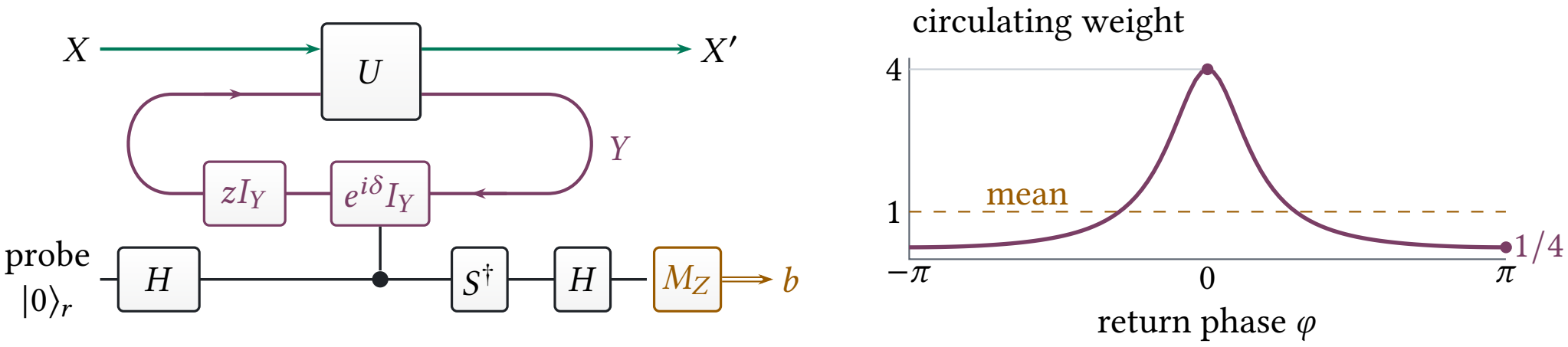

In Figure~\ref{fig:phase-probe} the probe starts in $(\ket0+\ket1)/\sqrt2$ and travels with
the data, which enlarges the return wire to $H_r\otimes Y$. On each return its two branches
pick up $z$ and $ze^{i\delta}$, so after $k$ returns their relative phase is $e^{ik\delta}$.
Once the exits have added, we apply $S^\dagger$, which multiplies the second branch by $-i$, and
the final Hadamard reads the imaginary part of the overlap~\cite[p.~1, following
Eq.~(3)]{Childs13Hadamard}:
\[
 \Pr(b=0)-\Pr(b=1)
 =\operatorname{Im}\langle\Theta(z)u,\Theta(ze^{i\delta})u\rangle
 =\delta\,\|F_z u\|^2+O(\delta^2).
\]
For an immediate exit the two bits stay balanced, whereas for \code{guardRound} at $z=1$ we get a
difference of $4\delta+O(\delta^2)$. So over $n$ runs, the difference of the two frequencies divided
by $\delta$ is an estimate of four, with bias $O(\delta)$ and variance at most $1/(n\delta^2)$. Near
$t=1$ the peak gets narrower and the probe needs a smaller step (Appendix~\ref{app:observing}).

\paragraph{Averaging over the phase.}
Now we keep $\delta$ fixed and choose $z$ uniformly for each run. When we average $z^{k-j}$, only
the pairs with equal counts survive. Each count $k$ that survives turns the probe by $k\delta$, so
for \code{guardRound} the bit probabilities now differ by $\delta+O(\delta^2)$, which means that the probe reads
the measured mean of one. The same average on the data gives
\begin{equation}\label{eq:haar}
 \meas(\rho)=\frac1{2\pi}\int_0^{2\pi}\Theta(e^{i\varphi})\rho
       \Theta(e^{i\varphi})^\dagger\,d\varphi .
\end{equation}
Without the probe, the bypass caller reads $1$ at $z=1$ and $0$ at $z=-1$. A fair coin
between them gives $1$ half the time. Only odd counts change sign, so equal
parities still interfere (Appendix~\ref{app:readings}).

Over a full turn, the first Hadamard sends $1/\sqrt2$ down each path. The second one subtracts the
loop path from the bypass and divides by $\sqrt2$, so at output $1$ we get the amplitude
$(1-\Theta_{\rm rot}(z))/2$. Since $|\Theta_{\rm rot}(z)|=1$, its probability is $(1-\operatorname{Re}\Theta_{\rm rot}(z))/2$. Every delayed exit carries a power $z^k$ whose average vanishes, leaving the immediate $3/5$ and probability $(1-3/5)/2=1/5$.

Varying $z$ gives \code{guardRound} an overall phase because every exit is a multiple of one gate. Conversely, a fixed data channel has the same value at $z=1$ as its average, so coherent feedback and guard measurement agree (Appendix~\ref{app:deriv}).

\par\medskip\noindent\begin{minipage}[b]{.67\linewidth}
\setlength{\parindent}{1em}\indent{\rightskip=7pt \textit{Loops in sequence.} At $z=1$ two closed \code{guardRound} loops look like a straight wire because their signs cancel. We put the probe qubit on both return wires so that either loop can turn it by $\delta$.\par}

In \code{twoSections} we close both return ports together (Appendix~\ref{app:programs}). Follow the external sheet from $U$ to $V$. Each return picks up the same $z$ on
either wire, so $i$ returns below and $j$ above carry $z^{i+j}$ with exit
map $\smash[t]{x_j^Vx_i^U}$. One trip below and two above thus carry the same $z^3$ as three below.
Their amplitudes add, giving $x_k=\smash{\sum_{i+j=k}x_j^Vx_i^U}$ at total count $k$, and response
$\Theta_{\rm rot}(z)^2$ for two rotations.

In two identical rings a short pulse records the total. The first pulse passes straight through both rings. One trip later, the pulse from a trip in the first ring meets the pulse from a trip in the second.
\end{minipage}\hfill
\begin{minipage}[b]{.33\linewidth}\raggedleft
\includegraphics[width=\linewidth,alt={Two closed loops U and V in sequence on one sheet, with the same phase z on both return wires and the response after each loop.}]{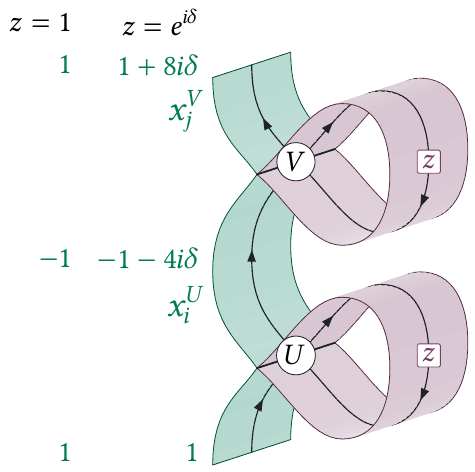}
\end{minipage}\par

At resonance the two sign changes cancel. But when we vary the common phase the responses multiply, so their phase shifts add. One ring multiplied the amplitude by $-1-4i\delta+O(\delta^2)$ at $z=e^{i\delta}$. The pair multiplies it by $(-1-4i\delta)^2=1+8i\delta+O(\delta^2)$, as labeled on the sheet, and the probe reads the imaginary part: a bit imbalance of $8\delta+O(\delta^2)$ for the pair and zero for a straight wire. At every $z$ the weights add. Each averages over $z$ to one, its measured mean (Theorem~\ref{thm:deriv}), so the pair averages two. The probe cannot tell which loop returned, so a return below and one above still interfere.

\section{Further related work and future directions}
Sabry et al.\ iterate by recurring on smaller arguments~\cite{SabryValironVizzotto18}, whereas closing the return wire lets arbitrarily many trips contribute to a single clause. Cl\'ement and Perdrix eliminate feedback in polarizing beam-splitter diagrams on at least two wires with invertible gates, where a path uses each feedback wire at most twice~\cite[Prop.~26]{ClementPerdrix20PBS}. For our unitary tables Andr\'es-Mart\'inez's construction sums all trips through each port~\cite[Thm.~3.3.15]{AndresMartinez22Thesis}.

A fresh test qubit distinguishes calls three and five~\cite[Fig.~2 and \S~4]{AssoliniDiPierro25Loops}, whereas our parity bit gives them the same label. Andr\'es-Mart\'inez varies how well each test distinguishes the guard values~\cite[\S~4.2]{AndresMartinez22Thesis}. Silq checks when a temporary can be uncomputed~\cite{Silq20}. For a count, our test tells us when discarding it already suffices. A runtime transformer computes the expected cost of measured iteration~\cite{OlmedoDiazCaro19}, while the probe recovers its mean return count from interfering exits.

\paragraph{Future work.}
Separate counters remember which loop returned. Whether a shared total suffices can be decided by comparing the data channels (Appendix~\ref{app:axis}). We would like to infer this from the clauses, also for recursive calls that reach the same depth by different routes.

\section{Conclusion}
Can a quantum computer run a loop? For a finite reversible body we show three ways to do it. We can keep the count in a register that advances on each return, measure the guard after each call to decide whether to repeat, or leave the count implicit and compile coherent feedback into a gate. They agree on the data exactly when the first $m+1$ exits are multiples of one exit (Theorem~\ref{thm:axis}).

All three read the series $A+B(I+D+D^2+\cdots)C$. Bartha's Kleene formula takes the limit of this
series, and the term $BD^kC$ is our exit map
$x_{k+1}$~\cite[Eq.~(1)]{Bartha14QuantumTuringAutomata}. Over the Booleans the same series is
reachability, $I\lor D\lor D^2\lor\cdots$. Its terms can only add and a path after five returns
cannot undo one after three. Amplitudes, however, can cancel, as in $3/5-16/25-\cdots=-1$. The
coherent loop adds them, a counter keeps them apart, and measurement adds their probabilities.

The choice is there wherever a program's history is quantum. For example, even a set in
superposition needs a history-independent representation: if two insertion orders leave $[1,2]$ and $[2,1]$ for the same set, their amplitudes no longer cancel~\cite[\S~1.2, Def.~3.1]{YuanCarbin22Tower}. Two loops in sequence show this. The first sends $\ket0$ straight through and $\ket1$ once around, the second the reverse, so on $\ket+$ both branches make one return. A shared counter reads $1$ on both, like the set, leaving $\ket+$. A counter on each loop reads $(0,1)$ beside $\ket0$ and $(1,0)$ beside $\ket1$, like the two lists, and discarding them leaves an equal mixture (Appendix~\ref{app:programs}). We knew all along that there was one return. What changed the qubit was writing down where it happened. Even a counter, the simplest data structure, has a history that a program can keep, measure or erase. Each has a consequence, and only erased histories interfere.

\par\smallskip\noindent\textbf{AI Use.}
We used ChatGPT Codex (GPT-6.1 Sol at Max effort) to format prose, fix grammar, generate
TeX for figures, survey the literature (especially in optics), implement allocation and hiding
in the artifact that accompanies the paper, and also to occasionally check our reasoning. We
also used Opus 5.5 for manuscript review and formatting. We verified the results and take full
responsibility for the paper.

\section*{Data-Availability Statement}
The accompanying artifact contains the \textsc{iso} interpreter, the paper's runnable
examples, an exact checker for real rational clause tables, and a script for comparing
the checker with a direct channel calculation. We plan to submit the artifact for
evaluation if the paper is accepted.

\clearpage
\appendix
\newlength{\appendixindent}
\setlength{\appendixindent}{\parindent}
\noindent Citations in these appendices refer to the reference list of the paper.\par\medskip
\section{Typing and interpreting the clauses}\label{app:rules}
\subsection{Syntax}
In \code{trace guardRound on unit}, the part \code{trace guardRound} closes the return wire of the
named table, and \code{on} applies the iso that we get to \code{unit}. The grammar is given in
Figure~\ref{fig:syntax}. Types are built from $0$ and $1$ by sum and tensor, which we write as
\code{+} and \code{x} in source types. In programs we write \code{;} for sequence, \code{+} for
direct sum, \code{*} for tensor and \code{dagger} for the adjoint.
\begin{figure}[!htbp]
\centering
\(\begin{aligned}
a &::= 0\mid 1\mid a_1+a_2\mid a_1\otimes a_2\\ v &::= *\mid
x\mid\mathrm{left}\ v\mid\mathrm{right}\ v
\mid\langle v_1,v_2\rangle
       \mid\mathsf{exit}\ v\mid\mathsf{back}\ v\\
p,q &::= *\mid x\mid\langle p,q\rangle\\ e &::= v\mid
{\textstyle\sum_i}\alpha_i e_i
       \mid\mathsf{let}\ p=\omega\,q\ \mathsf{in}\ e\\
 \omega &::= f\mid\{v_i\leftrightarrow e_i\}_{i\in I}
    \mid\omega\,;\,\omega\mid\omega\oplus\omega\mid\omega\otimes
\omega
    \mid\omega^\dagger\mid\mathsf{trace}_{c}\,\omega\\
t &::= e\mid\omega\,t\\
 \mathit{decl} &::= f\mathbin{::}a\leftrightarrow b\ ;\ f=\omega
     \mid \mathsf{round}\ f:a+c=\{v_i\leftrightarrow e_i\}_{i\in I}
\end{aligned}\)
\caption{Finite iso definitions. A name $f$ refers to an earlier
closed definition. The coefficient $\alpha_i$ is a complex scalar. A
signature uses $::$, while the \kw{round} abbreviation uses $:$. In $\mathsf{trace}_c$, the return has type $c$.}\label{fig:syntax}
\Description{The grammar separates types, patterns, expressions and
reversible definitions.}
\end{figure}
Before we match or type a program, we recursively replace $\mathsf{exit}\,v$ and $\mathsf{back}\,v$
by $\mathrm{left}\,v$ and $\mathrm{right}\,v$ and keep their payloads. The other surface
abbreviations are given in Section~\ref{sec:iso}. In listings we render \code{<->} as
$\leftrightarrow$ and \code{<}, \code{>} as $\langle$,~$\rangle$. The surface prefix operators
(including \code{dagger}, which we write as $\omega^\dagger$ in formulas) bind more tightly than
\code{*}, which binds more tightly than \code{+}, and \code{;} binds the least. The outer \code{on}
applies the entire program to its input, and in the core grammar this is written $\omega\,t$.

\subsection{Statics}
Both checking and evaluation go by induction on the pair $(|\Sigma|,s)$ in lexicographic order,
where $s$ is the size of the subprogram. When we unfold a name the declaration prefix gets shorter,
and when we check a clause or its local call we go down into a proper subterm. At each such call we
use the checked matrix of the smaller iso. Once the matrix combinators are elaborated, they are
evaluated by structural recursion.

We write $\Sigma\ \mathsf{ok}$ for a checked prefix. Both declaration forms add a fresh name whose
body is checked in that prefix. We write $\Sigma\vdash d\Rightarrow\Sigma'$ for the extension, and
$\sigma=(a+c)\leftrightarrow(a+c)$ for the type of a \kw{round}.
\[
 \frac{}{\varnothing\ \mathsf{ok}}\qquad
 \frac{\Sigma\ \mathsf{ok}\quad f\notin\operatorname{dom}(\Sigma)
       \quad\Sigma\vdash\omega:a\leftrightarrow b}
      {\Sigma,(f=\omega:a\leftrightarrow b)\ \mathsf{ok}} .
\]
So an ordinary declaration adds $(f=\omega:a\leftrightarrow b)$. For a \kw{round} we need the same
freshness premise, and then from $\Sigma\vdash\mathcal T:\sigma$ we get $\Sigma\vdash\kw{round}\
f:a+c=\mathcal T\Rightarrow\Sigma,(f=\mathcal T:\sigma)$.
\paragraph{Patterns and expressions.}
A context $\Delta$ gives a type to each pattern variable, and we write $\Delta_1,\Delta_2$ only when
the two contexts have disjoint domains. The values that we can assign to a variable of type $a$ are
the ones in its finite basis:
\[
\begin{aligned}
 \mathcal B(0)&=\varnothing,& \mathcal B(1)&=\{*\},\\
 \mathcal B(a+b)&=\mathrm{left}\,\mathcal B(a)\ \sqcup\
 \mathrm{right}\,\mathcal B(b),
 &\mathcal B(a\otimes b)&=\mathcal B(a)\times\mathcal B(b).
\end{aligned}
\]
Note that $\mathcal B(0)$ is empty, so the empty table gives the unique map on $0$. Whenever we
choose a unit input, or require that the exits span a line, we assume that the external input type
has at least one basis value.

With the pattern judgment $\Delta\vdash v:a$ each variable is bound to one basis value:
\begin{mathpar}
 \isorule{}{\,\varnothing\vdash *:1}
 \and \isorule{}{x:a\vdash x:a}
 \and \isorule{\Delta\vdash v:a}{\Delta\vdash\mathrm{left}\ v:a+b}
 \and \isorule{\Delta\vdash v:b}{\Delta\vdash\mathrm{right}\ v:a+b}\\
 \isorule{\Delta_1\vdash v:a\\\Delta_2\vdash w:b}
       {\Delta_1,\Delta_2\vdash\langle v,w\rangle:a\otimes b}.
\end{mathpar}
An assignment $\gamma\in\mathcal B(\Delta)=\prod_{(x:a)\in\Delta}\mathcal B(a)$
chooses one basis value for each variable. So there is exactly one way to assign no variables, and
there is no way to assign a variable of empty type. We write $\mathcal H(\Delta)=\mathbb C^{\mathcal
B(\Delta)}$ for the space that has these assignments as its basis.

Substitution builds the value $v[\gamma]$ from the assignment, and matching goes the other way and
recovers $\gamma$ from that value. For unit there is nothing to bind, a variable binds the value
itself, and a pair matches its two components in disjoint contexts. A tag restricts which values can
match, but when a value does match we remove the tag and continue. So a product pattern that has no
tag tests gives a bijection onto the whole basis, and this includes the case where the basis is
empty.

\begin{figure}[!htbp]\centering
\begin{minipage}{.62\linewidth}\centering
\begin{tikzpicture}[kme circuit,>={Stealth[length=1.3mm,width=.9mm]}]
 \node at (-2.15,1.22)
   {$\textcolor{flipout}{\kw{exit}\,*}\leftrightarrow\tfrac35\,\kw
{exit}\,*+\tfrac45\,\kw{back}\,*$};
 \node at (2.15,1.22)
   {$\textcolor{flipback}{\kw{back}\,*}\leftrightarrow-\tfrac45\,\kw
{exit}\,*+\tfrac35\,\kw{back}\,*$};
 \draw[->,flipout,line width=.65pt] (-2.15,.97) -- (-.60,-.09)
   node[pos=.55,below left=1pt] {$\mathbf c_{\rm exit}$};
 \draw[->,flipback,line width=.65pt] (2.15,.97) -- (.60,-.09)
   node[pos=.55,below right=1pt] {$\mathbf c_{\rm back}$};
 \node[anchor=east] at (-1.28,-.66) {$M=R_\theta=$};
 \fill[flipout!9] (-1.20,-.18) rectangle (0,-1.14);
 \fill[flipback!9] (0,-.18) rectangle (1.20,-1.14);
 \draw[ink] (-1.07,-.18) -- (-1.20,-.18) -- (-1.20,-1.14) --
 (-1.07,-1.14);
 \draw[ink] (1.07,-.18) -- (1.20,-.18) -- (1.20,-1.14) --
 (1.07,-1.14);
 \node[text=flipout] at (-.60,-.42) {$3/5$};
 \node[text=flipout] at (-.60,-.90) {$4/5$};
 \node[text=flipback] at (.60,-.42) {$-4/5$};
 \node[text=flipback] at (.60,-.90) {$3/5$};
 \node[anchor=west] at (1.40,-.42) {\kw{exit}\,$*$};
 \node[anchor=west] at (1.40,-.90) {\kw{back}\,$*$};
\end{tikzpicture}
\end{minipage}\hfill
\begin{minipage}{.35\linewidth}\centering
\begin{tikzpicture}[x=1.25cm,y=1.25cm,>={Stealth[length=1.3mm,width=.9mm]},
 every node/.style={font=\small,inner sep=1pt}]
 \pgfmathsetmacro{\rotangle}{atan2(4,3)}
 \draw[hairline] (0,0) circle[radius=1];
 \draw[muted,->] (-1.05,0) -- (1.12,0) node[below right] {$\ket{\kw{exit}\,*}$};
 \draw[muted,->] (0,-1.05) -- (0,1.12) node[above] {$\ket{\kw{back}\,*}$};
 \foreach \start/\col in {0/flipout,90/flipback}{
   \draw[\col,line width=.5pt,->] (\start:.34)
     arc[start angle=\start,end angle=\start+\rotangle,radius=.34];
   \node[text=\col] at ({\start+\rotangle/2}:.53) {$\theta$};
 }
 \draw[flipout,line width=.9pt,->] (0,0) -- (.6,.8)
   node[pos=.74,sloped,above=2pt] {$\mathbf c_{\rm exit}$};
 \draw[flipback,line width=.9pt,->] (0,0) -- (-.8,.6)
   node[pos=.70,sloped,below=1.5pt] {$\mathbf c_{\rm back}$};
 \draw[ink,line width=.45pt] (.09,.12) -- (-.03,.21) -- (-.12,.09);
\end{tikzpicture}
\end{minipage}\par\smallskip
\noindent\begin{minipage}[c]{.42\linewidth}\centering
$\displaystyle
\begin{aligned}
 \|\mathbf c_{\rm exit}\|^2 &= \frac{9+16}{25}=1,\\[2pt]
 \|\mathbf c_{\rm back}\|^2 &= \frac{16+9}{25}=1.
\end{aligned}$
\end{minipage}\hfill
\begin{minipage}[c]{.56\linewidth}\centering
$\displaystyle
\begin{aligned}
 \langle\mathbf c_{\rm exit},\mathbf c_{\rm back}\rangle
 &=\underbrace{\textcolor{flipout}{\tfrac35}\,
       \textcolor{flipback}{\bigl(-\tfrac45\bigr)}}_{\text{exit row}}
   +\underbrace{\textcolor{flipout}{\tfrac45}\,
       \textcolor{flipback}{\bigl(\tfrac35\bigr)}}_{\text{back row}}\\
 &=-\tfrac{12}{25}+\tfrac{12}{25}=0.
\end{aligned}$
\end{minipage}\par
\caption{Each clause supplies one column of $R_\theta$. Here $*$ is \code{unit}. Both basis vectors rotate through $\theta$ and stay perpendicular. The products pair entries from the same row, conjugating the first for complex columns.}\label{fig:column-test}
\Description{The exit and back clauses give the columns $(3/5,4/5)$
and $(-4/5,3/5)$. Two arcs mark the counterclockwise rotation from
each input basis axis to its column. A square marks the right angle
between columns.}
\end{figure}
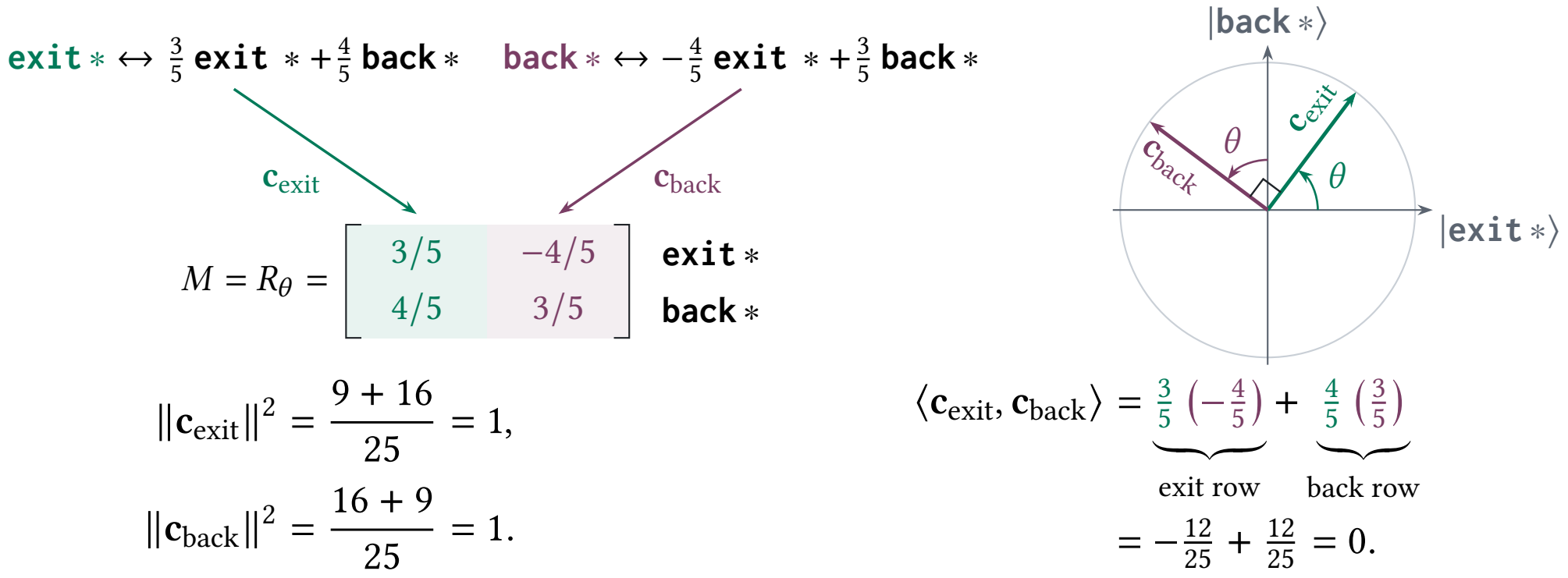

This is why a local call can use $q$ to assemble its argument and $p$ to bind
every possible result. A variable in either position may carry a whole tagged
value. The expression rules use these bindings in the judgment
$\Sigma;\Delta\vdash e:a$.
\begin{mathpar}
 \isorule{\Delta\vdash v:a}{\Sigma;\Delta\vdash v:a}
 \and
 \isorule{\Sigma;\Delta\vdash e_i:a\ (i\in I)\\\alpha_i\in\C}
      {\Sigma;\Delta\vdash\sum_{i\in I}\alpha_i e_i:a}\\
 \isorule{\Delta_1\vdash q:c\\\Sigma\vdash\omega:c\leftrightarrow b\\
             \Delta_p\vdash p:b\\\Sigma;\Delta_2,\Delta_p\vdash e:a}
     {\Sigma;\Delta_1,\Delta_2\vdash
        \mathsf{let}\ p=\omega\,q\ \mathsf{in}\ e:a}.
\end{mathpar}
The result pattern is fresh and irrefutable by the bijection above.
An empty sum in any context denotes the zero map from $\mathcal H(\Delta)$.
For instance, $\mathrm{left}\,x$ in $0+1\leftrightarrow1$ may have this
right-hand side under $x:0$ because it contributes no column. A zero column
on an inhabited input would violate the Gram test.
A closed term is a closed expression or an application to a closed term.
\[
 \frac{\Sigma;\varnothing\vdash e:a}{\Sigma\vdash e:a}
 \qquad
 \frac{\Sigma\vdash t:a\qquad\Sigma\vdash\omega:a\leftrightarrow b}
      {\Sigma\vdash\omega\,t:b}.
\]
The matching clause gives column $s$ of $M$ on input $s$. Its Gram entry
$(M^\dagger M)_{ss'}=\sum_t\overline{M_{ts}}M_{ts'}$ tests the squared
norm when $s=s'$ and the inner product otherwise. Once the columns are
known, the dense test takes $O(d^3)$ operations for $d$ basis inputs. Figure~\ref{fig:column-test} shows the test on \code{guardRound}.
\par\par
\begin{mathpar}
\isorule{\Delta_i\vdash v_i:a\quad \Sigma;\Delta_i\vdash
e_i:b\quad(i\in I)\\
   \bigl(v_i[\mathcal B(\Delta_i)]\bigr)_{i\in I}\ \text{disjointly
   covers }\mathcal B(a)\\
\Sigma;\gamma\vdash e_i\Downarrow\sum_{t\in\mathcal B(b)}
       M_{t,v_i[\gamma]}\ket t
       \quad(i\in I,\ \gamma\in\mathcal B(\Delta_i))\\
|\mathcal B(a)|=|\mathcal B(b)|\quad M^\dagger M=I}
  {\Sigma\vdash\{v_i\leftrightarrow e_i\}_{i\in I}:a\leftrightarrow
  b}
\end{mathpar}
The ground instances $v_i[\mathcal B(\Delta_i)]$ partition the input basis,
and empty parts contribute no columns. Over an exact coefficient domain such as
$\mathbb Q(i,\sqrt2)$ the rule is decidable. For unrestricted mathematical
complex parameters it defines a predicate.

\paragraph{Reversible combinators.}
For $M\in\C^{\mathcal B(b)\times\mathcal B(a)}$ the atom rule is
\[
 \frac{|\mathcal B(a)|=|\mathcal B(b)|\qquad M^\dagger M=I}
      {[M]:a\leftrightarrow b}.
\]
Write $\omega,\nu$ for reversible programs and omit the common $\Sigma$ in
the following rules. A bound name has the
type at its declaration. For finite types we have the structural isos
of $\Pi$ as abbreviations for the corresponding permutation clauses,
including identity, symmetries and distributivity~\cite[\S~2]{JamesSabry13Interpreters}. Here $I_a$ fixes each basis value, $\sigma_{a,b}:a\otimes b\leftrightarrow b\otimes a$
exchanges the components, and $\mathsf{unit}_\otimes:a\otimes1\leftrightarrow a$
drops the unique $*$. Distributivity sends $(j,\mathrm{in}_i\,x)$ to
$\mathrm{in}_i(j,x)$, with $j:[K]$ in $d_K$ of Appendix~\ref{app:readings}.
The reversible rules are
\begin{mathpar}
 \isorule{f:a\leftrightarrow b\in\Sigma}{f:a\leftrightarrow b}
 \and\isorule{\omega:a\leftrightarrow b\\\nu:b\leftrightarrow d}
                   {\omega\,;\,\nu:a\leftrightarrow d}
 \and\isorule{\omega:a\leftrightarrow b}{\omega^\dagger:b\leftrightarrow a}\\
 \isorule{\omega:a\leftrightarrow b\\\nu:c\leftrightarrow d}
            {\omega\oplus \nu:a+c\leftrightarrow b+d}
 \and\isorule{\omega:a\leftrightarrow b\\\nu:c\leftrightarrow d}
            {\omega\otimes \nu:a\otimes c\leftrightarrow b\otimes d}
 \and\isorule{\beta:a+c\leftrightarrow b+c}
            {\mathsf{trace}_c\,\beta:a\leftrightarrow b}.
\end{mathpar}

\subsection{Dynamics}
\paragraph{Evaluating an expression.}
Let $\gamma\in\mathcal B(\Delta)$ assign basis values to the
variables in a linear context $\Delta$. The judgment
$\Sigma;\gamma\vdash e\Downarrow\psi$ evaluates a checked expression to a finite
output vector. Values instantiate their bindings and sums use the same assignment in every branch.
\[
 \frac{}{\Sigma;\gamma\vdash v\Downarrow\ket{v[\gamma]}}
 \qquad
 \frac{\Sigma;\gamma\vdash e_i\Downarrow\psi_i\ (i\in I)}
      {\Sigma;\gamma\vdash\sum_i\alpha_i e_i\Downarrow\sum_i\alpha_i\psi_i}.
\]
For a local call, the typing rule splits the input into the argument bindings
$\gamma_1$ and the bindings $\gamma_2$ retained by the continuation. For each
basis output $t$ of the call, the result pattern determines $\gamma_t$ uniquely.
\[
 \frac{\begin{gathered}
 \Sigma\vdash\omega\Downarrow U\qquad
 a_t=U_{t,q[\gamma_1]}\qquad p[\gamma_t]=t\\
 \Sigma;\gamma_2\uplus\gamma_t\vdash e\Downarrow\psi_t
       \qquad (t\in\mathcal B(b))
 \end{gathered}}
      {\Sigma;\gamma_1\uplus\gamma_2\vdash
        \mathsf{let}\ p=\omega q\ \mathsf{in}\ e\Downarrow\sum_t a_t\psi_t}.
\]
Closed expressions use the empty assignment, and closed applications apply
the matrix of the checked iso.
\[
 \frac{\Sigma;\varnothing\vdash e\Downarrow\psi}{\Sigma\vdash e\Downarrow\psi}
 \qquad
 \frac{\Sigma\vdash\omega\Downarrow U\qquad \Sigma\vdash t\Downarrow\psi}
      {\Sigma\vdash\omega t\Downarrow U\psi}.
\]
Write $E_e(s;\gamma)$ for the amplitude of output $s$ when we evaluate $e$ in environment $\gamma$. In a local application this gives

\[
E_{\mathsf{let}}(s;\gamma_1,\gamma_2) =\sum_{t\in\mathcal B(b)}
U_{t,q[\gamma_1]}\,E_e(s;\gamma_2,\gamma_t).
\]
The sum multiplies the continuation columns by the selected amplitudes of
$U$, carrying $\gamma_2$ through without measurement or normalization.

\paragraph{Elaboration and matrix evaluation.}
The matrix programs have grammar
\[
 \kappa::=[M]\mid\kappa;\kappa\mid\kappa\oplus\kappa
       \mid\kappa\otimes\kappa\mid\kappa^\dagger
       \mid\mathsf{trace}_c\,\kappa.
\]

For a checked table $\mathcal T$, let $M$ be its matrix. For a named body
$\omega_f$, let $\Sigma_f$ be its checked declaration prefix. Elaboration
then acts as follows.
\[
\begin{aligned}
 \mathcal E_\Sigma(\mathcal T)&=[M],&
 \mathcal E_\Sigma(f)&=\mathcal E_{\Sigma_f}(\omega_f),\\
 \mathcal E_\Sigma(\omega;\nu)&=\mathcal E_\Sigma(\omega);\mathcal
 E_\Sigma(\nu),&
 \mathcal E_\Sigma(\omega\oplus\nu)&=\mathcal
 E_\Sigma(\omega)\oplus\mathcal E_\Sigma(\nu),\\
 \mathcal E_\Sigma(\omega\otimes\nu)&=\mathcal
 E_\Sigma(\omega)\otimes\mathcal E_\Sigma(\nu),&
 \mathcal E_\Sigma(\omega^\dagger)&=\mathcal
 E_\Sigma(\omega)^\dagger,\\
 \mathcal
 E_\Sigma(\mathsf{trace}_c\,\omega)&=\mathsf{trace}_c\,\mathcal
 E_\Sigma(\omega).
\end{aligned}
\]
For example, $\code{trace guardRound}$ elaborates to $\mathsf{trace}_1[R_\theta]$.
For $\kappa\Downarrow M$ and $\lambda\Downarrow N$, evaluation of the typed
combinators gives
\[
\begin{aligned}
 [M]&\Downarrow M,&(\kappa;\lambda)&\Downarrow NM,\\
(\kappa\oplus\lambda)&\Downarrow M\oplus N,&
(\kappa\otimes\lambda)&\Downarrow M\otimes N,&
 \kappa^\dagger&\Downarrow M^\dagger.
\end{aligned}
\]
The feedback rule completes them:
\[
 \frac{\kappa\Downarrow U\quad
U=\left(\begin{smallmatrix}A&B\\C&D\end{smallmatrix}\right)
       \quad F:X\to Y\quad (I_Y-D)F=C}
      {\mathsf{trace}_c\,\kappa\Downarrow A+BF}.
\]
Theorem~\ref{thm:total} supplies a solution for the checked unitary body.
All solutions give the same $A+BF$ even when $I-D$ is singular, and
Proposition~\ref{prop:elim} computes it. Write $\Sigma\vdash\omega\Downarrow M$
when its elaboration evaluates to $M$.

\subsection{Denotation}
A table denotes the linear extension of its columns. Elaboration preserves
these columns by the value, sum and local-call calculations above. The
name case uses lookup. The combinator rules apply sequential matrices in execution
order and take the direct sum, tensor or adjoint as indicated.
Trace agrees with the exit sum~\eqref{eq:exits} by Theorem~\ref{thm:total}.
Equality on basis columns extends by linearity to inputs entangled with a
retained factor.

Control of an endo-iso $u$ is $I\oplus u$ under the distributive iso
for $(1+1)\otimes a$. Replacing $u$ by $e^{i\varphi}u$ leaves its channel unchanged but gives just
the second branch a phase. The channel alone therefore does not determine the controlled
gate, as in quantum alternation~\cite[\S~2]{BadescuPanangaden15}.

\subsection{Effect extensions}\label{app:effect-rules}
\paragraph{Syntax.}
Write $\omega$ for a reversible iso, $v$ for an isometry program and $h$
for a channel program. Their top-level applications form a separate syntactic class.
\[
\begin{aligned}
v&::=\mathsf{arr}\,\omega\mid\mathsf{lift}\,\omega\mid v\,;\,v\mid v\oplus v
                         \mid v\otimes v\mid \mathsf{count}_K\,\omega,\\
h&::=\mathsf{arr}\,v\mid\mathsf{hide}\,v\mid h\,;\,h\mid h\otimes h
                         \mid\mathsf{while}_c\,\omega,\\
p_{\rm top}&::=v\ \code{on}\ t\mid h\ \code{on}\ t.
\end{aligned}
\]
\paragraph{Statics.}
Isometries compose in sequence, by tensor and by direct sum.
\begin{mathpar}
 \isorule{v:a\rightarrowtail b\\w:b\rightarrowtail
 d}{v\,;\,w:a\rightarrowtail d}
 \and\isorule{v:a\rightarrowtail b\\w:c\rightarrowtail d}
                {v\otimes w:a\otimes c\rightarrowtail b\otimes d}
 \and\isorule{v:a\rightarrowtail b\\w:c\rightarrowtail d}
                {v\oplus w:a+c\rightarrowtail b+d}.
\end{mathpar}
Channels also compose in sequence and by tensor product.
\begin{mathpar}
 \isorule{h:a\rightsquigarrow b\\k:b\rightsquigarrow
 d}{h\,;\,k:a\rightsquigarrow d}
 \and\isorule{h:a\rightsquigarrow b\\k:c\rightsquigarrow d}
                {h\otimes k:a\otimes c\rightsquigarrow b\otimes d}.
\end{mathpar}
Composition is in execution order and each layer embeds its identity iso.
Allocation, hiding and the two loop constructs have the following rules.
\begin{mathpar}
 \isorule{\omega:a\leftrightarrow b}{\mathsf{arr}\,\omega:a\rightarrowtail b}
 \and\isorule{\omega:a+d\leftrightarrow
 b}{\mathsf{lift}\,\omega:a\rightarrowtail b}
 \and\isorule{\beta:a+c\leftrightarrow b+c\\K\geq1}
        {\mathsf{count}_K\,\beta:a\rightarrowtail[K]\otimes b}\\
 \isorule{v:a\rightarrowtail b}{\mathsf{arr}\,v:a\rightsquigarrow b}
 \and\isorule{v:a\rightarrowtail b\otimes g\\\mathcal B(g)\ne\varnothing}
        {\mathsf{hide}\,v:a\rightsquigarrow b}
 \and\isorule{\beta:a+c\leftrightarrow b+c}
        {\mathsf{while}_c\,\beta:a\rightsquigarrow b}.
\end{mathpar}
In a mixed sequence we read an iso at the isometry layer as $\mathsf{arr}\,\omega$
and at the channel layer as $\mathsf{arr}(\mathsf{arr}\,\omega)$.
Since $\mathsf{while}$ requires a reversible body, a compiled inner $\mathsf{trace}$
can supply it, whereas an inner $\mathsf{while}$ already has channel type.

Once the program is built, we can apply it to a closed term $t$. An isometry
returns a vector, and a channel returns an operator:
\[
 \frac{\Sigma\vdash t:a\qquad v:a\rightarrowtail b}
      {v\ \code{on}\ t:\operatorname{Vec}(b)}
 \qquad
 \frac{\Sigma\vdash t:a\qquad h:a\rightsquigarrow b}
      {h\ \code{on}\ t:\operatorname{Op}(b)} .
\]
\paragraph{Denotation.}
Here $\operatorname{Vec}(b)$ consists of the vectors in $\sem b$ and
$\operatorname{Op}(b)$ of the operators on that space. For $\Sigma\vdash t\Downarrow\psi$, the two applications are
$v$ \code{on} $t\Downarrow\sem v\,\psi$ and
$h$ \code{on} $t\Downarrow\sem h(\ket\psi\bra\psi)$.
When $\psi$ has unit norm, the channel returns a density matrix. The executable
checks this input condition to numerical tolerance.

Figure~\ref{fig:54-completions} shows which parts of these maps the caller sees.
An $\mathcal R[\mathsf{Unitary}]$ representative $U:X\oplus H\to X'$ acts on
$u$ by $U(u,0)$, so changing its action on the unused summand leaves the exposed
map unchanged. An $\mathcal L[\mathsf{Isometry}]$ representative $V:X\to X'\otimes G$
exposes $\rho\mapsto\tr_G(V\rho V^\dagger)$. Isometric relabelings of $G$
preserve this map and generate the equivalence on representatives~\cite[Eqs.~(3)--(4), Thm.~22]{HeunenKaarsgaard22Effects}.
\pic{54-completions}{Allocation exposes an input summand of a larger
reversible map. Hiding exposes one output factor of an isometry.
The unused input is zero, so the unitary $h:H'\to H$ preserves it. The isometry $h:G\to G'$ relabels the discarded output. Both preserve the exposed map. Here $\mathcal C=\mathsf{Unitary}$
in $\mathcal R[\mathcal C]$ and $\mathcal C=\mathsf{Isometry}$ in $\mathcal L[\mathcal
C]$.}{The two diagrams show the
heap and the garbage and the relations that identify
representatives.}
To allocate a counter at a chosen value, we first need a type with $K$ basis
values. Write $[0]=0$, $[1]=1$ and $[k+1]=1+[k]$ for $k\ge1$. The singleton
value is $*$. In a larger counter, zero is $\mathrm{left}\,*$ and $j+1$ is
$\mathrm{right}\,j$. The body of $\mathsf{count}_K$ supplies the return type
through its right summand. For $0\le j<K$, choose a permutation
$p_j:a+([K-1]\otimes a)\leftrightarrow[K]\otimes a$ that sends
$\mathrm{left}\,x$ to $\langle j,x\rangle$. Lifting $p_j$ then gives
$\mathsf{alloc}_j$. For the basis copier on
inhabited $b$, the heap $[|\mathcal B(b)|-1]\otimes b$ supplies the
$|\mathcal B(b)|^2-|\mathcal B(b)|$ inputs needed to complete the
diagonal injection to a permutation.

An embedded unitary acts by the same map. Embedding an isometry $V$
gives $\chan V(\rho)=V\rho V^\dagger$, where the matrix subscript distinguishes
conjugation from syntax elaboration in the environment $\Sigma$. To form $\mathsf{count}_K$, apply
$I_{[K]}\otimes\beta$ and distribute the counter over the two tags.
Apply $S_K$ on the returning tag alone. The blocks are now
$I\otimes A,I\otimes B,S_K\otimes C,S_K\otimes D$, so exit $k$
is $S_K^k\otimes x_k$. Closing $[K]\otimes c$ and preparing the
counter at zero gives~\eqref{eq:count}.

The formulas group outputs by counter value, so hiding the counter uses
the swap in Section~\ref{sec:effects} to move it to the right.
Executable \code{count K beta} returns $b\otimes[K]$. To keep the
counter first, follow it with \code{swap}. To hide it, follow it with
\code{discard}. On $b\otimes g$ the latter channel is
$(I_b\otimes\mathsf{discard}_g);\mathsf{unit}_\otimes$, where
$\mathsf{discard}_g:g\rightsquigarrow1$ traces out the whole register.

For the empty type, $\mathsf{discard}_0$ is obtained by hiding the
unit factor of the unique isometry $0\rightarrowtail1\otimes1$,
constructed by $\mathsf{lift}$ from $0+1\leftrightarrow1\otimes1$.
Its action is the unique linear map from $\operatorname{Op}(0)$ to $\operatorname{Op}(1)$. Set
$\mathsf{measure}_0$ to the embedded identity on $0$. These supply
the empty cases omitted from the inhabited-type formulas in the body.

For $\mathsf{while}$ we allocate a fresh bit at $0$ and apply the ordinary iso
\[
\begin{aligned}
 \omega_{\rm tag}=\{\quad
 \langle\mathsf{exit}\,x,0\rangle&\leftrightarrow\langle\mathsf
{exit}\,x,0\rangle,\\
 \langle\mathsf{exit}\,x,1\rangle&\leftrightarrow\langle\mathsf
{exit}\,x,1\rangle,\\
 \langle\mathsf{back}\,y,0\rangle&\leftrightarrow\langle\mathsf
{back}\,y,1\rangle,\\
 \langle\mathsf{back}\,y,1\rangle&\leftrightarrow\langle\mathsf
{back}\,y,0\rangle\quad\}
 \end{aligned}
: (b+c)\otimes\kw{Qubit}\leftrightarrow(b+c)\otimes\kw{Qubit}.
\]
These clauses just permute the basis. If we fix the fresh bit at $0$ we get the tag isometry $T$,
which on $v\in\sem b$ and $y\in\sem c$ acts by
\[
T(v,y)= (\iota_{\rm ext}v)\otimes\ket0+(\iota_{\rm ret}y)\otimes\ket1
.
\]
If we apply $T$ after $U$ and then trace out the copied bit, the cross terms between the exit tag
and the return tag are removed. This means that we can keep the exit block and feed back the return
block by the classical sum, and this is the operation that we call $\mathsf{while}$. Note that $T$
copies only the tag, so the two payload types are allowed to differ.

When $a=b=c$, let $\mathsf{factor}:a+a\leftrightarrow
a\otimes\kw{Qubit}$ and $\mathsf{dist}=\mathsf{factor}^\dagger$, and
put
$\widehat\beta=\mathsf{dist};\beta;\mathsf{factor}$.
Thus $F_g=\mathsf{factor};\sigma_{a,\kw{Qubit}}$ places the guard first, as does \code{uniti + uniti; factor} in the executable language.
Writing $E(\omega)=\mathsf{arr}(\mathsf{arr}\,\omega)$, with
$\sem{E(\omega)}=\chan{\sem\omega}$, the open call in Figure~\ref{fig:77-measured-sheet}(a), written with the payload first, is
\[
E(\mathsf{factor});E(\widehat\beta);
(I_a\otimes\mathsf{measure}_{\kw{Qubit}});E(\mathsf{dist}).
\]
The first $\mathsf{factor};\mathsf{dist}$ cancel, leaving the
original body followed by exposure, measurement and restoration of
its tag.

\paragraph{Soundness.}
The proof is by a joint induction on the length of the declaration prefix and the size of the source
subprogram, as in the static rules. For each basis input the matching clause gives us a column. At a
local call the induction hypothesis gives a unitary for its checked iso, and so by
Theorem~\ref{thm:total} any feedback that it encloses has a unique external output. The table
denotes a unitary because the admission rule requires that these columns form an orthonormal basis
of the output. Sequence, sum, tensor and dagger all preserve unitarity, and so does trace by
Theorem~\ref{thm:total}.

For $\mathsf{lift}$, the map that sends $u$ to $(u,0)$ preserves inner products, and so does the
unitary that follows it. We can use the same argument for $\mathsf{count}_K$, which sends $u$ to
$\ket0\otimes u$ before it applies the enlarged loop. When we embed an isometry we get a channel,
and if we trace out one output it is still a channel. For \kw{while}, each partial sum
in~\eqref{eq:meas} is completely positive, because each exit acts by $\rho\mapsto x_k\rho
x_k^\dagger$. In finite dimension the cone of such maps is closed, so the limit is completely
positive too. The limit also preserves the trace, since by $\sum_k x_k^\dagger x_k=I$ the exit
probabilities sum to one on every unit input.

With these cases we have shown that at each layer evaluation computes what the program denotes
there, which is a unitary, an isometry or a channel. A closed term $t:a$ denotes a vector in
$\mathbb C^{\mathcal B(a)}$, and its norm depends on its coefficients. In the other direction, the
columns of any finite unitary $V$ give the admitted clauses $s\leftrightarrow\sum_t V_{ts}t$, and
this includes the empty table.

\section{Convergence, probability and elimination}\label{app:total}
\begin{figure}[!htbp]\centering
\includegraphics
[width=.94\linewidth,alt={The labels A, B and C name basis sets rather than matrix blocks. Edge labels one, two and three count calls, starting at one. Two internal points form an inaccessible cycle.}]{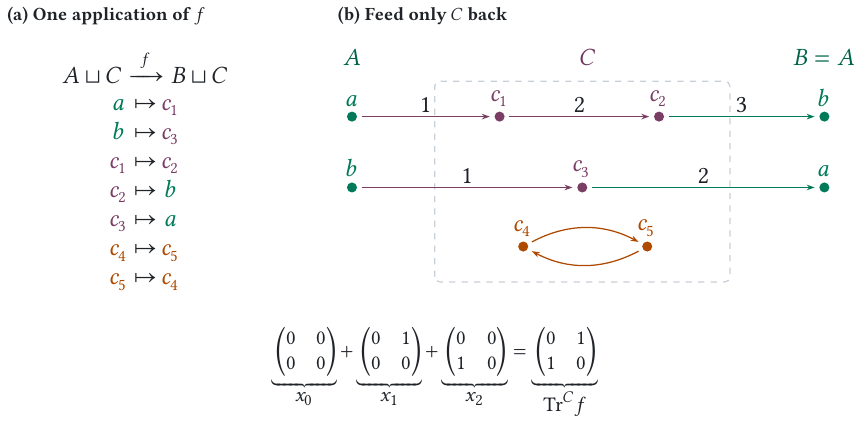}
\caption{A reversible loop on basis sets $A=\mathcal B(a)$, $B=\mathcal B(b)$ and $C=\mathcal B(c)$ has two external paths and an internal cycle. An edge numbered $k+1$ is the call after $k$ returns. The two nonzero exit maps have disjoint domains and their sum
is a swap.}\label{fig:48-paths-cycles}
\Description{The labels A, B and C name basis sets rather than matrix
blocks. Edge labels one, two and three count calls, starting at one.
Two internal points form an inaccessible cycle.}
\end{figure}

For a classical reversible body we can follow an external input through its permutation table. If
the path entered an internal cycle, then the first value that it reached there would have two
predecessors, which is not possible in a permutation. So the path can visit each return value at
most once, and it must exit within $|\mathcal B(c)|+1$ calls, as in reversible flowchart semantics~\cite[Prop.~3.10]{GluckKaarsgaard18Flowchart}~\cite[Prop.~5.3]{KaarsgaardRennela21JIRC}.
In Figure~\ref{fig:48-paths-cycles} the two external paths give a swap.
For a unitary body we use the split that \code{extraPort} illustrates in Section~\ref{sec:trace},
which lets us bound the weight that is left after each call.
\begin{proof}[Proof of Theorem~\ref{thm:total}]
\setlength{\parindent}{\appendixindent}
Suppose we start with $y$ on the return wire. Then the next call emits $By$ and sends $Dy$ back, and
after $j$ more returns the amplitude that can leave is $BD^jy$. So the states that never emit are
the ones in $Y_0=\bigcap_{j\ge0}\ker BD^j$, which is the unitary part of $D$ in the
Sz.-Nagy--Foia\c{s} decomposition~\cite[Thm.~3.3.7]{AndresMartinez22Thesis}.

For $y\in Y_0$ the whole output of $U$ is $(0,Dy)$, and $Dy$ is again in $Y_0$. Since $U$ preserves
the norm, $D$ is an isometry on $Y_0$, and because the dimension is finite it is also onto there. So
$U$ carries $0\oplus Y_0$ onto itself, and its restriction there is a unitary $D_0$ whose
eigenvectors span $Y_0$. In the other direction, if $Dv=\lambda v$ with $|\lambda|=1$, then
preservation of the norm gives $Bv=0$, and hence $BD^jv=0$ for every $j$. This shows that the two
descriptions of $Y_0$ are the same. On the orthogonal complement, $U$ restricts to the unitary $U_1$
that takes $X\oplus Y_1$ onto $X'\oplus Y_1$, where $Y_1=Y_0^\perp$. In particular the first return
$Cu$ lies in $Y_1$, and $D$ keeps every later return there.

\pic{52-chain}{The no-emission spaces stabilize within $\dim Y$
steps. Panel (b) is the four-state cycle
$0\mapsto1\mapsto2\mapsto3\mapsto0$, with external state $0$. Its
three-dimensional return block has $D\ket1=\ket2$, $D\ket2=\ket3$ and
$D\ket3=0$. In panel (c), $\|D_1\|=3/5$ and $m=2$, so
$q=\|D_1^2\|=9/25$. Squaring the norm bound gives the weight bound. Each pair of calls multiplies the weight by $q^2$, so the staircase $q^{2\lfloor n/m\rfloor}$ meets the exact weight $(9/25)^n$ at every even $n$.}{A descending chain
and a geometric bound on the live return weight.}

Next we want to see how quickly the amplitude leaves $Y_1$. Let $K_j$ be the space of states that
emit nothing for the first $j$ calls, so $K_0=Y$ and $K_{j+1}=\{y:By=0,\ Dy\in K_j\}$. Each of these
spaces lies inside the one before it. Also, if two successive spaces agree, then by the recurrence
we get the same space at every later call. Since there can be at most $m=\dim Y$ strict decreases,
we have $K_m=Y_0$ (Figure~\ref{fig:52-chain}).

We write $D_1=D|_{Y_1}$ and $B_1=B|_{Y_1}$. If $Y_1=0$, then $C=0$, so every delayed exit vanishes
and we can take $F=0$. Otherwise $\dim Y_1>0$, and hence $m>0$. A unit vector $y\in Y_1$ lies
outside $K_m$, so it must emit on at least one of its first $m$ calls. Since the norm is conserved
we get
\[
  1-\|D_1^m y\|^2=\sum_{j=0}^{m-1}\|BD^j y\|^2>0.
\]
The unit sphere is compact, and so even the largest remaining norm $q=\|D_1^m\|$ is less than one.
Now take $k=pm+r$ calls with $0\le r<m$. The first $p$ groups of $m$ calls leave norm at most $q^p$,
and the last $r$ calls cannot increase it, which means that $\|D_1^k\|$ is bounded by $q^p$.

By this bound the sum $F=\sum_{j\ge0}D_1^jC$ converges. Its first term is $C$ and the remaining
terms sum to $D_1F$, so $F=C+D_1F$. If we apply $B_1$, each return is sent to its exit, and these
delayed exits are absolutely summable, even with a polynomial weight in $j$. When we add the
immediate exit we get $L=A+BF$. Now suppose two solutions differ by $w$. If we subtract their wire
equations we get $Dw=w$, so on input $(0,w)$ the body outputs $(Bw,w)$. Here the returning component
already has the full norm of the input, so $Bw=0$, and the two solutions give the same external
output.

For the solution $Fu$, the body sends $(u,Fu)$ to $(Lu,Fu)$. If we cancel $\|Fu\|^2$ from the two
squared norms we get $\|Lu\|=\|u\|$. Because $U$ is unitary, the two external spaces have the same
finite dimension, and so $L$ is onto as well.

It remains to account for the probability. Let $T_j=C^\dagger D^{\dagger j}D^jC$, so that on a unit
input $u$ the number $\langle u,T_ju\rangle$ is the probability that is still inside after call
$j+1$. The first call gives $x_0^\dagger x_0=I-T_0$. On the later calls, the weight that leaves is
exactly the drop in the weight that is still inside, since
\[
x_{j+1}^\dagger x_{j+1} = C^\dagger D^{\dagger
j}\underbrace{B^\dagger B}_{I-D^\dagger D}D^j C = T_j-T_{j+1}.
\]
If we add these up through exit $k$ we get $\sum_{j=0}^k x_j^\dagger x_j=I_X-T_k$. By the decay that
we just proved, the residual term tends to zero. So the total exit probability is one, even for a
body that has infinitely many possible exits.
\end{proof}

Note that a state can stay inside forever without being fixed. For example, if $Dv=-v$ then every
call preserves its norm, and so $Bv=0$. It is only a nonzero state with $Dv=v$ that makes $I-D$
singular at phase one.
\subsection{Eliminating a return value}\label{app:elim}
When the self-entry is different from one, the single-port reduction is the same as the scattering
update~\cite[\S~4, Thm.~12]{GoughJames09Feedback}~\cite[App.~A, Eq.~(A1)]{Tezak12QHDL}.
\begin{proof}[Proof of Proposition~\ref{prop:elim}]
\setlength{\parindent}{\appendixindent}
We choose the returning basis value $q$ that we want to remove, and for this step we leave the other
return wires open. Let $Q=\C q$ and $Y_{\rm rest}=Y\cap Q^\perp$. Then the ports that are left open
form $E_{\rm in}=X\oplus Y_{\rm rest}$ and $E_{\rm out}=X'\oplus Y_{\rm rest}$, and in this order
the body has the matrix
\[
 \begin{pmatrix}M&b_q\\c_q&d_q\end{pmatrix},\qquad
 M:E_{\rm in}\to E_{\rm out},\quad b_q:Q\to E_{\rm out},\quad
 c_q:E_{\rm in}\to Q,\quad d_q=D_{qq}.
\]
On input $w=(u,y_{\rm rest})$, the other ports send the amplitude $c_qw=(Cu)_q+\sum_{r\ne
q}D_{qr}y_r$ to $q$. If $\lambda$ comes back on $q$ itself, then the same port receives a further
$d_q\lambda$. So to close this one wire we have to solve $\lambda=c_qw+d_q\lambda$, and the other
ports then receive $Mw+b_q\lambda$.

If $d_q\ne1$, then by substitution we get the new table $M+b_qc_q/(1-d_q)$, which is the Schur
complement of $d_q-1$ in the matrix with blocks $M,b_q,c_q,d_q-1$. Note that this division also
works when $d_q$ is a phase such as $-1$ or $i$. When $d_q=1$, that entry already accounts for the
whole squared norm of its row and of its column, so $c_q=b_q=0$. In this case the wire equation
reduces to $\lambda=\lambda$, and the other ports see $Mw$ whatever $\lambda$ we choose. In both
cases the new table is $\Tr^Q(U)$, and it is unitary by Theorem~\ref{thm:total}.

For \code{guardRound} there is only one returning value. Substituting
$M=d_q=3/5$, $b_q=-4/5$ and $c_q=4/5$ gives the single coefficient
$3/5-(4/5)^2/(1-3/5)=-1$ of the clause in Section~\ref{sec:eliminate}.
In \code{flipRound}, the updated table still contains \code{back 1},
whose new self-entry $9/25$ is the $d_q$ for the next step
(Figure~\ref{fig:42-elim-flip}).

By the substitution that we just made, a solution on all the wires restricts to a solution on the
remaining wires. In the other direction, if we have a solution on those wires we recover $\lambda$
by the same division when $d_q\ne1$, and when $d_q=1$ we can choose $\lambda=0$, since then $b_q=0$
and $c_q=0$. This means that each step preserves the external output. Each step also removes one
basis value, and it uses only field operations with a nonzero divisor. So in any order we need
$|\mathcal B(c)|$ steps, and we end with a table over the original field for the gate $L$. The same
argument still works after we put a phase on the return wire, because the modified body is again
unitary.
\end{proof}
\paragraph{Closed sums for the running rotation.}
In \code{guardRound}, $A=D=t=3/5$, $C=s=4/5$ and $B=-s$, so $x_0=t$
and $x_{k+1}=-s^2t^k$. After $n$ calls on unit input, let $r_n$ denote
the remaining return amplitude, $\ell_n$ the sum emitted, and $p_n$ the measured
weight emitted. Summing the two geometric series gives
\[
\begin{aligned}
r_n&=st^{n-1},\\
 \ell_n&=t-s^2\sum_{j=0}^{n-2}t^j
=-1+(1+t)t^{n-1},\\ p_n&=t^2+s^4\sum_{j=0}^{n-2}t^{2j}
=1-s^2t^{2(n-1)}.
\end{aligned}
\]
Call $n$ includes $n-1$ trips (Section~\ref{sec:light}), so the sums are
empty for $n=1$. In Table~\ref{tab:rounds}, interference makes $|\ell_n|^2$
fall and rise, while $p_n$ only adds nonnegative probabilities.
\begin{table}[!htbp]\centering
\caption{\code{guardRound} on $\ket*$. Coherent feedback adds
exits, while guard measurement adds their squared magnitudes. A
record keeps exit $x_{n-1}$ with label $n-1$. Only $p_n$ is a
halting probability. Decimal entries are rounded to four
places.}\label{tab:rounds}
\small
\begin{tabular}{c r r r r r}
\toprule
 & \multicolumn{2}{c}{one call}
 & \multicolumn{2}{c}{coherent feedback}
 & guard measured\\
\cmidrule(lr){2-3}\cmidrule(lr){4-5}\cmidrule(l){6-6}
call $n$ & \shortstack{emitted\\$x_{n-1}$}
 & \shortstack{still returning\\$r_n$}
 & \shortstack{sum emitted\\$\ell_n$}
 & \shortstack{squared length\\$|\ell_n|^2$}
 & \shortstack{halted so far\\$p_n$}\\
\midrule
1 & $\textcolor{flipout}{\tfrac35}$
  & $\textcolor{flipback}{\tfrac45}$ & $\tfrac35$ & $0.3600$
  & $\textcolor{accentwarm}{0.3600}$\\[3pt]
2 & $\textcolor{flipout}{-\tfrac{16}{25}}$
  & $\textcolor{flipback}{\tfrac{12}{25}}$ & $-\tfrac1{25}$ &
  $0.0016$
  & $\textcolor{accentwarm}{0.7696}$\\[3pt]
3 & $\textcolor{flipout}{-\tfrac{48}{125}}$
  & $\textcolor{flipback}{\tfrac{36}{125}}$ & $-\tfrac{53}{125}$ &
  $0.1798$
  & $\textcolor{accentwarm}{0.9171}$\\[3pt]
4 & $\textcolor{flipout}{-\tfrac{144}{625}}$
  & $\textcolor{flipback}{\tfrac{108}{625}}$ & $-\tfrac{409}{625}$ &
  $0.4282$
  & $\textcolor{accentwarm}{0.9701}$\\[3pt]
5 & $\textcolor{flipout}{-\tfrac{432}{3125}}$
  & $\textcolor{flipback}{\tfrac{324}{3125}}$ & $-\tfrac{2477}{3125}$
  & $0.6283$
  & $\textcolor{accentwarm}{0.9893}$\\[3pt]
$n\to\infty$ & $0$ & $0$ & $-1$ & $1$ & $1$\\
\bottomrule
\end{tabular}
\end{table}
\paragraph{A table and an unknown gate.}
For a scalar rotation with cosine $-1\le t<1$, the trace is
$t-(1-t^2)/(1-t)=-1$. At the identity rotation it is $+1$.
So with a bypass and a final Hadamard, the probability of reading $1$ jumps from one to zero at the
identity. Now consider a fixed circuit that uses finitely many calls to the supplied gate. Each of
its amplitudes is a finite sum of products of gate entries, and so its probability varies
continuously with the rotation angle. If the circuit gives probability $p$ at the identity, then its
error there is $p$, and its error on nearby rotations tends to $1-p$.
The worst-case error is therefore at least $\max(p,1-p)\ge1/2$.
Given the clause table, elimination can test $t=1$ exactly~\cite[Remark~B.1]{FairbanksSelinger25Traces}.
Section~\ref{sec:light} follows the light from its first trip around an empty ring.

\section{Records, measurement and phase}\label{app:readings}
On a return, the bit flip in \code{count 2 guardRound} becomes the cyclic
successor $S_K$ for a $K$-state counter. Distributivity
$d_K:[K]\otimes(a+c)\leftrightarrow([K]\otimes a)+([K]\otimes c)$ and its
output counterpart $d'_K$ give the body of Figure~\ref{fig:76-finite-counter-sheet}.
\[
 \beta_K=d_K^{-1}\,;\,(I_{[K]}\otimes\beta)\,;\,d'_K
             \,;\,(I_{[K]\otimes b}\oplus(S_K\otimes I_c)).
\]
The upper row of its matrix sends amplitude out with the current label.
The lower row applies $S_K$ before sending amplitude back.
\[
 W_K=\sem{\beta_K}=\begin{pmatrix}I_K\otimes A&I_K\otimes B\\
                 S_K\otimes C&S_K\otimes D\end{pmatrix}.
 \qquad R_K u=(\Tr^{\C^K\otimes Y}W_K)(\ket0\otimes u).
\]

When both ports carry one type $P$ with $\sem P=X=X'=Y$, the sheet diagram
draws the guard and data on one sheet. The change of coordinates
$F_g=\mathsf{factor};\sigma_{P,\mathsf{Qubit}}:P+P\leftrightarrow
\kw{Qubit}\otimes P$ puts the guard first, giving
$\widehat U_g=\sem{F_g}U\sem{F_g}^{-1}$. With a counter,
$F_{K,g}=d_K^{-1};(I_{[K]}\otimes F_g)$ puts counter, guard and data
in that order. Its inverse restores the two ports.

On the first call the input is $(\ket0\otimes u,0)$, which has a prepared counter and no returning
amplitude, and the outputs are $\ket0\otimes Au$ and $\ket{1\bmod K}\otimes Cu$. In
Figure~\ref{fig:observe-circuit} we show how the same outgoing guard can control either a count or a
fresh record.
\begin{programfigure}
\begin{minipage}[t]{.48\linewidth}\centering
{\small\sffamily Keep the count modulo $K$}\par\medskip
\begin{tikzpicture}[kme circuit]
\draw[kme wire,->] (0,.78) node[left]{$g$} -- (3.0,.78);
\draw[kme wire,->] (0,0) node[left]{$q$} -- (3.0,0);
\draw[kme wire,->] (0,1.45) node[left]{$j$} -- (3.0,1.45);
\node[kme gate,minimum height=11mm] at (.86,.39) {$\widehat U_g$};
\draw[kme wire] (2.2,.78) -- (2.2,1.45);
\node[kme dot] at (2.2,.78) {};
\node[kme gate] at (2.2,1.45) {$S_K$};
\end{tikzpicture}\par\smallskip
{\small $S_K\ket j=\ket{j+1\bmod K}$.}
\end{minipage}\hfill
\begin{minipage}[t]{.48\linewidth}\centering
{\small\sffamily Measure only the guard tag}\par\medskip
\begin{tikzpicture}[kme circuit]
\draw[kme wire,->] (0,.78) node[left]{$g$} -- (3.0,.78);
\draw[kme wire,->] (0,0) node[left]{$q$} -- (3.0,0);
\draw[kme wire] (0,1.45) node[left]{$\ket0$} -- (2.63,1.45);
\node[kme gate,minimum height=11mm] at (.86,.39) {$\widehat U_g$};
\draw[kme wire] (2.10,.78) -- (2.10,1.45);
\node[kme dot] at (2.10,.78) {};
\node[kme gate] at (2.10,1.45) {$\mathsf X$};
\draw[kme wire] (2.64,1.33) -- (2.64,1.57) (2.71,1.36) -- (2.71,1.54)
(2.78,1.40) -- (2.78,1.50);
\end{tikzpicture}\par\smallskip
{\small Discard the fresh bit after this call.}
\end{minipage}
\caption{One call to the same body $U$, followed by an operation
controlled on the outgoing guard $g=1$. A filled dot denotes a
coherent control. The left circuit carries $j$ into the next round.
In the right circuit the discarded bit distinguishes the tags without
distinguishing states of the payload $q$. }\label{fig:observe-circuit}
\Description{The guard controls either the cyclic successor on a
persistent counter or a bit flip on a fresh bit that is then
discarded.}
\end{programfigure}

\paragraph{From a finite counter to the exact count.}
We give each return count its own basis state in $H_{\rm rec}=\ell^2(\N)$. If we write the counter
first, then $Ru=\sum_k\ket k\otimes x_ku$, and its squared norm is $\sum_k\|x_ku\|^2=\|u\|^2$. For
\code{guardRound} on $\ket*$ the data factor is always $\ket*$, and the count state is $\xi_{\rm
rot}=t\ket0-s^2\sum_{k\ge1}t^{k-1}\ket k$, where $t=3/5$ and $s=4/5$. In Section~\ref{sec:agreement}
we factor out $L\ket*=-\ket*$, and so the count vector there is $-\xi_{\rm rot}$. In the bypass
experiment we instead factor out $\ket1$ on the rotating path, so there the count state is $\xi_{\rm
rot}$.

In \code{bypassRound} the bypass exits at once, so $R\ket0=\ket0\otimes\ket0$, whereas
$R\ket1=\xi_{\rm rot}\otimes\ket1$. Only the rotating arm has a nonzero count amplitude at $\ket1$,
and so $R\ket+$ is entangled. Now take a counter with $K$ states. Since all positive multiples of
$K$ reach the label zero, the amplitude of the rotating arm at that label is
$g_0=t-s^2t^{K-1}/(1-t^K)$. The bypass keeps $\ket0$, which means that $g_0$ is the overlap of the
two unit count states. At output $1$ the final Hadamard gives half of their difference. Its squared norm is $(2-2g_0)/4=(1-g_0)/2$.
For $t=3/5$ this gives one at $K=1$ and $1/2$ at $K=2$. Since $g_0<t$ and $g_0\to t$, it approaches the measured value $(1-t)/2=1/5$ from above.

Projecting the counter onto $K^{-1/2}\sum_{j<K}\ket j$ gives
$K^{-1/2}\sum_k x_ku=Lu/\sqrt K$, with probability $1/K$ on a unit input.
For a known body, reversing the enlarged loop instead restores $\ket0\otimes u$
before applying $L$ (Section~\ref{sec:effects}).

Embed the $K$ counter labels as the first $K$ basis states by
$J_K:\C^K\to H_{\rm rec}$. The finite and exact records agree term by
term until a label wraps. Their difference is bounded by the remaining exits.
\[
 \|(J_K\otimes I)R_K-R\|
 \ \leq\ \sum_{k\ge K}\big\|\ket{k\bmod K}-\ket k\big\|\,\|x_k\|
 \ \leq\ \sqrt2\sum_{k\ge K}\|x_k\| .
\]
For $k\ge K$ the two labels are orthogonal unit vectors, at distance
$\sqrt2$. Theorem~\ref{thm:total} gives absolute convergence, so this tail tends to zero.

Square summability alone gives no such control over folding. For example, take a record with
amplitude $1/\sqrt n$ at each of $0,K,\ldots,(n-1)K$. It has norm one, but when we fold it modulo
$K$ all $n$ amplitudes are added at zero and we get $\sqrt n\ket0$. If we sum at phase one we also
get $\sqrt n$. Since $n$ can be as large as we like, neither operation is bounded on the whole
record space $\ell^2$.

The exact count can also be written as a sequence of guard outcomes. In
Ying's free coin histories, $k$ returns followed by an exit give the word
$J\ket k=\ket{1^k0}$ in the $(k+1)$-coin sector~\cite[Eq.~(34)]{Ying14QuantumRecursion}.
These words are orthonormal, so $J$ identifies the exact register isometrically
with their closed span. For matched exit maps, $(J\otimes I)Ru$ and $Ru$ give
the same data when we discard the record. This comparison concerns completed
histories. Ying's principal-system semantics also specifies an initial coin
state and uses the symmetric semantics~\cite[Def.~9]{Ying14QuantumRecursion}.
Assolini and Di Pierro keep a qubit from each test. Their unitary approximations
can fail to converge while a branch keeps running, although the output on
completed branches converges for each input~\cite[\S~4.1, Thm.~5.9]{AssoliniDiPierro25Loops}.

A clock can also keep the count. One tick of delay per return puts
$x_0u,x_1u,\ldots$ in consecutive, orthogonal output slots~\cite[\S~3.4]{AndresMartinez22Thesis}.
At a common observation time, a shared sequence of post-halt ancilla states
can likewise distinguish halt times. Branch-dependent sequences can let those
histories interfere again~\cite{LindenPopescu98Halting}. To have an exact record, the labels must still be orthogonal at the time when they are observed. In
the ring, a short pulse separates the exits in time, whereas steady light at one frequency brings
all of them to the same mode (Appendix~\ref{sec:ring}).

\paragraph{What remains after hiding the count.}
For an input of the form $\ket u\bra v$, tracing the exact record
over its orthonormal basis leaves $\sum_k x_k\ket u\bra v
x_k^\dagger$. Such operators span the input matrix algebra,
giving~\eqref{eq:meas}. For \code{bypassRound}, all delayed exits are
multiples of $P=\ket1\bra1$. Their squared coefficients sum to
$s^4/(1-t^2)=s^2$. Thus $u\mapsto\ket0\otimes Au+\ket1\otimes sPu$
gives the same measured channel when we hide the bit. The bit labels two Kraus operators, $A$ on an immediate exit and $sP$ on all delayed exits together.

For a finite counter put $G_j=\sum_{k\equiv
j\pmod K}x_k$. Discarding that counter instead gives
$\sum_{j<K}G_j\rho G_j^\dagger$. As a result, unequal counts
congruent modulo $K$ still interfere. At the $K$th roots of unity, $z^k$ depends only on $k\bmod K$,
so averaging against $\bar z^{\,j}$ selects the entire residue class $j$. Averaging over
the whole circle selects a single count. The exit series converges absolutely, so we may average it term by term to obtain
\[
G_j=\frac1K\sum_{z^K=1}\bar z^{\,j}\Theta(z),\qquad
x_k=\frac1{2\pi}\int_0^{2\pi}
e^{-ik\varphi}\Theta(e^{i\varphi})\,d\varphi .
\]
At phase one the exits add to $L$. Averaging
$\Theta(z)\rho\Theta(z)^\dagger$ over the circle cancels every term with
unequal counts, giving~\eqref{eq:haar} by absolute convergence. Over the
$K$th roots, a pair of exits $k,j$ instead acquires the factor
$K^{-1}\sum_{z^K=1}z^{k-j}$. It is one if $k\equiv j\pmod K$ and zero
otherwise, so the average is $\sum_{r<K}G_r\rho G_r^\dagger$, the
data channel of the hidden $K$-counter.
If $D^n=0$, only counts $0,\ldots,n$ can occur, so $n+1$ equally spaced
phases give the measured loop exactly.

We can recover the measured channel by closing the return block of a single
measured call, as in Figure~\ref{fig:trace-comparison}. Let
$\theta(\rho,\sigma)=\operatorname{diag}(\rho,\sigma)$ insert the
two operator blocks and let $\varphi$ extract the diagonal output
blocks. Then $\Phi_U=\varphi\circ\chan U\circ\theta$ is the branching
map of Section~\ref{sec:effects}~\cite[Def.~3.3.18]{AndresMartinez22Thesis}.
In $\mathsf{CPTR}$, the category of finite-dimensional $C^*$-algebras and
completely positive trace-nonincreasing maps, the classical-sum trace
$\Tr^{\operatorname{End}(Y)}_{\rm cl}(\Phi_U)$ sends $\rho$ to
$\sum_k x_k\rho x_k^\dagger$~\cite[\S~5.1, Eq.~(1)]{Selinger04QPL}~\cite[Thm.~3.2.11, Prop.~3.2.17]{AndresMartinez22Thesis}.

It is the extraction of the diagonal blocks after each call that removes
coherence between exit and return. Embedding the unitary in finite
isometries and tracing there still gives the coherent loop~\cite[Cor.~3.3.16]{AndresMartinez22Thesis}.

\paragraph{Relation to monitored first returns.}
The published test-first loop measures before applying
$U$~\cite[\S~3]{YingFeng10QuantumLoop}. To obtain our body-first
convention when $X'=X$, apply $U$ once before entering it. Let
$\iota_Xu=(u,0)$ and $P=\iota_X\iota_X^\dagger$. For $n\ge1$, the
exit map on call $n$ is
$\iota_X^\dagger U((I-P)U)^{n-1}\iota_X=x_{n-1}:X\to X$. Thus the
monitored-return count includes the initial call and is one more than
our number of returns~\cite[\S~2]{Bourgain14Subspace}.

To see where the least fixed point comes in, let us look at the state $\sigma$ just before the test.
The exit contributes $P\sigma P$. If there is a return, then the next call prepares $V\sigma
V^\dagger$ for another test, where $V=U(I-P)$. Thus Ying's unfolding sends a map $G$ to
$\sigma\mapsto P\sigma P+G(V\sigma V^\dagger)$~\cite[arXiv v1, Prop.~5.1(6), Cor.~5.1]{Ying11Hoare}.

Starting from zero, $n$ unfoldings give the first $n$ exits,
$\sum_{j=0}^{n-1}PV^j\sigma(V^j)^\dagger P$. For positive $\sigma$
each new exit adds a positive operator. Since $V^\dagger V=I-P$,
their total trace is $\tr\sigma-\tr(V^n\sigma(V^n)^\dagger)$.
So the partial sums are increasing and their trace is bounded, and in finite dimension this means
that they converge. If we pass to the limit in the recurrence we get a solution. It is the least
solution, because any positive solution is above the initial zero and, since each unfolding
preserves the order, it is also above every partial sum. Starting with
$U\iota_X\rho\iota_X^\dagger U^\dagger$ and reading the external
block gives $\sum_k x_k\rho x_k^\dagger=\meas(\rho)$. In quantum Hoare logic the output trace accounts for termination~\cite{Ying11Hoare}. In our case $\sum_k x_k^\dagger x_k=I$ gives termination with probability one, and
Theorem~\ref{thm:axis} then answers the further question of which data the loop returns.
\section{Agreement and replacement}\label{app:axis}
\begin{proof}[Proof of Theorem~\ref{thm:axis}]
\setlength{\parindent}{\appendixindent}
Suppose that the measured loop and the coherent loop give the same channel. On a unit input $u$ the
coherent loop returns $Lu$, so if we test for any unit vector $w$ orthogonal to $Lu$ the probability
is zero. On the measured loop the same test gives $\sum_k|\langle w,x_ku\rangle|^2$. This sum can
vanish only if each of its terms vanishes, and therefore every $x_ku$ lies along $Lu$.

So far the multiplier could still depend on the input. To rule this out we fix an exit $k$ and put
$V=L^\dagger x_k$, so that $Vu$ lies along $u$ for every $u$. In particular we have $Ve_i=\lambda_i
e_i$ on each basis vector, and on $e_i+e_j$ we get
\[
 V(e_i+e_j)=\lambda_i e_i+\lambda_j e_j
           =\lambda_{ij}(e_i+e_j).
\]
If we compare the two coordinates we get $\lambda_i=\lambda_j$. So $V=b_k I$ and $x_k=b_kL$, with
one scalar $b_k$ for the whole input space. In dimension one there is just one coefficient to begin
with.

We can now say what stays in the count register, using the two ways in which we sum the exits. Since
$\sum_k x_k=L\ne0$, absolute convergence gives $\sum_k b_k=1$. Since $\sum_k x_k^\dagger x_k=I$, we
also have $\sum_k|b_k|^2=1$. The exact counter therefore returns a unit vector $\xi=\sum_k b_k\ket
k$, the same for every input, and $Ru=\xi\otimes Lu$. In the other direction, if the record has such
a factor and we discard it we get $\chan L$, and from the $k$th coordinate we recover $x_k=\langle
k|\xi\rangle L$ for every exit.

What is left is to decide this condition by looking at finitely many exits. The immediate exit is
$x_0=A$. For $m=\dim Y>0$, the next $m$ exits are $BC,BDC,\ldots,BD^{m-1}C$. By Cayley--Hamilton,
$D^m$ is a linear combination of $I,D,\ldots,D^{m-1}$, and if we multiply by $D$ we get the same
recurrence for all the higher powers. So every later exit lies in the span of those $m$ delayed
exits. When $m=0$, the immediate exit is the only one that can be nonzero.

So the span of $x_0,\ldots,x_m$ contains every exit, and since it is finite-dimensional it also
contains their sum $L$. On a nonzero input space $L$ is nonzero. So if this span has dimension at
most one, it has to be the line through $L$, and then every $x_k$ is a multiple of $L$. In the other
direction, multiples of $L$ pass the finite test.
\end{proof}
The dense cost in Section~\ref{sec:agreement} follows by forming $BW$ and updating $W$ to $DW$ for each of the $m$ delayed exits.

We can also compute the measured channel directly. Restrict $B,D$ to the
emitting space $Y_1$ as in Appendix~\ref{app:total}, and write
$\chan T(\rho)=T\rho T^\dagger$. On return density matrices the next call
acts by $\chan{D_1}$. Its powers decay, so summing the delayed exits gives
\[
 \meas=\chan A+\chan{B_1}(I-\chan{D_1})^{-1}\chan C .
\]
Comparing this with $\chan L$ on matrix units is a second finite test.
The rational comparison solves the full system
$(I-\chan D)S=\chan C$ on all matrix units by row reduction, sets free
coordinates to zero and checks the residual. A solution exists by the decaying
series on $Y_1$. Any difference $T$ between solutions satisfies
$T(\rho)=D^jT(\rho)(D^\dagger)^j$ for every $j$. Only its $Y_0$-to-$Y_0$
block survives as $j$ grows, and $B$ kills that block. Thus
$\chan A+\chan B\,S$ is independent of the free coordinates. The solve uses
$O(m^6+m^4n^2)$ field operations before forming its $n^2$-by-$n^2$ output.

For the span test we only need the first nonzero exit $P$ and its scalar multiples. Its
normalization also stays in the coefficient field $\mathbb F$. To see this, note that the entries of
$U^\dagger=U^{-1}$ lie in $\mathbb F$, and so the conjugates of the entries of $P$ lie in $\mathbb
F$ as well. This means that the squared column norm $q=(P^\dagger P)_{11}$ belongs to $\mathbb F$.

Suppose we have two loops, each with its own exact count. If we forget both records, we get the
composition of their measured channels. If instead they share one exact count, then the exits with
the same total are added before we forget it, and so we apply the formula to the combined body of
Section~\ref{sec:family}. To decide whether sharing changes the data, we compare these two channels
on matrix units.

We can see from the bypass why the test for proportionality has to be exact. As $t$ approaches one
from below, $x_1=-(1-t^2)\ket1\bra1$ tends to zero. But the delayed terms sum to
$-(1-t^2)/(1-t)=-(1+t)$ on that branch, so the coherent caller still reads $1$ with certainty,
whereas if we measure the guard we get $1$ with probability $(1-t)/2$, which tends to zero. So if we
rounded $x_1$ to a zero multiple of $x_0$, we would accept a change that the caller can almost
certainly detect.

\paragraph{Channel contexts.}
Fix the hole type $a\rightsquigarrow b$ and abbreviate it by
$\mathcal H$ to the left of a context judgment. For fixed closed
channels $h,h_j$, the contexts are generated by
\[
\begin{aligned}
 \mathcal C&::=[-]\mid h;\mathcal C\mid\mathcal C;h
     \mid h\otimes\mathcal C\mid\mathcal C\otimes h\\
 &\quad\mid\mathsf{case}\bigl(\Psi_i;\mathcal C,
(\Psi_j;h_j)_{j\ne i}\bigr).
\end{aligned}
\]
The rules for the hole, sequence and tensor are
\begin{mathpar}
 \isorule{}{\mathcal H\vdash[-]:a\rightsquigarrow b}
 \and\isorule{h:e\rightsquigarrow c\\\mathcal H\vdash\mathcal
 C:c\rightsquigarrow d}
       {\mathcal H\vdash h;\mathcal C:e\rightsquigarrow d}
 \and\isorule{\mathcal H\vdash\mathcal C:c\rightsquigarrow
 d\\h:d\rightsquigarrow e}
       {\mathcal H\vdash\mathcal C;h:c\rightsquigarrow e}\\
 \isorule{h:e\rightsquigarrow f\\\mathcal H\vdash\mathcal
 C:c\rightsquigarrow d}
       {\mathcal H\vdash h\otimes\mathcal C:e\otimes
       c\rightsquigarrow f\otimes d}
 \and\isorule{\mathcal H\vdash\mathcal C:c\rightsquigarrow
 d\\h:e\rightsquigarrow f}
       {\mathcal H\vdash\mathcal C\otimes h:c\otimes
       e\rightsquigarrow d\otimes f}.
\end{mathpar}
For a finite instrument $(\Psi_j:c\to c_j)_{j\in J}$, meaning
$\Psi_j:\operatorname{End}(\sem c)\to\operatorname{End}(\sem{c_j})$,
the maps are completely positive and their output traces sum to the
input trace. If we place each output in its own summand of $\bigoplus_j\sem{c_j}$, we get an instrument with a
common output space, and its case rule is
\[
 \frac{i\in J\quad\mathcal H\vdash\mathcal C:c_i\rightsquigarrow
 d\quad
h_j:c_j\rightsquigarrow d\ (j\ne i)}
      {\mathcal H\vdash\mathsf{case}\bigl(\Psi_i;\mathcal C,
(\Psi_j;h_j)_{j\ne i}\bigr):c\rightsquigarrow d}.
\]
When we plug $h$ into the hole, sequencing is interpreted by the composition of channels and tensor
by their tensor product. The case
denotes
$\sem{\mathcal C[h]}\circ\Psi_i+\sum_{j\ne i}\sem{h_j}\circ\Psi_j$.
So exactly one syntactic occurrence depends on the hole, and each branch continuation has the
channel type that the rules state. If we want to retain the outcome, we let branch $j$ embed its
output in the $j$th summand of a common tagged output. A caller that has finitely many occurrences
can replace them one at a time, because when we fix the others we are left with one of the
single-hole contexts above. Note that the hole accepts a channel, and so coherent control of a
chosen implementing iso is outside this grammar.

\begin{proof}[Proof of Corollary~\ref{cor:replace}]
\setlength{\parindent}{\appendixindent}
If we discard the exact count, every term with two different labels is removed, and what is left is
$\sum_k x_k\rho x_k^\dagger=\meas(\rho)$. With a finite counter, the exits whose counts agree modulo
$K$ carry the same label. Under the agreement condition each of them contributes $b_kLu$, so we can
factor out the common data vector and get $R_Ku=\xi_K\otimes Lu$, where $\xi_K=\sum_k b_k\ket{k\bmod
K}$. For any unit input $u$, both $R_Ku$ and $Lu$ have norm one, and therefore so does $\xi_K$. If
we discard it we get $\chan L$. Finally, if $X=0$ then $X'=0$, and there is only one channel to
compare.

Equal channels still agree when the caller keeps a finite reference, because the elementary tensor
operators span the joint matrix algebra. They also agree after we compose them with a fixed channel
or with a discard. In a case expression we can substitute equal channels on the unnormalized state
of each outcome, and then add the outputs if the caller forgets the outcome. So by induction on the
context, both loops give the same observations.

For the converse we have to exhibit tests that are available to the caller. On either space we can
prepare the basis states and also, for each pair $r,s$, the states $(3\ket r+4\ket s)/5$ and $(3\ket
r+4i\ket s)/5$. Their projectors together with the basis projectors span the matrix algebra, because
the two superpositions supply the real and the imaginary off-diagonal parts. So if the channels
differ, one of these inputs gives different outputs. If the outputs differ on the diagonal, a basis
measurement detects it. If the diagonals agree, then projecting onto one of the two superpositions
detects a nonzero real or imaginary part. Each of these preparations and tests needs only a basis
state or a basis measurement and a two-level unitary over $\mathbb Q(i)$. The finite-counter converse follows from the residue-span
calculation under \hyperref[app:counter-size]{How large a counter suffices} below.
\end{proof}

In Section~\ref{sec:agreement} we claim that replacement beside an identity bypass is safe exactly
when every external input exits at once. To see why, suppose the bypass carries a nonzero space $Z$.
Then the first exit is $I_Z\oplus A$, whereas each later exit $0\oplus x_k$ vanishes on $Z$. The
only scalar multiple of the first exit that vanishes on $Z$ is zero, and so the exits can span a
line only if every delayed exit vanishes. In that case exit completeness gives $A^\dagger A=I$, and
then $A^\dagger A+C^\dagger C=I$ forces $C=0$. In the other direction, when $C=0$ no external input
reaches the return wire, even if the body has an isolated return port.

If a caller acts only on the data, it gets the same result whether it discards the count before that
action or after it. To see this, let $H$ hold the count and let $\tau$ be its joint state with the
data. For each Kraus operator $T$ of a branch on the data,
$\tr_H((I_H\otimes T)\tau(I_H\otimes T)^\dagger)=T(\tr_H\tau)T^\dagger$.
Summing over the branch's Kraus operators gives the same unnormalized output,
and hence the same branch probability, in either order.

\paragraph{Checking compiled tables.}
For each real rational body below we compare both orders of elimination with a direct
solution of the wire equations. All three give the same gate. Independently, we solve the
measured channel equations on matrix units and compare that channel with the gate's
channel. Its answer agrees with the finite exit test in every row of
Table~\ref{tab:compiled-cases}. Write $R=\left(\begin{smallmatrix}t&-s\\s&t\end{smallmatrix}\right)$
with $t=3/5$, $s=4/5$. The reflection is $\left(\begin{smallmatrix}t&s\\s&-t\end{smallmatrix}\right)$.
The mixed isolated return is $(1\oplus R)(R\oplus1)(1\oplus R)^\mathsf T$:
it mixes the live and trapped return coordinates of \code{extraPort} after ordering the live one first.
The last two families have body $R\otimes H$. For the dense reflection,
$H=I_8-\mathbf1\mathbf1^\mathsf T/4$ with $\mathbf1=(1,\ldots,1)^\mathsf T$,
so $x_0=tH$ and $x_1=-s^2I$ are independent. For the independent rotations,
$H=I_{16}$ and all exits are scalar multiples of $I_{16}$.
\par\smallskip\noindent\begin{minipage}{\linewidth}\centering
\captionsetup{type=table,hypcap=false}\caption{Agreement on rational clause tables. Each dimension counts basis values.}\label{tab:compiled-cases}
$\begin{array}{lrrl@{\qquad}lrrl}
\text{body}&\dim X&\dim Y&\text{agree?}&\text{body}&\dim X&\dim Y&\text{agree?}\\
\code{guardRound}&1&1&\text{yes}&\code{twoSections}&1&2&\text{yes}\\
\code{bypassRound}&2&1&\text{no}&\code{mixed isolated return}&1&2&\text{yes}\\
\code{flipRound}&2&2&\text{no}&\code{dense reflection}&8&8&\text{no}\\
\code{flipOnExit}&2&2&\text{yes}&\code{independent rotations}&16&16&\text{yes}\\
\code{reflection}&1&1&\text{yes}
\end{array}$
\end{minipage}\par

\paragraph{What a reset changes.}\label{app:retry}
The circuit in Figure~9 of Paetznick and Svore starts the ancilla at zero. On success, which is
outcome zero, it applies $V_3=(I+2iZ)/\sqrt5$, and this happens with probability $5/8$. A failure
leaves the data unchanged, so if we prepare zero again we repeat the same
attempt~\cite[Fig.~9]{PaetznickSvore14RUS}. If we instead feed the failed guard straight back, we
get a different program. In the circuit matrix, $A$ is proportional to $V_3$ and $C=\gamma I$ with
$|\gamma|^2=3/8$. The controlled signs and the final $Z$ on the data preserve each data basis value
$d$, so for each $d$ we are left with a two-dimensional ancilla matrix $U_d$. Its five Hadamards
contribute $-1$ to the determinant, and the three $T$ gates and one $T^\dagger$ contribute $i$. The two controlled signs have product determinant one, as does the final
data phase $(-1)^dI_2$, so $\det U_d=-i$ for both values. The unitary cofactor
identity $(U_d)_{12}=-\det(U_d)\overline{(U_d)_{21}}$ now gives $B=i\,\bar\gamma I$. So the immediate exit $A$ and the next exit $BC=(3i/8)I$ already span two directions.

\paragraph{How large a counter suffices.}\label{app:counter-size}
For $K>d=\dim Y_1$, if we group the exits by their count modulo $K$ their span stays the same. If $d=0$ there is only the immediate exit. Otherwise $D_1^k\to0$, so $I-D_1^K$ has a geometric-series inverse.
Put $h_j=B_1D_1^j(I-D_1^K)^{-1}C$. When we expand the inverse, the delayed exits that are $K$ apart are grouped together, so
$G_r=h_{r-1}$ for $1\le r<K$, whereas $G_0=A+h_{K-1}$ also contains the immediate exit.

Only $G_0$ mixes a delayed group with $A$. Since $K-1\ge d$, the first
$d$ groups $h_0,\ldots,h_{d-1}$ occur alone as $G_1,\ldots,G_d$.
Cayley--Hamilton for $D_1$ puts every later $h_j$ in their span.
Subtracting successive groups recovers each delayed exit, $x_{j+1}=h_j-h_{j+K}$,
and subtracting $h_{K-1}$ from $G_0$ recovers $A$. Conversely each $G_r$ is a convergent
sum in the finite-dimensional span of the exits. Hiding the counter uses the $G_r$ as
Kraus operators. If their channel equals $\chan L$, the orthogonality argument
of Theorem~\ref{thm:axis} gives $G_r\in\C L$ for each $r$, so every exit is on the
same line. This proves the finite-counter converse.

\paragraph{Why a clock of size $m$ can miss a difference.}
The output interface matters. If a caller reads the count, even a
fixed count independent of the data is an observable output.
Conversely, a finite clock may hide a failure of agreement. For $m>0$, use the
permutation that fixes \code{exit 0} and cycles through
$\kw{exit}\,1\mapsto\kw{back}\,q_1\mapsto\cdots\mapsto
\kw{back}\,q_m\mapsto\kw{exit}\,1$, with $m$ distinct return
values $q_1,\ldots,q_m$.
Its only nonzero exits are $x_0=\ket0\bra0$ and $x_m=\ket1\bra1$. The
$m$-clock assigns label $0$ to both exits. Ignoring it preserves
$\ket+=(\ket0+\ket1)/\sqrt2$, whereas a measurement on every return
dephases $\ket+$ in that basis. Checking just this clock would accept
the replacement incorrectly. Every returning basis value eventually exits, so here
$d=m$: the bound $K>d$ is sharp.

\section{The derivative and its average}\label{app:deriv}
For \code{guardRound}, the first returns at the phase gate are $s,stz,st^2z^2$,
so $F_z=s/(1-tz)$ with $s=4/5$ and $t=3/5$. In general Theorem~\ref{thm:total}
puts $C(X)$ in the emitting space $Y_1$, where powers of $D_1$ decay geometrically.
Thus $F_z=\sum_{k\ge0}z^kD_1^k C=(I-zD_1)^{-1}C$ even when $I-zD$ is singular.

\par\begin{figure}[!htbp]\centering
\begin{minipage}{.39\linewidth}\centering
\includegraphics[alt={The phase-marked return loop. Each return adds a factor z.}]{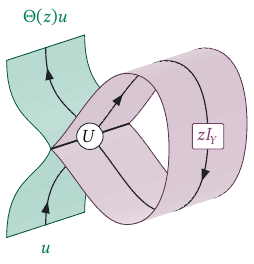}
\end{minipage}\hfill
\begin{minipage}{.58\linewidth}\centering
\begin{tikzpicture}[x=1.55cm,y=.59cm,every node/.style={inner
sep=1pt,font=\small}]
 \foreach \k in {0,1,2}{
  \node[anchor=east] at (-.53,-\k) {$k=\k$};
  \node at (\k,.87) {$j=\k$};
  \fill[accentwarm!13] (\k-.48,-\k-.46) rectangle (\k+.48,-\k+.46);
  \node[text=accentwarm] at (\k,-\k) {$T_{\k\k}$};
 }
 \node at (1,0) {$z^{-1}T_{01}$}; \node at (2,0) {$z^{-2}T_{02}$};
 \node at (0,-1) {$zT_{10}$}; \node at (2,-1) {$z^{-1}T_{12}$};
 \node at (0,-2) {$z^2T_{20}$}; \node at (1,-2) {$zT_{21}$};
 \draw[hairline] (-.5,.49) rectangle (2.5,-2.49);
\end{tikzpicture}\par
\(T_{kj}=x_k\rho x_j^\dagger\)
\[
 \begin{aligned}
 \Theta_{\rm rot}(z)&=\frac{t-z}{1-tz},\\
 \Theta_{\rm bypass}(z)&=\operatorname{diag}(1,\Theta_{\rm rot}(z)).
 \end{aligned}
\]
\end{minipage}
\[
 \Theta(z)=\sum_{k\ge0}z^kx_k
=A+zB_1(I-zD_1)^{-1}C,\qquad L=\Theta(1).
\]
\caption{Each return at left adds a factor $z$. At right, averaging
$z^{k-j}T_{kj}$ over the circle keeps exactly the diagonal $k=j$.
The two responses below the grid are those of \code{guardRound} and \code{bypassRound}.}\label{fig:75-phased-sheet}\label
{fig:phase-grid}
\Description{The phase-marked return loop stands beside the matrix of
cross terms between exit counts. Its diagonal survives phase
averaging, giving the measured channel.}
\end{figure}\par

\begin{proof}[Proof of Theorem~\ref{thm:deriv}]
\setlength{\parindent}{\appendixindent}
We use the same body at two return phases. On $Y_1$ the wire equation
is $F_z=C+zD_1F_z$, so a call takes $(u,zF_z u)$ to
$(\Theta(z)u,F_z u)$. Comparing this call with one on $(v,wF_wv)$ at phase $w$, we can
equate the input and output inner products because $U_1$ is unitary.
With the inner product linear in its second argument, this gives
\[
 \langle v,u\rangle+\bar w z\langle F_wv,F_zu\rangle
 =\langle\Theta(w)v,\Theta(z)u\rangle+\langle F_wv,F_zu\rangle .
\]
Collecting the two occurrences of the returning inner product gives
$I-\Theta(w)^\dagger\Theta(z)=(1-\bar w z)F_w^\dagger F_z$.
On the open unit disk this is the transfer identity for the characteristic
function of the unitary colligation~\cite{Brodskii78}
~\cite[Eq.~(4.10)]{BehrndtHassiSnoo09Colligations}.

The decay in Theorem~\ref{thm:total} makes $F_z$ and $\Theta(z)$
analytic on a disk extending beyond the unit circle. Fix $|w|=1$
and differentiate the identity in $z$. At $z=w$ the factor
$1-\bar w z$ vanishes, taking the term with $F'_z$ with it. This leaves
$\Theta(w)^\dagger\Theta'(w)=\bar w F_w^\dagger F_w$.
Since $dw/d\varphi=iw$, this gives $Q(w)=F_w^\dagger F_w$.

To average this weight over phase, expand $F_z=\sum_{j\ge0}z^jD_1^jC$.
In $F_z^\dagger F_z$ the term indexed by $j,k$ has phase $z^{k-j}$.
Integration around the circle keeps only terms with $j=k$, just as it
does for the channel in Figure~\ref{fig:phase-grid}. The geometric bound permits termwise
integration, so the average is $\sum_j T_j$, where
$T_j=(D_1^jC)^\dagger D_1^jC$ is the weight still returning after call $j+1$.

An exit after $k$ returns contributes to the returning weight on $k$ calls.
Weighting $x_{j+1}^\dagger x_{j+1}=T_j-T_{j+1}$ by $j+1$ and summing through
$j=p-1$ gives $\sum_{k\le p} k x_k^\dagger x_k=\sum_{j<p}T_j-pT_p$.
Geometric decay sends $pT_p$ to zero, so the phase average $\sum_j T_j$
equals $N$. On a unit input, its expectation gives the mean number of returns.

Taking traces gives $\tr N=\sum_j\tr T_j$. Writing $T_j=(D_1^j C)^\dagger(D_1^j C)$, we can move the first factor
to the end under the trace. The product now acts on $Y_1$, where the return row gives $CC^\dagger=I-D_1D_1^\dagger$.
Substituting this difference cancels consecutive terms:
\[
 \sum_{j=0}^{p-1} D_1^j CC^\dagger D_1^{\dagger j}
 = I_{Y_1}-D_1^pD_1^{\dagger p}\ \longrightarrow I_{Y_1}.
\]
Taking the trace gives $\tr N=\dim Y_1$. When $Y_1=0$, $F_z=0$,
so all three quantities vanish.
\end{proof}

For monitored first returns, identify the external output unitarily with
the input $X$. An exit after $k$ returns takes $k+1$ calls, so counting
calls multiplies $\Theta(z)$ by one more $z$. The relative phase derivative
of $z\Theta(z)$ is therefore $I+Q(z)$. For a single monitored state,
Gr\"unbaum et al. express its mean first return time as the winding of the
first-arrival amplitude~\cite[\S~4, proof of Thm.~2]{Grunbaum13Recurrence}. The mean number of calls is
$1+\langle u,Nu\rangle$~\cite[\S~3, Eq.~(8)]{Bourgain14Subspace}.

Bourgain et al.\ state their dimension formula in terms of the smallest
reducing subspace containing $X$~\cite[Thm.~3.2, Eq.~(9)]{Bourgain14Subspace}.
In our notation its orthogonal complement is exactly $0\oplus Y_0$.
Indeed, a vector in that complement stays orthogonal to $X$ under every
power of $U$, so it is internal and never emits. Conversely, $0\oplus Y_0$
reduces $U$ by Theorem~\ref{thm:total} and is orthogonal to $X$.

The subspace in their formula is therefore $X\oplus Y_1$. Summing the
quadratic form of $I+N$ over an orthonormal basis of $X$ gives $\dim X$
times its uniform unit-sphere average, so the mean call counts sum to
$\dim X+\dim Y_1$. Removing the initial call for each basis input gives
$\tr N=\dim Y_1$.

\paragraph{Phase invariance and agreement.}
On a nonempty external type, the phase family also characterizes
agreement. If $x_k=b_kL$ for every exit, then
$\Theta(z)=f(z)L$ with $f(z)=\sum_k b_kz^k$. For $|z|=1$ the marked
body is unitary, so its trace $\Theta(z)$ preserves the norm of any
unit input. The same is true of $L$, and so $|f(z)|=1$. This scalar phase cancels in the data channel. In the
other direction, suppose those channels are all equal. Then they are equal to $\chan L$, because
$\Theta(1)=L$. By~\eqref{eq:haar} their average is $\meas$, and so $\meas=\chan L$. This means that
agreement holds exactly when changing the return phase leaves the data channel unchanged.

\setcounter{topnumber}{6}
\setcounter{bottomnumber}{5}
\setcounter{totalnumber}{8}
\renewcommand{\floatpagefraction}{.88}
\renewcommand{\textfraction}{.05}
\section{Clause programs and their observations}\label{app:programs}
\paragraph{Two scalar loops in sequence.}
To write the two copies of \code{guardRound} from
Section~\ref{sec:family} as one body, we give each return wire its
own basis value. The open matrix acts on $\mathbb C\oplus(\mathbb C\oplus\mathbb C)$. Both wires receive
the same phase $z$, so the response in sequence is $f(z)^2$, where
$f(z)=(t-z)/(1-tz)$, $t=3/5$ and $s=4/5$. To read its columns, let $u$ enter
the first rotation and $y_1,y_2$ enter the two return ports. The first
rotation sends $tu-sy_1$ into the second. The external output is therefore
$t(tu-sy_1)-sy_2$, and the two return outputs are $su+ty_1$ and
$s(tu-sy_1)+ty_2$. If we read off the coefficients of $u,y_1,y_2$ in turn we get the three clauses.
\par\noindent\begin{minipage}{\linewidth}
\begin{lstlisting}
round twoSections : Unit + Qubit = {
  exit unit <-> [9/25 . exit unit + 4/5 . back 0 + 12/25 . back 1];
  back 0 <-> [-12/25 . exit unit + 3/5 . back 0 + -16/25 . back 1];
  back 1 <-> [-4/5 . exit unit + 3/5 . back 1]
}

trace twoSections on unit
\end{lstlisting}
\end{minipage}\par
When there is no added phase the two sign changes cancel, so the program returns $\ket*$ with
amplitude $f(1)^2=(-1)^2=1$. If we change the phase to $-1$, the sign of every odd exit is reversed,
and yet the amplitude is still $f(-1)^2=1^2=1$. This is possible only if the odd exits sum to zero
and the even exits sum to one, which means that a counter of period two reads $0$ with certainty.

\textit{Shared and separate counts.} If we measure each loop on its own, we can reveal a distinction
that the total alone misses. For example, let the first body send $\ket0$ straight through and delay
$\ket1$ by one return, and let the second body do the reverse, with unit amplitude on each path. On
input $\ket+$, separate counters leave the joint state
$(\ket{0,1}\otimes\ket0+\ket{1,0}\otimes\ket1)/\sqrt2$. Here the two records are orthogonal, so when
we trace them out we are left with $I/2$. A shared counter, on the other hand, carries $\ket1$ on
both paths, and we get $\ket1\otimes\ket+$. So in the combined body the only nonzero exit map is
$x_1=I$, and measuring its outer tag also preserves $\ket+$.

\subsection{A flip on every call}\label{app:flip}
In \code{flipRound}, each call rotates the guard by $R_\theta$ and also flips the data qubit. So
both clauses call \code{X} before they form their two outputs.
\par\noindent\begin{minipage}{\linewidth}
\begin{lstlisting}
X :: Qubit <-> Qubit
X = { 0 <-> 1; 1 <-> 0 }

round flipRound : Qubit + Qubit = {
  exit x <-> let y = X x in [ 3/5 . exit y + 4/5 . back y];
  back x <-> let y = X x in [-4/5 . exit y + 3/5 . back y]
}
\end{lstlisting}
\end{minipage}\par
We write $\ket{gd}$ with the guard $g$ first ($0$ for \kw{exit}, $1$ for \kw{back}). On \code{exit
0}, the first clause binds $x=0$ and the call to \code{X} gives $y=1$. Of its two outputs, only
$(4/5)\ket{11}$ reaches the second call. This time it is the \kw{back} clause that flips the data to
$0$, and the part that leaves has amplitude $(4/5)(-4/5)=-16/25$. The part that returns is
$(12/25)\ket{10}$, so a third call emits $-(48/125)\ket{01}$ and sends $(36/125)\ket{11}$ back.
With the guard first, the open matrix is $R_\theta\otimes\mathsf X$.

{\renewcommand{\picdir}{.}\setkeys{Gin}{width=.97\linewidth}\pic
{05-flip-walk}{On input $\ket0$,
the left panel adds one exit amplitude per call, starting with call one.
The bars at right give the exit probabilities by number of returns,
starting at zero for the first call. Panel (c) shows how much probability is still inside after each call.}{The amplitude path approaches minus the
input. The probability bars are nonnegative and the remaining weight
decreases at every round.}}

\paragraph{The exit maps of \code{flipRound}.}
Put $t=3/5$ and $s=4/5$. The two clauses of \code{flipRound} give
$A=t\mathsf X$, $C=s\mathsf X$ on entry and $B=-s\mathsf X$,
$D=t\mathsf X$ on return. Hence $x_0=t\mathsf X$ and $x_1=BC=-s^2 I$.
Note that the data flips twice before that second exit. In general we have $x_{k+1}=-s^2t^k\mathsf
X^{k+2}$, and if we group the terms with equal data gates we get two ordinary geometric series,
\[
 \underbrace{t-s^2t\sum_{j\ge0}t^{2j}}_{\text{coefficient of }\mathsf
 X}=0,
 \qquad
 \underbrace{-s^2\sum_{j\ge0}t^{2j}}_{\text{coefficient of }I}=-1,
 \qquad s^2=1-t^2 .
\]
So the whole coherent loop returns $-u$, and in particular it can never return data $1$ on input
$0$. With an exact count the exits that
return $0$ on this input have odd counts, with amplitudes
$-s^2,-s^2t^2,\ldots$. Their squared magnitudes sum to
$s^4/(1-t^4)=8/17$. The complementary probability $9/17$ goes to $1$.
These are the two observations in Figure~\ref{fig:05-flip-walk}.
If we keep only the parity, then the even counts carry the same label, and by the first geometric
sum their amplitudes cancel. The odd counts carry the other label, and they add up to $-1$. Under
measurement, the exits at different counts contribute separately, which gives the probabilities
above.

In Figure~\ref{fig:42-elim-flip}, eliminating \code{back 0} leaves
a self-loop of amplitude $9/25$ on \code{back 1}. Input $0$ sends $4/5$
there, so successive returns sum to $(4/5)/(1-9/25)=5/4$.
It contributes $(-4/5)(5/4)=-1$ to output $0$ and
$(-12/25)(5/4)=-3/5$ to output $1$, canceling the immediate $3/5$.
Interchanging the bits gives the second column of $-I$.

\paragraph{Kickback with a returned ancilla.}\label{app:kickback}
In \code{flipRound} the payload changes on every call. We now give the
payload two qubits and arrange for the closed loop to flip the data
while returning the ancilla. On each call we rotate the guard by
$\pi/4$ and apply the same gate $M$ to the payload. Write $c=1/\sqrt2$.
The immediate exit is $cM$, the first delayed exit is $-c^2M^2$, and
each further return adds a factor $cM$. Since $2c^2=1$, their sum is
$f(M)=cM-c^2M^2(I-cM)^{-1}=M(cI-M)(I-cM)^{-1}$.

Let $J=\mathsf X$, $G=HJ$ and $\Pi_\pm=(I\pm J)/2$. We choose $M=G\otimes\Pi_++JG\otimes\Pi_-$ so that the data control the ancilla in the $J$ basis. We change that basis
with $H$, apply $G$ or $JG$ to the ancilla according to the resulting data bit,
then undo the basis change.

Since $G\ket0=\ket-$ and $G\ket1=\ket+$, expanding $\Pi_\pm=(I\pm J)/2$ gives $M=\ket+\bra1\otimes I+\ket-\bra0\otimes J$. On the two payload bits this reads
\[
M\ket{0,d}=\frac{\ket{0,1-d}-\ket{1,1-d}}{\sqrt2},\qquad
M\ket{1,d}=\frac{\ket{0,d}+\ket{1,d}}{\sqrt2}.
\]
The data bit flips in the first case and stays in the second.
Each nonzero coefficient of $M$ is $\pm1/\sqrt2$, and the guard
contributes another $1/\sqrt2$, leaving only coefficients $\pm1/2$.
The listing can therefore use exact rational coefficients.
\begin{lstlisting}
round kickbackExact : (Qubit x Qubit) + (Qubit x Qubit) = {
  exit <0, 0> <-> [1/2 . exit <0, 1> + -1/2 . exit <1, 1>
                + 1/2 . back <0, 1> + -1/2 . back <1, 1>];
  exit <0, 1> <-> [1/2 . exit <0, 0> + -1/2 . exit <1, 0>
                + 1/2 . back <0, 0> + -1/2 . back <1, 0>];
  exit <1, 0> <-> [1/2 . exit <0, 0> + 1/2 . exit <1, 0>
                + 1/2 . back <0, 0> + 1/2 . back <1, 0>];
  exit <1, 1> <-> [1/2 . exit <0, 1> + 1/2 . exit <1, 1>
                + 1/2 . back <0, 1> + 1/2 . back <1, 1>];
  back <0, 0> <-> [-1/2 . exit <0, 1> + 1/2 . exit <1, 1>
                + 1/2 . back <0, 1> + -1/2 . back <1, 1>];
  back <0, 1> <-> [-1/2 . exit <0, 0> + 1/2 . exit <1, 0>
                + 1/2 . back <0, 0> + -1/2 . back <1, 0>];
  back <1, 0> <-> [-1/2 . exit <0, 0> + -1/2 . exit <1, 0>
                + 1/2 . back <0, 0> + 1/2 . back <1, 0>];
  back <1, 1> <-> [-1/2 . exit <0, 1> + -1/2 . exit <1, 1>
                + 1/2 . back <0, 1> + 1/2 . back <1, 1>]
}

trace kickbackExact on 3/5 . <0, 0> + 4/5 . <1, 1>
\end{lstlisting}

To see which qubit receives the sign, look at $f(M)$ in each sector.
For $M=G$, the identity $G^2=2cG-I$ gives $G(cI-G)=I-cG$.
The numerator cancels the denominator, so $f(G)=I$.
For $M=JG$, we have $(JG)^2=I$, so the numerator is now
$cJG-I=-(I-cJG)$ and $f(JG)=-I$. Both denominators are invertible
since $c<1$ and both gates are unitary. Since the ancilla comes back in either sector, the relative sign
acts on the data, giving
$I\otimes(\Pi_+-\Pi_-)=I\otimes J$ on every joint input.

The input is entangled between ancilla and data. Its output is
$3\ket{0,1}/5+4\ket{1,0}/5$, exactly the result of applying $J$ to
the second component. The same identity on arbitrary joint inputs
follows from the two-sector calculation above.

\section{Reading the feedback diagrams}\label{app:diagrams}
Read sheets from bottom to top. A summand occupies a surface, its tensor
factors run along the depth, and the seam $U$ acts on both surfaces even
where one hides the other~\cite[Defs.~16, 18--20, 22]{ComfortDelpeuchHedges20Sheets}.
Bending the return surface closes the summand $Y$ of $X\oplus Y$. Hiding a
register instead takes the partial trace over its tensor factor.

The finite trace satisfies the trace laws even for a body with a trapped
return~\cite[Cor.~3.3.16]{AndresMartinez22Thesis}~\cite[Thms.~7--8]{Bartha14QuantumTuringAutomata}.
The measured loop in Appendix~\ref{app:readings} has a least fixed
point. For the coherent loop, deriving a fixed-point operator from
the trace by the cartesian construction would require a diagonal~\cite[Thm.~3.1]{Hasegawa97}.
For direct sum, $u\mapsto(u,u)$ doubles the squared norm of every
nonzero $u$, so it cannot be a unitary in our language.

Figure~\ref{fig:sheet-laws} shows two ways to use the trace laws: close two
return ports together, or close one beside a bypass. In each equation we
regroup the summands to put the return ports last.
\begin{programfigure}
\begin{minipage}[c]{.47\linewidth}\centering
\includegraphics[height=33mm,alt={Two returning sheets share one body.}]{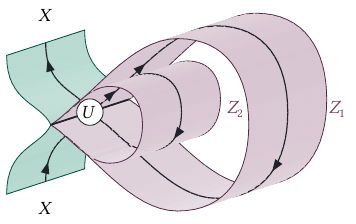}\par
$\Tr^{Z_1}(\Tr^{Z_2}U)=\Tr^{Z_1\oplus Z_2}U$
\end{minipage}\hfill
\begin{minipage}[c]{.47\linewidth}\centering
\includegraphics[height=33mm,alt={A separate sheet passes beside the closed body.}]{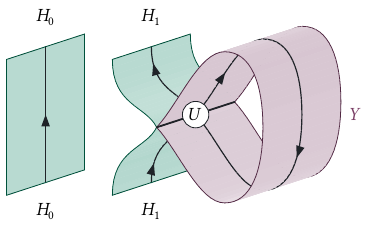}\par
$I\oplus\Tr^YU=\Tr^Y(I\oplus U)$
\end{minipage}
\caption{At left, closing $Z_2$ and then $Z_1$ gives the same gate as closing
$Z_1\oplus Z_2$ together. At right, the external space is $H_0\oplus H_1$:
$H_0$ passes straight through and $U$ acts on $H_1\oplus Y$, with $Y$ fed back.}\label{fig:sheet-laws}
\Description{Two returning sheets share one body at left. A separate
sheet passes beside the closed body at right.}
\end{programfigure}

The right sheet gives the block form used for \code{bypassRound}.
The bypass contributes only to the immediate exit, whose block is
$I\oplus x_0$. Each later exit is $0\oplus x_k$, so their sum is
$I\oplus L$. On the left, closing the two ports in either order solves
both wire equations, as in Proposition~\ref{prop:elim}.

\subsection{The backward wire in the Int construction}

To type a backward wire, $\Int$ pairs a forward type $P^+$ with $P^-$.
A map from $P$ to $Q$ takes $P^+$ from the left and $Q^-$ from the
right, giving the underlying unitary $P^+\oplus Q^-\to Q^+\oplus P^-$ in
Figure~\ref{fig:61-int-pieces}.
\pic{61-int-pieces}{Objects in the compact completion have forward
and backward components. Cups and caps bend a port within that
completion.}{A typed list of the embedding, negative port, cap and
cup.}

\pic{44-scatterers}{Composition closes the middle ports. Between two
perfect mirrors, a round trip returns the light unchanged and never
reaches an outer port.}{Two scatterers connected in both directions
and two mirrors with a trapped interior.}

In Figure~\ref{fig:44-scatterers}, order both inputs and outputs rightward
port first. Then $f$ sends $b^+=f_{11}a^++f_{12}b^-$ to $g$, which returns
$b^-=g_{21}b^++g_{22}c^-$. Substituting gives
\[
 b^+=\underbrace{f_{11}a^++f_{12}g_{22}c^-}_{\text{from outside}}
       +\underbrace{f_{12}g_{21}b^+}_{\mathclap{\text{one trip past the cut}}}.
\]
This is the wire equation of Section~\ref{sec:trace}, with $y=b^+$
and $D=f_{12}g_{21}$. Once we solve it, $f$ and $g$ give the external
outputs $a^-$ and $c^+$. When $I-D$ is invertible this elimination
gives the scattering matrix of the pair, the Redheffer star
product~\cite[Figs.~10--11]{Gough14Transport}.
\pic{43-backward-wire}{Both diagrams close $Y$ in $U:X\oplus Y\to
X\oplus Y$. The cap takes the return onto the backward wire $(0,Y)$
and the cup brings it to the input. Each entry in the lower row gives that slice's underlying unitary before composition in $\Int(\mathcal C)$.}{A feedback loop and its image
with a cup and cap.}

The fully faithful embedding $N(X)=(X,0)$ gives $X$ no backward port.
Bending $Y$ around $N(U)$ identifies its returning output $Cu+Dy$ with
its returning input $y$. Thus the compact closed trace in
Figure~\ref{fig:43-backward-wire} gives $N(L)$ by Theorem~\ref{thm:total}~\cite{JSV96}~\cite
[Thms.~5.15--5.16]{MalherbeScottSelinger12Partial}.

In the sum of $P$ and $Q$, the forward ports occur in the order
$P^+\oplus Q^+$ and the backward ports in the reverse order $Q^-\oplus P^-$.
To close the $Y$ wire, we use the counit to bend the forward port $(Y,0)$ onto its dual $(0,Y)$, and
the unit to bend it forward again. Both bends carry $Y$ unchanged, and so when we compose them with
$N(U)$ the ports are joined by the original trace.
With $\eta_{NY}:(0,0)\to(-Y)\oplus N(Y)$ and
$\varepsilon_{NY}:N(Y)\oplus(-Y)\to(0,0)$, the four maps compose as follows
\[
N(\Tr^YU)=(I_{NX'}\oplus\varepsilon_{NY}) (N(U)\oplus
I_{-Y})(I_{NX}\oplus\sigma_{-Y,NY}) (I_{NX}\oplus\eta_{NY}).
\]
Figure~\ref{fig:43-backward-wire}(b) draws the case $X'=X$. We read its four regions from left to right. First the cup opens the two ports, and then the swap
puts them in the order that $N(U)\oplus I_{-Y}$ expects. In each direction $Y$ moves past the zero
space, so the underlying swap is just $I_{Y\oplus Y}$, or $I_{X\oplus Y\oplus Y}$ if we include the
external wire. Finally the cap joins the ports. Note that both bends belong to the compact
completion.

\section{A ring realization of the same exits}\label{sec:ring}
In Figure~\ref{fig:ring-model}, light stays in its waveguide with
amplitude $t=3/5$ and crosses to the other waveguide with amplitude
$is=4i/5$~\cite[Eq.~(1)]{HeebnerBoyd99Ring}. The light field extends a little beyond each guide, and this is why the fields overlap across the
narrow gap~\cite{Alsing17RingLoss}. The light that crosses into the ring from $u$ keeps its
direction of travel. It leaves the gap as $d$ and comes around again as $y$, and the part of it that
crosses back joins the direct light on its way to $v$.

We can see where the $i$ comes from by checking the columns, just as we
did for \code{guardRound}. With through amplitude $t=3/5$ and the same
crossing amplitude $x$ in both directions, the columns are $(t,x)$ and
$(x,t)$. Their inner product $t(x+\bar x)$ must vanish, so $x$ is
purely imaginary. Here we choose $x=is$. This coupler is the rotation from \code{guardRound} in
a different basis on the return wire,
$(1\oplus i)R_\theta(1\oplus(-i))$. To leave after one trip, light crosses into the ring with amplitude
$is$ and crosses back with amplitude $is$. Each further trip adds a
factor $t$ for staying in the ring at the coupler. The exit after
$k+1$ trips thus has coefficient $(is)t^k(is)=-s^2t^k$. Hence the coupler and the rotation have the
same exit on every round and the same response
$\Theta_{\rm ring}(z)=(t-z)/(1-tz)$ at round-trip phase $z$.
In code, \code{(a :+ b)} denotes $a+bi$. Chaining the scaling dots multiplies the coefficients, giving $i\,s$ below.
\par\noindent\begin{minipage}{\linewidth}
\begin{lstlisting}
round ringCoupler : Unit + Unit = {
  exit unit <-> [3/5 . exit unit + (0 :+ 1) . 4/5 . back unit];
  back unit <-> [(0 :+ 1) . 4/5 . exit unit + 3/5 . back unit]
}

trace ringCoupler on unit
\end{lstlisting}
\end{minipage}\par
With no added phase the ring returns $-\ket*$. If instead a trip preserves only a fraction
$a$ of the field amplitude, each return carries $az$ and the response is
$(t-az)/(1-taz)$~\cite[Eq.~(6)]{Alsing17RingLoss}. At $z=1$ its difference from $-1$ is
$(1+t)(1-a)/(1-ta)$. Thus even small losses matter near $t=1$. When $a=t<1$, the direct
and returning fields cancel exactly.

Suppose a finite body has the same attenuation $a$ on every return. Then we can set $z=w=a$ in the
inner-product identity of Appendix~\ref{app:deriv}, and on unit input $u$ we get
$1-\|\Theta(a)u\|^2=(1-a^2)\|F_a u\|^2$. So the circulating weight also measures how sensitive the
loop is to a small loss. For $a=1-\epsilon$ the output loses $2\epsilon\langle
u,Q(1)u\rangle+O(\epsilon^2)$ of its intensity at zero return phase. Similarly, for a fixed body and
a small common phase error $\delta$, the amplitude changes to first order by $i\delta LQ(1)$,
because the complex derivative at $z=1$ is $\Theta'(1)=LQ(1)$.

If we want to read the two right panels of Figure~\ref{fig:22-pulses} from this program, we also
have to say when each exit reaches the straight guide. We write $u(T)$ for the incident field, where
time is measured relative to the direct path. The copy that makes $k$ trips arrives $k\tau_0$ later,
and it has the amplitude of exit $k$. So the field at the marked port is
\[
 v(T)=t\,u(T)-s^2\sum_{k\ge1}t^{k-1}u(T-k\tau_0).
\]
Raymer and McKinstrie give this train of delayed copies, with the opposite overall output
sign~\cite[Eqs.~(30)--(33)]{RaymerMcKinstrie13Cavity}. If the pulse ends before the first return,
the delayed copies arrive separately. Now take a steady wave that completes a whole number of cycles
in time $\tau_0$. If we shift it by any multiple of $\tau_0$ we get back $u(T)$, so the delayed
copies all add, and their coefficients sum to $-s^2/(1-t)=-8/5$. Together with the direct $3/5$ this
gives the sign that the program returns~\cite[Eqs.~(6)--(7)]{Alsing17RingLoss}.

To realize \code{bypassRound}, we match the bypass to the straight-through path in phase and in
travel time. We prepare the external qubit in $\ket+$, run the two paths, and then apply $H$ to
compare them. At $z=1$ the ring changes the sign on its path, whereas the bypass preserves it, and
so the difference port has probability $|1-(-1)|^2/4=1$.

For a short pulse, the direct field is the only one that arrives together with the bypass. At the
difference port their amplitudes are $-t/2$ and $1/2$, so the first bin contributes $(1-t)^2/4$.
Each later bin contains just one delayed exit, whose amplitude gets a factor $1/2$ from the two
splitters, and we add the probabilities that result.
\[
 \Pr(b=1)=\frac14\left((1-t)^2+
                \sum_{k\ge1}s^4t^{2(k-1)}\right)
=\frac14\bigl((1-t)^2+1-t^2\bigr)=\frac{1-t}2=\frac15.
\]
So the bypass makes the sign visible in steady light. When only the direct pulse meets the bypass,
the arrival bins give us the measured row of Table~\ref{tab:three-loops}.

A pulse contains a range of frequencies, and each of them has its own round-trip phase
$\omega\tau_0$. Suppose that the incident photon has the same path state $\ket+$ at every frequency,
and that its frequency distribution is $p(\omega)$. We count the arrivals at the difference port
over the entire pulse. Since distinct frequency modes are orthogonal,
ignoring frequency adds their probabilities, weighted by $p(\omega)$, giving $\int p(\omega)|1-\Theta_{\rm ring}(e^{i\omega\tau_0})|^2\,d\omega/4$.
The component at resonance goes entirely to the difference port. For a component
whose round-trip phase is $\delta$ away from a whole turn, the probability of reaching
the other port, for fixed $|t|<1$, is

\[
 \frac{|1+\Theta_{\rm ring}(e^{i\delta})|^2}{4}
 =\frac{(1+t)^2\sin^2(\delta/2)}{(1-t)^2+4t\sin^2(\delta/2)}
 =\frac{Q(1)^2}{4}\delta^2+O_t(\delta^4).
\]
If the spectrum lies in $|\delta|\le h$ and $\sigma^2=\mathbb E[\delta^2]$,
then $\mathbb E[\delta^4]\le h^2\sigma^2$. As $h\to0$ the mean probability of reaching the other port
is therefore $Q(1)^2\sigma^2/4+o(\sigma^2)$. If the round-trip phase is uniform, averaging the full response over the spectrum
gives the measured loop by~\eqref{eq:haar}.

When we first turn on the light, the output after $n$ trips still differs from $-1$
by $(1+t)t^n$ (Section~\ref{sec:light}). Each trip multiplies this difference by $t$.
Near $t=1$ it takes about $-1/\log t\sim1/(1-t)$ trips to reduce it by a factor of $e$.

Once the output is steady, we can vary the frequency and read the change in its phase.
With a frequency-independent coupler, only the phase $\varphi(\omega)$ of a round trip changes.
The chain rule gives $-i\Theta^\dagger d\Theta/d\omega=(d\varphi/d\omega)Q(e^{i\varphi})$~\cite{Wigner55Phase,Smith60LifetimeMatrix}.
In a nondispersive guide $\varphi=\omega\tau_0$, so at resonance this is $\tau_0 Q(1)$, where $Q(1)$ is the circulating intensity for unit input~\cite[Eq.~(7)]{HeebnerBoyd99Ring}.
For a wave packet, the corresponding dwell time involves averaging the Wigner--Smith matrix over the packet's energy spectrum~\cite[Eqs.~(34)--(35)]{FyodorovSommers97Delay}.

\section{Observing the response}\label{app:observing}

To put phase $z$ on each return we compose the body with $I_b\oplus P_z^c$, where
$P_z^c=\{s\leftrightarrow z\cdot s\}_{s\in\mathcal B(c)}$ and $|z|=1$. With the bypass the program is
\[
H;\mathsf{trace}_1\bigl(\code{bypassRound};(I_{\kw{Qubit}}\oplus P_z^1)\bigr);H.
\]
\noindent\begin{minipage}[c]{.56\linewidth}
Only the rotation returns, once on average, so $N_{\rm bypass}=\operatorname{diag}(0,1)$
gives mean $1/2$ on $\ket+$. The final Hadamard gives $\Pr(b=1)=|1-\Theta_{\rm rot}(z)|^2/4$.
Averaging over the circle gives $1/5$ by~\eqref{eq:haar}.
\end{minipage}\hfill\begin{minipage}[c]{.42\linewidth}\centering
$\begin{array}{c|ccc}
\varphi&0&\pi/2&\pi\\[2pt]
\textcolor{flipback}{\Theta_{\rm rot}(e^{i\varphi})}&-1&(15-8i)/17&1\\[2pt]
\textcolor{accentwarm}{\Pr(b=1)}&1&1/17&0
\end{array}$
\end{minipage}\par

\paragraph{Comparing two nearby phases.}
The bypass compares the loop with a straight path. To compare its weights $4$ and $1/4$ (return amplitudes $2$ and $1/2$), we instead control two nearby phase settings with a qubit $H_r=\C^2$. Distributivity puts that qubit on both ports of the body. For $P_\delta=\operatorname{diag}(1,e^{i\delta})$ the controlled body is
\[
W_{z,\delta}=\begin{pmatrix}I_{H_r}\otimes A&I_{H_r}\otimes B\\
P_\delta\otimes zC&P_\delta\otimes zD\end{pmatrix}.
\]
On the two reference branches exit $k$ acquires $z^k$ and $(ze^{i\delta})^k$, respectively. Summing gives the controlled gate
$\ket0\bra0_r\otimes\Theta(z)+\ket1\bra1_r\otimes\Theta(ze^{i\delta})$.
On $\ket+\otimes u$ with $\|u\|=1$ this gives the state in Figure~\ref{fig:phase-probe}.

After $S^\dagger$ and $H$, the data at outcomes zero and one are
$(\Theta(z)u\mp i\Theta(ze^{i\delta})u)/2$. Subtracting their squared norms cancels the branch norms.
The remaining imaginary overlap $\mu=\operatorname{Im}\langle\Theta(z)u,\Theta(ze^{i\delta})u\rangle$
is $\delta\langle u,Q(z)u\rangle+O(\delta^2)$ by Theorem~\ref{thm:deriv}.

If we score zero as $+1$ and one as $-1$, the score has mean $\mu$ and variance $1-\mu^2$. So over
$n$ independent runs, the mean score divided by $\delta$ has variance $(1-\mu^2)/(n\delta^2)$ and
bias $O(\delta)$. For a fixed body and phase, if we take $\delta$ proportional to $\epsilon$ and $n$
proportional to $\epsilon^{-4}$, both the bias and the standard error are $O(\epsilon)$. Another
option is to subtract the imbalances at opposite offsets and divide by $2\delta$. This cancels the
even powers and gives bias $O(\delta^2)$.

At resonance we can use the scalar rotation as an exact check on the step size. If we use the scalar
response in the overlap we get
\[
 \frac{\mu}{\delta}=\frac{1+t}{1-t}\,
 \frac{\sin\delta/\delta}{1+4t\sin^2(\delta/2)/(1-t)^2}.
\]
Here the first factor is the weight. If we want the estimate to approach it with vanishing relative
error as $t\to1^-$, then the phase step has to shrink faster than $1-t$.

For the phases $1$ and $i$, \code{guardRound} returns $-1$ and $(15-8i)/17$. Their overlap is
$(-15+8i)/17$, which gives a probability difference of $8/17$, so the caller reads zero with
probability $25/34$ and one with probability $9/34$. But a quarter turn is a large phase change, and
if we divide the measured difference by $\pi/2$ we get $16/(17\pi)$ for this setting. To read the
local weight we have to repeat the comparison with smaller angles $\delta$. Then the probability
difference shrinks, but its ratio to $\delta$ approaches four.
\end{document}